\documentclass[11pt]{article}
\usepackage{mathpazo}
\usepackage[margin=1in]{geometry}
\usepackage{amsmath,amssymb,amsthm,mathtools}
\usepackage{booktabs,array,tabularx}
\usepackage{authblk}
\usepackage{xcolor}
\usepackage[colorlinks=true,linkcolor=blue,citecolor=blue,urlcolor=blue]{hyperref}
\hypersetup{pdftitle={The Power of Depth in QAOA},pdfauthor={Dylan Herman, Guneykan Ozgul, Sami Boulebnane, Junhyung Lyle Kim,Ruslan Shaydulin, Shouvanik Chakrabarti}}

\newtheorem{theorem}{Theorem}[section]
\newtheorem{proposition}[theorem]{Proposition}
\newtheorem{lemma}[theorem]{Lemma}
\newtheorem{question}[theorem]{Question}
\AddToHook{env/question/begin}{}
\theoremstyle{definition}
\newtheorem{definition}{Definition}[section]
\theoremstyle{plain}
\newcommand{\F}{\mathbb F}
\newcommand{\E}{\mathbb E}
\newcommand{\ket}[1]{|#1\rangle}
\newcommand{\norm}[1]{\left\lVert#1\right\rVert}
\newcommand{\wt}{\operatorname{wt}}
\title{The Power of Depth in QAOA}
\author[1]{Dylan Herman\thanks{Corresponding author: \href{mailto:dylan.a.herman@jpmchase.com}{dylan.a.herman@jpmchase.com}.}}
\author[1]{Guneykan Ozgul}
\author[1]{Sami Boulebnane}
\author[1]{Junhyung Lyle Kim}
\author[1]{\\Ruslan Shaydulin}
\author[1]{Shouvanik Chakrabarti\thanks{Corresponding author: \href{mailto:shouvanik.chakrabarti@jpmchase.com}{shouvanik.chakrabarti@jpmchase.com}.}}
\affil[1]{Global Technology Applied Research, JPMorganChase, New York, NY 10001, USA}
\date{}

\begin{document}
\maketitle

\begin{abstract}

We establish a query-complexity hierarchy for the quantum approximate optimization algorithm (QAOA).
For every fixed $p\geq1$, we construct a classically hard ensemble of oracle objectives $C$ on $N$-bit strings.
Starting from the uniform superposition, a $p$-layer QAOA circuit with the standard transverse-field mixer and fixed, instance-independent angles finds an optimal solution on every instance in polynomial time with probability $1-2^{-\Omega(N)}$.
Under quantum evaluation access by coherent modular addition, every quantum algorithm fixed independently of the sampled instance and making fewer than $p$ total queries has success probability at most $2^{-\Omega(N)}$ on average over the ensemble.
The same bound holds for randomized adaptive classical algorithms making $2^{o(N)}$ evaluation queries.
To our knowledge, this is the first constant-versus-exponential quantum-classical oracle-query separation for optimization using standard constant-depth QAOA.
We further construct a \emph{single fixed oracle} for which, at every fixed depth $p$, a $p$-layer QAOA solves a search problem outside the $(p-1)$-query level of bounded-error quantum polynomial-time search ($\mathsf{FBQP}$).
This yields strict total evaluation-query hierarchies for QAOA and $\mathsf{FBQP}$. Additionally, we show that  $(p-1)$-layer QAOA still fails to solve the $p$-th oracle problem even when provided angles that are optimized separately for each sampled objective, further solidifying the power of depth in QAOA. %
\end{abstract}

\clearpage
\tableofcontents
\clearpage

\section{Introduction}
\label{sec:introduction}

\subsection{Motivation}
For an objective $C$ on $N$-bit strings, acting as a diagonal operator on $N$ qubits, the standard $p$-layer QAOA circuit with mixer angles $\boldsymbol\beta=(\beta_1,\ldots,\beta_p)$ and cost angles $\boldsymbol\gamma=(\gamma_1,\ldots,\gamma_p)$ prepares
\begin{equation}
 \ket{\psi_p(\boldsymbol\beta,\boldsymbol\gamma)}
 =e^{-i\beta_pB}e^{-i\gamma_pC}\cdots
  e^{-i\beta_1B}e^{-i\gamma_1C}\ket{+}^{\otimes N},
 \qquad B=-\sum_{a=1}^N X_a
 \label{eq:qaoa-ansatz}
\end{equation}
where $X_a$ is the Pauli $X$ operator on qubit $a$ and $B$ is the standard QAOA mixer. Measuring this state in the computational basis produces a candidate solution.

Increasing the depth enlarges the family of states available to QAOA. Specifically, setting $\beta_{p+1}=\gamma_{p+1}=0$ recovers any $p$-layer circuit, so the best expected objective value cannot worsen when a layer is added. Moreover, Farhi, Goldstone, and Gutmann showed that, for each fixed instance, the expected value approaches the global minimum as the number of layers tends to infinity~\cite{FGG2014}. These statements establish monotonicity and asymptotic convergence, but do not determine the success probability at a prescribed depth.

The analysis of particular optimization models can provide more quantitative information. For sparse random graph problems, Farhi, Gamarnik, and Gutmann used locality and the overlap gap property to prove that QAOA, augmented by local pruning, cannot find sufficiently large independent sets below an appropriate logarithmic depth~\cite{FGG2020Typical}. In the other direction, Basso et al. obtained expressions for QAOA performance at arbitrary fixed depth on large-girth regular graphs and related them to the infinite-size Sherrington--Kirkpatrick (SK) model~\cite{BFMVZ2022}. Boulebnane et al. used a spin--boson mapping and numerical tensor-network simulation to evaluate the infinite-size SK energy at depths up to $p=160$~\cite{Boulebnane2026SpinBoson}, and subsequently generalized the mapping to arbitrary mixed dense spin glasses~\cite{Boulebnane2026Decoupling}. These results identify shallow-depth limitations and describe performance at larger depths within specific objective families.  They do not, however, reveal what is made possible by adding additional layers that is not possible with fewer.

There are also some related results that concern QAOA's computational power and its probability of finding optimal solutions. Morales, Biamonte, and Zimbor{\'a}s showed that appropriate fixed pairs of QAOA Hamiltonians generate universal quantum computation~\cite{MBZ2020}, but universality alone does not determine the number of layers needed to optimize a given objective. Jiang, Rieffel, and Wang showed that quantum search with the standard QAOA mixer attains Grover-type query scaling~\cite{JRW2017}, and Montanaro and Zhou showed that depth-$1$ QAOA can find optimal solutions with constant probability for certain symmetric and near-symmetric objectives~\cite{MZ2024}. Farhi and Harrow gave complexity-theoretic evidence that sampling from depth-1 QAOA is classically hard in general~\cite{FH2016}. Such sampling hardness does not by itself imply a large probability of obtaining an optimal solution.

To isolate the benefit of adding layers in QAOA, we ask whether there are classes of optimization problems that admit a \emph{critical QAOA depth} for reliable solvability. Below this depth, every QAOA circuit has vanishing probability of finding an optimal solution, while at this depth the success probability can tend to one as the problem size grows. Akshay et al. defined critical depth empirically by attainment of a fixed success probability~\cite{Akshay2022CriticalDepth}; here we seek a sharp asymptotic threshold.

\begin{question}
  \label{question:main-question}
For every fixed $p\geq1$, does there exist a family of optimization problems for which $p$-layer QAOA can find an optimal solution with probability tending to one as the problem size grows, while every QAOA circuit with fewer layers has vanishing success probability?
\end{question}

\subsection{Main Results}
\label{subsec:main-results}

We answer Question~\ref{question:main-question} in the affirmative (and in fact show something stronger) by constructing a family of explicit objective functions and working in the oracle model. Specifically, for every fixed $p \geq 1$, we construct a family of oracle optimization problems with cost functions $C : \{0, 1\}^N \rightarrow \mathbb{Z}$ such that : (1) a $p$-layer QAOA with instance-independent angles has probability of success tending to $1$ \emph{uniformly over the instance}, and (2) {every quantum algorithm (not necessarily polynomial time) fixed independently of the sampled instance and making fewer than $p$ oracle calls, and every randomized adaptive classical algorithm fixed independently of the sampled instance and making $2^{o(N)}$ oracle calls, have ensemble-averaged success probability at most $2^{-\Omega(N)}$. These results lead to {an oracle-complexity hierarchy for uniform QAOA algorithms relative to a fixed oracle, and for $\mathsf{FBQP}$}.

{The ensemble-averaged lower bound permits adaptive choices based on outcomes of earlier counted queries, but does not by itself cover angles chosen with full knowledge of the instance, e.g. instance-optimal angles. For every fixed $p$, we separately prove that standard QAOA with fewer than $p$ layers has success probability at most $2^{-\Omega(N)}$ on every allowed instance, for any real angles fixed during execution and when we directly output the measurement of the QAOA state with no postprocessing. We also separate uniform $p$-layer QAOA from $(p-1)$-query $\mathsf{FBQP}$ with $\operatorname{polylog}(N)$ classical advice for a suitable fixed oracle. For our witnesses, this advice can encode rounded instance-optimal angles, while allowing polynomial-time oracle-free classical preprocessing and output processing.}

For a given cost instance $C$, we give both quantum and classical algorithms access to its exact values. A classical function evaluation oracle returns $C(s)$ for a chosen candidate string $s$. A quantum algorithm uses an $N$-qubit query register carrying $s$, an $L$-qubit answer register, and a work register of arbitrary size, where $L$ is large enough to encode every signed value of $C$. Writing $I_{\mathrm{work}}$ for the identity on the work register, our choice of quantum evaluation oracle acts on computational-basis states as
\begin{equation}
 (O_C\otimes I_{\mathrm{work}})\ket{s}\ket{a}\ket{w}
 =\ket{s}\ket{a+C(s)\bmod2^L}\ket{w}.
 \label{eq:intro-addition-oracle}
\end{equation} 
Preparing the answer register in an appropriate Fourier state implements each $e^{-i\theta C}$ exactly when $\theta$ is a dyadic multiple of $\pi$ with one call to $O_C$. Arbitrary specified cost angles admit approximations with the same query count and an explicit sufficient answer width, as proven in Section~\ref{subsec:addition-cost-phases}. The instance-independent angles used by the uniform $p$-layer QAOA solving $C$ are all dyadic multiples of $\pi$, and thus the QAOA can be implemented exactly with $p$ evaluation queries.\footnote{{In contrast to our evaluation oracle, the potentially more standard binary evaluation oracle maps $\ket{s,a}$ to $\ket{s,a\oplus\operatorname{enc}(C(s))}$, where $\operatorname{enc}(C(s))$ is a binary encoding of the value. Two calls implement a cost phase by computing the value, applying its known diagonal phase, and uncomputing the value. This simulation gives $2p$ calls for $p$ cost phases, rather than the one-call-per-layer implementation used for our $p$-layer versus $(p-1)$-layer comparison.}}

Given the above oracle model, our first major result can be expressed in the following theorem.

\begin{theorem}[Informal; see Theorem~\ref{thm:finite-hierarchy}]
\label{thm:informal-discrete}
For every fixed integer $p\geq1$ and all sufficiently large $N$ divisible by $2^p-1$, there is a random ensemble of objectives $C : \{0, 1\}^{N} \rightarrow \mathbb{Z}$ with the following properties.
\begin{enumerate}
 \item A $p$-layer standard QAOA circuit~\eqref{eq:qaoa-ansatz} with instance-independent angles finds an optimal solution with probability $1-2^{-\Omega(N)}$ on every allowed instance.
 \item Every quantum algorithm fixed independently of the sampled instance and using fewer than $p$ evaluation queries~\eqref{eq:intro-addition-oracle} has a success probability that is at most $2^{-\Omega(N)}$ when averaged over the ensemble.
 \item Every randomized adaptive classical algorithm fixed independently of the sampled instance and using $2^{o(N)}$ evaluation queries returning $C(s)$ has a success probability that is at most $2^{-\Omega(N)}$ when averaged over the ensemble.
\end{enumerate}
\end{theorem}
Our quantum lower bound applies to \emph{every quantum algorithm}, not necessarily just polynomial-time ones, fixed independently of the sampled instance and making fewer than $p$ total queries to \eqref{eq:intro-addition-oracle}. It allows arbitrary instance-independent initialization, unrestricted quantum processing that may act jointly on and entangle all registers, intermediate measurements, adaptive queries, and classical output processing. Every oracle invocation, including inverse, controlled, classical, and parameter-selection calls, counts toward the total query budget. The classical lower bound is unconditional in the oracle-query model and allows unrestricted computation between queries. To the best of our knowledge, this is the first constant-versus-exponential quantum-classical query separation for optimization using constant-depth standard QAOA.

\paragraph*{Oracle Search Hierarchy for Polynomial-Time Uniform Algorithms}
A consequence of Theorem \ref{thm:informal-discrete} is an oracle search hierarchy for \emph{uniform QAOA algorithms}, whose circuit parameters are computed from a known classical input string $x$ by a single polynomial-time procedure. Because  $(2^p -1)~|N$, let $m$ be the integer $N/(2^p -1)$. For one integer-valued function $F$, quantum access adds $F(z)$ to an answer register, as in~\eqref{eq:intro-addition-oracle}, while classical access returns the same integer. The classical input $x$ is separate from the hidden objective instance encoded in $F$. For our witness family, the nontrivial (meaning $m$ sufficiently large for chosen $p$) classical input $x= 1^m$ specifies only the parameter $m$ (from which $N$ can be calculated given $p$), and the required output is an optimal candidate string $s$. The class $\mathsf{QAOA}^F[p]$ consists of search problems solved with probability at least $2/3$ on every $x$ by one uniform QAOA execution with at most $p$ layers and polynomial non-oracle resources. Its angles are computed from the known $x$ alone. Each cost phase is implemented with one quantum evaluation query by preparing a Fourier state in the answer register prior to querying and using phase kickback (Definition~\ref{def:oracle-search-classes}).

More generally, $\mathsf{FBQP}^F[t]$ consists of search problems solved with bounded error by uniform polynomial-time quantum algorithms making at most $t$ total quantum evaluation queries. Arbitrary oracle-independent quantum processing, intermediate measurements, and classical output processing are allowed. Write $\mathsf{FBPP}^F$ for randomized polynomial-time classical search with exact evaluation access to $F$. Resources are measured in the known input length $\lvert x\rvert$, with $p,t$ fixed. Definition~\ref{def:oracle-search-classes} specifies the full query conventions.  The following theorem gives our second main result and the complexity-theoretic consequences of Theorem~\ref{thm:informal-discrete}.
\begin{theorem}[Polynomial-Time Oracle Search Hierarchy, informal; see Theorem~\ref{thm:fixed-oracle-search}]
\label{thm:informal-oracle-search}
There is a single integer-valued oracle $F$ relative to which, for every fixed $p\geq1$,
\[
 \mathsf{QAOA}^F[p]\not\subseteq\mathsf{FBQP}^F[p-1],
 \qquad
 \mathsf{QAOA}^F[1]\not\subseteq\mathsf{FBPP}^F.
\]
Consequently, for the same oracle,
\[
 \mathsf{QAOA}^F[p-1]\subsetneq\mathsf{QAOA}^F[p],
 \qquad
 \mathsf{FBQP}^F[p-1]\subsetneq\mathsf{FBQP}^F[p].
\]
\end{theorem}

For each fixed $p$, both strict inclusions are witnessed by the same optimization problem on $N$-bit candidate strings, which a uniform $p$-layer QAOA execution solves with bounded error but no uniform polynomial-time quantum algorithm making at most $p-1$ total quantum evaluation queries can solve. Every instance has the known minimum $-2$, so the separation concerns searching for an optimal solution rather than deciding whether the optimum is attained. A proposed optimal solution can be checked with one classical evaluation query. Section~\ref{subsec:oracle-search-classes} gives the precise class definitions and formal uniform hierarchies, and Section~\ref{app:oracle-search} gives their proofs.

\paragraph*{Failure of Nonuniformity to Improve The Quantum Lower Bound}
The quantum lower bound in Theorem~\ref{thm:informal-discrete} is averaged over the ensemble for algorithms fixed independently of the sampled instance, and Theorem~\ref{thm:informal-oracle-search} concerns uniform algorithms. Neither statement gives a lower bound for a \emph{nonuniform} QAOA whose angles can be chosen separately for each instance in such a way that they optimize to maximize the probability of success on each instance. 
The explicit ansatz gives this stronger guarantee: for QAOA with fewer than $p$ layers and no classical postprocessing, even instance-optimal angles give success probability at most $2^{-\Omega(N)}$ on every instance.

\begin{theorem}[Informal; see Proposition~\ref{prop:qaoa-instance-lower-bound}]
\label{thm:informal-qaoa-instance}
For every fixed integer $p\geq1$ and all sufficiently large $N$ divisible by $2^p-1$, every allowed instance of the ensemble in Theorem~\ref{thm:informal-discrete} has the following property. For every $0\leq q<p$ and all real cost and mixer angles, which may depend on the instance, the standard $q$-layer QAOA state~\eqref{eq:qaoa-ansatz} (with $q$ in place of $p$) from the uniform state returns an optimal solution by computational-basis measurement with probability at most $2^{-\Omega(N)}$.
 \end{theorem}
The above shows that for every instance of our ensemble, a QAOA using fewer than $p$ layers has exponentially falling success probability uniformly in the angle choice. This implies the same success probability upper bound holds for the optimal angle choice for that instance. However, unlike point 2 in Theorem \ref{thm:informal-discrete}, Theorem \ref{thm:informal-qaoa-instance} does not apply to a QAOA that can use both instance-dependent angles \emph{and} arbitrary polynomial-time non-oracle classical postprocessing of the measurement. The next result is complementary to the previous and allows polynomial-time oracle-free classical output processing and polylog advice, but proves a separation for a suitable fixed oracle rather than on every allowed instance.

We can also capture the ability for QAOA to use instance-optimal angles through the complexity-theoretic notion of classical advice. In particular, for fixed depth $p$ and any fixed positive integer $r$, we can use $\mathcal{O}(\log N)$ bits to store approximations to the $2p$ QAOA angles incurring a state-norm accuracy of $N^{-r}$ (Lemma~\ref{lem:advice-angle-rounding}). Yet, this advice is too small to provide the algorithm the optimal string, which uses $\Theta(N)$ bits. We denote the problems solvable, relative to a fixed oracle $F$, by a standard QAOA at fixed depth $t$ with instance optimal angles by the nonuniform class $\mathsf{QAOA}^F[t]/\operatorname{polylog}(N) \subseteq \mathsf{FBQP}^F[t]/\operatorname{polylog}(N)$. Both advised classes allow polynomial-time oracle-free classical preprocessing and output processing; the $\mathsf{FBQP}$ class also permits polynomial-time oracle-independent quantum processing and intermediate measurements. We prove the following separation using the evaluation-query bound and a count of the permitted advice strings. Even with this additional advice, we still show the following.

\begin{theorem}[Separation Against  Polylog Advice; see Theorem~\ref{thm:short-advice-hierarchy}]
\label{thm:informal-short-advice}
There is a single oracle $F$ satisfying Theorem~\ref{thm:informal-oracle-search} such that, for every fixed $p\geq1$,
\[
 \mathsf{QAOA}^F[p]\not\subseteq
 \mathsf{FBQP}^F[p-1]/\operatorname{polylog}(N).
\]
\end{theorem}
Importantly, the separating optimization problem is \emph{solved by a uniform $p$-layer QAOA}. For this oracle, every fixed polynomial-time quantum algorithm with polylog advice and fewer than $p$ total evaluation queries has exponentially small success probability on $x=1^m$ for all sufficiently large $m$, where $N = (2^p-1)m$. One additional feature captured by Theorem \ref{thm:informal-short-advice} is that all other quantum ansatz that use fewer than $p$ queries and  a configuration (e.g. parameters) that can be encoded in the $\textup{polylog}(N)$-bit advice fails to beat a $p$-layer QAOA that uses fixed parameters. An immediate corollary of Theorem \ref{thm:informal-short-advice} is, for the same oracle $F$, the following strict hierarchies with advice holds:
\[
 \begin{aligned}
 \mathsf{QAOA}^F[p-1]/\operatorname{polylog}(N)
 &\subsetneq\mathsf{QAOA}^F[p]/\operatorname{polylog}(N),\\
 \mathsf{FBQP}^F[p-1]/\operatorname{polylog}(N)
 &\subsetneq\mathsf{FBQP}^F[p]/\operatorname{polylog}(N).
 \end{aligned}
\]

{\paragraph*{Separating Ensemble}
We now present an ensemble of objectives that realize the above theorems.} Our objectives $C:\{0,1\}^N\to\mathbb Z$ are integer valued, and built from hidden linear constraints on the parities of groups of bits. To be more specific, we partition the bits into $p$ blocks, each containing $m$ groups. We take $N$ divisible by $2^p-1$, and each group in block $i$ has $w_i=2^{p-i}$ bits, so the QAOA register has
\begin{equation}
 N=m(2^p-1)
 \label{eq:intro-width}
\end{equation}
qubits. For a candidate string $s=(s_{i,\ell,a})\in\{0,1\}^N$, where $s_{i,\ell,a}$ is bit $a$ of group $\ell$ in block $i$, define the \emph{block label} $r_i(s)\in\F_2^m$ by taking the XOR of the bits in each group,
\[
 (r_i(s))_\ell=\bigoplus_{a=1}^{w_i}s_{i,\ell,a}.
\]
For each fixed $N,p$, we define an ensemble of optimization instances in which each block has $k=\lfloor(m-1)/3\rfloor$ hidden linear equations. An instance $\mathcal I$ consists of a full-row-rank matrix $A\in\F_2^{k\times m}$, an ordered tuple of distinct nonzero vectors $c_1,\ldots,c_p\in\F_2^k$, which we call \emph{syndromes}, and a Boolean function $G_i:\F_2^m\to\{-1,1\}$ for each block $i$. The constraints in block $i$ are $Ar_i(s)=c_i$.

We sample $A$ uniformly from the full-row-rank matrices with rows of even Hamming weight and the ordered syndromes uniformly from all such tuples in $\F_2^k$. For each block $i$ and each coset of $\operatorname{row}(A)$ in $\F_2^m$, we fix a representative and assign $G_i$ an independent uniform sign in $\{-1,1\}$ there. The function extends throughout a coset by
\[
 G_i(r+A^{\mathsf T}t)=(-1)^{c_i\cdot t}G_i(r),
 \qquad t\in\F_2^k.
\]
In Section~\ref{subsec:finite-instances}, we give more details about how the function is constructed via random sampling.

Each instance $\mathcal{I}$ then fixes an objective function $C$. For a string violating at least one block constraint, let $j(s)=\min\{i:Ar_i(s)\ne c_i\}$ be its first violated block, and define
\begin{equation}
 C(s)=
 \begin{cases}
  -2,&Ar_i(s)=c_i\text{ for every }1\leq i\leq p,\\[3pt]
  G_{j(s)}(r_{j(s)}(s))+\wt(r_{j(s)}(s)),&\text{otherwise},
 \end{cases}
 \label{eq:intro-register-objective}
\end{equation}
where $\wt(r)=\sum_{\ell=1}^m r_\ell$ is the Hamming weight of a binary vector $r$, with the sum taken over the integers. Given oracle access to the sampled objective $C$, the task is to output a candidate string $s$ with $C(s)=-2$, equivalently satisfying all $p$ systems of linear equations\footnote{The choice $-2$ keeps the objective integer valued and the nonoptimal gap at least one. Another target value $a<-1$ preserves the minimizing set, but the guaranteed gap is $-1-a$. The analysis of the upper bound then needs to be adapted accordingly.}. %

On every nonoptimal candidate string, $C$ takes a value between $-1$ and $1+N/(2^p-1)$, while the known optimum is $-2$. Thus, for $0<\epsilon<1$,
\[
 C(s)-\min C\leq\epsilon
 \quad\Longleftrightarrow\quad C(s)=-2,
\]
so returning a candidate whose objective value is within $\epsilon$ of the optimum is equivalent to finding an optimal solution.

The partition of the bits into blocks and parity groups is known to the algorithm, whereas $A$, $c_1,\ldots,c_p$, and $G_1,\ldots,G_p$ are hidden in the oracle. To analyze the QAOA circuit, we use $p$ $m$-qubit \emph{parity-label registers} carrying $r_1,\ldots,r_p$. Their $pm$ individual qubits are the parity-label qubits. The candidate string and the actual circuit remain on the $N$-qubit \emph{problem register}.

Then the idea is to set up the problem in such a way that each layer of QAOA solves one linear system of equations. However, the difficulty is to satisfy successive sets of constraints using a single objective and a fixed mixer. In every layer, the cost phase of the same objective must help satisfy the next set of constraints, while the mixer must preserve the constraints satisfied earlier. By the definition of $C$ in~\eqref{eq:intro-register-objective}, later blocks affect the objective value only when all preceding blocks satisfy their constraints. To preserve earlier constraints during the mixer evolution, we use the fact that each bit of a block label is the parity of a group of qubits. Different group sizes give the parity-label qubits different effective rotation rates under the standard QAOA mixer. We choose the constraints, group sizes, and mixer angles so that each layer preserves the constraints satisfied earlier.

\subsection{Proof Overview}
\label{subsec:proof-overview}

We begin with a simpler objective and an algorithm that alternates cost phases $e^{-i\theta C}$ with Hadamard transforms to solve the hidden linear constraints. We then show how the objective in~\eqref{eq:intro-register-objective}, a parity encoding and particular mixer schedule let $p$ QAOA layers solve all the constraints, {providing the upper bound part of our argument. {Section~\ref{subsec:addition-cost-phases} shows that an algorithm applying $p$ dyadic (as multiples of $\pi$) cost phases, which is true of our $p$-layer QAOA, can be simulated using $p$ queries to the quantum evaluation oracle in Definition~\ref{def:addition-oracle}.}}  {We next sketch the ensemble-averaged lower bound for arbitrary quantum evaluation-query algorithms, the uniform fixed-oracle separation in Theorem~\ref{thm:informal-oracle-search}, the per-instance bound for QAOA with arbitrary angles, and the separation against polylog classical advice.} We finish with the classical evaluation-query lower bound. Section~\ref{sec:discrete-construction} gives the full proofs for the algorithm with Hadamard transforms and the QAOA circuit. Sections~\ref{sec:discrete-lower-bounds} and~\ref{sec:discrete-classical-lower-bound} give the quantum and classical query lower bounds. Section~\ref{app:oracle-search} uses the upper bounds, lower bounds, and diagonalization and probabilistic arguments to prove the oracle separations in Theorems \ref{thm:informal-oracle-search} and \ref{thm:informal-short-advice}. %

\subsubsection*{Solving a set of constraints with one cost phase}

Consider first a single linear system $Ar=c$ for the computational-basis labels $r\in\F_2^m$ of an $m$-qubit register, where $A\in\F_2^{k\times m}$ has full row rank and the syndrome $c\in\F_2^k$ is nonzero. The labels satisfying these linear equations form the target set
\begin{equation}
 S=\{r\in\F_2^m:Ar=c\}.
 \label{eq:intro-affine-sets}
\end{equation}
It contains a fraction $2^{-k}$ of all $m$-bit labels. Both $A$ and $c$ are hidden in the oracle. If they were given explicitly, Gaussian elimination would find a solution.

To find a target label by interference, we want a phase whose Fourier transform over $\F_2^m$ vanishes outside $S$. We choose a Boolean function $G:\F_2^m\to\{-1,1\}$ with the translation rule
\begin{equation}
 G(r+A^{\mathsf T}t)=(-1)^{c\cdot t}G(r),
 \qquad t\in\F_2^k.
 \label{eq:intro-signed-translation}
\end{equation}
Let $\mathcal W=\operatorname{row}(A)=\{A^{\mathsf T}t:t\in\F_2^k\}$ be the row space of $A$. For each coset $a+\mathcal W$ in $\F_2^m$, choose a representative $a$ and sample $G(a)$ independently and uniformly from $\{-1,1\}$. The translation rule then determines $G$ throughout that coset. The Fourier coefficients of $G$ are
\begin{equation}
 \widehat G(y)=2^{-m}\sum_{r\in\F_2^m}(-1)^{y\cdot r}G(r).
 \label{eq:intro-walsh}
\end{equation}
Replacing $r$ by $r+A^{\mathsf T}t$ in this sum and applying~\eqref{eq:intro-signed-translation} gives $\widehat G(y)=(-1)^{(Ay+c)\cdot t}\widehat G(y)$ for every $t\in\F_2^k$. If $Ay\ne c$, some $t$ makes this factor negative, so the coefficient must vanish. Consequently,
\begin{equation}
 \widehat G(y)=0\quad\text{whenever }y\notin S.
 \label{eq:intro-fourier-support}
\end{equation}

At $\gamma=\pi/2$, the phase $e^{-i\gamma G(r)}=-iG(r)$ gives the signs needed for Fourier sampling. Applying this phase to $\ket u=\ket+^{\otimes m}$ and then the Hadamard transform $\mathsf H^{\otimes m}$ gives
\[
 \mathsf H^{\otimes m}e^{-i\gamma G}\ket u
 =-i\sum_{y\in\F_2^m}\widehat G(y)\ket y.
\]
By~\eqref{eq:intro-fourier-support}, measuring this state always gives a label in $S$, although the distribution on $S$ need not be uniform. However, minimizing $G$ alone would not require finding $S$. The signed translation rule with $c\ne0$ makes $2^{m-1}$ labels have value $-1$. To make the Fourier samples optimal solutions, we give the target labels the strictly better value $-2$.

We define the one-system objective (i.e. based off of one linear system) by
\[
 F_{\mathrm H}(r)=
 \begin{cases}
 -2,&r\in S,\\
 G(r),&r\notin S.
 \end{cases}
\]
Starting from $\ket u$, {apply the cost operator $e^{-i\gamma F_{\mathrm H}}$}, apply $\mathsf H^{\otimes m}$, and measure. Since $F_{\mathrm H}$ and $G$ differ only on $S$, which contains a fraction $2^{-k}$ of the labels, the output state of this algorithm is close to the Fourier state above, and Lemma~\ref{lem:discrete-hadamard-block} bounds its failure probability by $4\cdot2^{-k}$.

The translation rule also connects this construction to Abelian hidden-subgroup Fourier sampling~\cite[Section~IV]{ChildsVanDam2010}, as in Simon's algorithm and period finding~\cite{Simon1997,Shor1997}. To compare the two, expand a complex-valued function $f$ on $\F_2^m$ in the characters $\chi_y$,
\[
 \begin{aligned}
 \chi_y(r)&=(-1)^{y\cdot r},\qquad
 f(r)=\sum_{y\in\F_2^m}\widehat f(y)\chi_y(r),\\
 \widehat f(y)&=2^{-m}\sum_r f(r)\chi_y(r).
 \end{aligned}
\]
In the hidden-subgroup problem for the subgroup $\mathcal W$, the function hiding the subgroup is constant on the cosets of $\mathcal W$. Measuring its answer register gives a coset state whose amplitudes are proportional to $f(r)=\mathbf 1_{\{r\in a+\mathcal W\}}$. This scalar function satisfies $f(r+h)=f(r)$ for every $h\in\mathcal W$. Since $\chi_y(r+h)=\chi_y(r)\chi_y(h)$, expanding both sides and matching Fourier coefficients gives
\[
 \begin{aligned}
 &\widehat f(y)\chi_y(h)=\widehat f(y)\quad(h\in\mathcal W),\\
 &\widehat f(y)\ne0\ \Longrightarrow\
 \chi_y|_{\mathcal W}=1
 \quad\Longleftrightarrow\quad y\in\mathcal W^\perp=\ker A.
 \end{aligned}
\]
Thus only characters whose restriction to the hidden subgroup is trivial can occur. These characters need not be trivial on the whole group.

For our function, define the character $\chi_c:\mathcal W\to\{-1,1\}$ by
\[
 \chi_c(A^{\mathsf T}t)=(-1)^{c\cdot t},\qquad
 G(r+h)=\chi_c(h)G(r)\quad(h\in\mathcal W).
\]
Full row rank makes $\chi_c$ well defined, and $c\ne0$ makes it nontrivial. The same coefficient comparison now gives
\[
 \begin{aligned}
 &\widehat G(y)\chi_y(h)=\chi_c(h)\widehat G(y)
   \quad(h\in\mathcal W),\\
 &\widehat G(y)\ne0\ \Longrightarrow\
 \chi_y|_{\mathcal W}=\chi_c
 \quad\Longleftrightarrow\quad Ay=c.
 \end{aligned}
\]
The last equivalence follows from $\chi_y(A^{\mathsf T}t)=(-1)^{(Ay)\cdot t}$, since the signs agree with $(-1)^{c\cdot t}$ for every $t$ exactly when $Ay=c$. Ordinary coset-state sampling therefore selects the trivial restriction and $Ay=0$, whereas our signed rule selects the nontrivial restriction $\chi_c$ and the affine coset $S=\{y:Ay=c\}$. Our task is to output an element of $S$, not to recover a description of $S$. Hence every ideal Fourier sample is already an optimal solution for $F_{\mathrm H}$, without a separate hidden-subgroup recovery step. The failure bound $4\cdot2^{-k}$ above accounts for querying $F_{\mathrm H}$ rather than $G$.

\subsubsection*{Solving $p$ sets of constraints with $p$ cost phases}

We apply the one-system construction to $p$ blocks of $m$ qubits, with the same matrix $A$ and distinct nonzero syndromes $c_1,\ldots,c_p\in\F_2^k$.\footnote{An alternative might be to use a different hidden matrix $A_i$ in each block and ask for a nonzero element of each annihilator $\operatorname{row}(A_i)^\perp$, closer in spirit to hidden-subgroup Fourier sampling. For our purposes, using a single matrix with distinct nonzero syndromes gives a simpler construction.} For each block $i$, write $S_i=\{r\in\F_2^m:Ar=c_i\}$ for its target set and $G_i,F_{i,\mathrm H}$ for the functions $G,F_{\mathrm H}$ constructed with $c=c_i$, sampling the Boolean functions independently conditional on $A,c_1,\ldots,c_p$.

For a tuple $r=(r_1,\ldots,r_p)\in(\F_2^m)^p$, let $j(r)$ be the first index $i$ with $r_i\notin S_i$, when such an index exists. Every cost phase uses the same objective
\[
 C_{\mathrm H}(r)=
 \begin{cases}
 -2,&r_i\in S_i\text{ for every }i,\\
 G_{j(r)}(r_{j(r)}),&\text{otherwise}.
 \end{cases}
\]
Its minimum set is $S_1\times\cdots\times S_p$. At this stage the candidate is the $pm$-bit tuple $r$, and the cost operator is $e^{-i\theta C_{\mathrm H}}$.

Initialize the register in $\ket u^{\otimes p}$. For $j=1,\ldots,p$, apply the cost operator $e^{-i\gamma C_{\mathrm H}}$ with $\gamma=\pi/2$, then apply $\mathsf H^{\otimes m}$ on block $j$ and the identity on every other block. Measure the final tuple as the candidate solution. All non-oracle operations use polynomially many gates for fixed $p$ and do not depend on $A$ or $c_1,\ldots,c_p$.

The definition of $C_{\mathrm H}$ lets cost phase $j$ approximately solve the system of block $j$ (we say ``approximately'' because, like in the one-system case, we have set the solution set to have the cost function value $-2$). For the analysis, we compare the actual state before this cost phase with the product state
\[
 \left(\bigotimes_{i<j}
   \mathsf H^{\otimes m}e^{-i\gamma F_{i,\mathrm H}}\ket u\right)
   \otimes\ket u^{\otimes(p-j+1)}.
\]
In this state, each earlier block has undergone its own one-block cost phase and Hadamard transform, while block $j$ and all later blocks remain uniform. The objective $C_{\mathrm H}(r)$ and the block cost $F_{j,\mathrm H}(r_j)$ agree whenever the earlier constraints hold and block $j$ violates its own constraint. Under this product state, the probability that an earlier block misses its target or block $j$ already lies in $S_j$ is small, and this probability controls the state distance added by cost phase $j$.

Summing these distances over the $p$ cost phases bounds the final distance from the product of the $p$ one-block output states. Combining that distance with the one-block failure probabilities bounds the failure probability by $16p^3\cdot2^{-k}$ on every allowed input, which tends to 0 as $m\to\infty$ for every fixed $p$. Proposition~\ref{prop:discrete-hadamard-algorithm} gives the full proof.\footnote{The query comparison of Section~\ref{sec:discrete-lower-bounds} applies with the Hamming-weight term of \eqref{eq:intro-register-objective} omitted. The fixed-oracle construction of Section~\ref{app:oracle-search}, using $pm$-bit candidates and Proposition~\ref{prop:discrete-hadamard-algorithm} for the quantum algorithm, therefore yields an oracle $\mathcal F_{\mathrm H}$ witnessing the $\mathsf{FBQP}$ hierarchy for $C_{\mathrm H}$. It is distinct from the oracle $F$ for the QAOA objective in Theorem~\ref{thm:informal-oracle-search}.}

\subsubsection*{Solving the constraints with $p$ QAOA layers}

The algorithm described above transforms only block $j$ after query $j$, whereas QAOA evolves the whole problem register with the standard QAOA mixer in every layer. We modify the cost to obtain the Fourier step from the mixer, then use a parity encoding to give different blocks the evolution times needed to satisfy successive constraints.

At $\gamma=\pi/2$, the standard mixer evolution with angle $\pi/4$ on $m$ qubits can be written as a Hadamard transform with diagonal corrections,
\[
 e^{i(\pi/4)\sum_{\ell=1}^m X_\ell}
 =e^{i\gamma\wt}\mathsf H^{\otimes m}e^{i\gamma\wt}.
\]
A Hamming-weight term in the cost thus produces the input phase correction, since its cost phase $e^{-i\gamma\wt}$ cancels the rightmost factor $e^{i\gamma\wt}$. To retain $S$ as the minimizing set, we keep the value $-2$ there and use
\begin{equation}
 F(r)=
 \begin{cases}
 -2,&r\in S,\\
 G(r)+\wt(r),&r\notin S.
 \end{cases}
 \label{eq:intro-phase}
\end{equation}
The output correction $e^{i\gamma\wt}$ does not change measurement probabilities, and assigning the value $-2$ on $S$ changes the cost phase only on a fraction $2^{-k}$ of the labels. Section~\ref{subsec:discrete-one-block} calculates the resulting Fourier amplitudes and bounds the one-block failure probability by $4\cdot2^{-k}$.

Write $F_i$ for the cost~\eqref{eq:intro-phase} with $S,G$ replaced by $S_i,G_i$. The same first-violation rule defines $C_{\mathrm{par}}(r)=-2$ when every block lies in its target and $C_{\mathrm{par}}(r)=F_{j(r)}(r_{j(r)})$ otherwise. Thus $C_{\mathrm H}$ and $C_{\mathrm{par}}$ have the same minimizing labels but different cost phases. Section~\ref{subsec:discrete-common-objective} gives the full formula.

To obtain different effective rates from the standard QAOA mixer, we represent a parity bit $b$ by the uniform superposition of $w$-bit strings with parity $b$,
\begin{equation}
 \mathcal V_w\ket b
 =2^{-(w-1)/2}
   \sum_{\substack{s\in\{0,1\}^w\\\oplus_{a=1}^w s_a=b}}\ket s,
 \qquad b\in\{0,1\}.
 \label{eq:intro-parity-representation}
\end{equation}
The mixer $-\sum_{a=1}^wX_a$ on these $w$ qubits acts as $-wX$ on the represented bit. Choose $w_i=2^{p-i}$ in block $i$ and take the tensor product $\mathcal V$ over all $pm$ groups. Let $X_{i,\ell}$ flip parity bit $\ell$ of block $i$, and put $B_i^{\mathrm{par}}=-\sum_{\ell=1}^mX_{i,\ell}$. The $N$-qubit mixer then satisfies
\begin{equation}
 B\mathcal V=\mathcal V\sum_{i=1}^p w_iB_i^{\mathrm{par}},
 \qquad
 \mathcal V\ket+^{\otimes pm}=\ket+^{\otimes N}.
 \label{eq:intro-parity-intertwining}
\end{equation}
For a candidate string $s$, let $\operatorname{par}(s)=(r_1(s),\ldots,r_p(s))$ be its tuple of block labels. The supplied objective~\eqref{eq:intro-register-objective} is then
\begin{equation}
 C(s)=C_{\mathrm{par}}(\operatorname{par}(s)).
 \label{eq:intro-objective}
\end{equation}
Its minimum set is $\operatorname{par}^{-1}(S_1\times\cdots\times S_p)$. Section~\ref{subsec:discrete-parity-encoding} proves the operator identities, preservation of the represented subspace, and equality of the parity-label readout probabilities.

The schedule must perform the Fourier step on block $j$ while preserving earlier target conditions. The rows of $A$ have even Hamming weight, so $A\mathbf1=0$, where $\mathbf1\in\F_2^m$ is the all-ones vector. Hence complementing a label, $r\mapsto r+\mathbf 1$, preserves every $S_i$. We introduce an additional global phase in front of the mixer so that each mixer application acts trivially on $\ket u$:
\[
 E_i(t)=e^{-i\pi mt/4}e^{-i(\pi/4)tB_i^{\mathrm{par}}},
 \qquad E_i(t)\ket u=\ket u,
\]
This is only a phase convention in the analysis. We also reparameterize and call $t$ the effective time. The useful identities are
\begin{equation}
 E_i(2)\ket r=\ket{r+\mathbf 1},\qquad E_i(4)=I.
 \label{eq:intro-periodic-evolution}
\end{equation}
With the instance-independent angles
\begin{equation}
 \gamma_j=\pi/2,\qquad
 \beta_j=\frac{\pi}{4}\,2^{j-p},\qquad 1\leq j\leq p,
 \label{eq:intro-angles}
\end{equation}
the effective time on block $i$ in layer $j$ is
\begin{equation}
 \frac{4\beta_jw_i}{\pi}=2^{j-i}.
 \label{eq:intro-effective-time}
\end{equation}
These are arguments of $E_i$, not the mixer angle $\beta_j$. Section~\ref{subsec:discrete-schedule} verifies that this schedule gives the Fourier step on block $j$  (i.e., applies Hadamards with diagonal corrections), complements block $j-1$, and leaves earlier blocks unchanged. Later blocks receive fractional effective times and remain unchanged while they are in the uniform state $\ket u$, which is all the comparison below requires.

It remains to compare the actual circuit, whose cost phases all use $C$, with a product of single-block evolutions. For $\ket{\phi_i}=E_i(1)e^{-i\gamma F_i}\ket u$, the one-block failure probability satisfies
\begin{equation}
 \varepsilon_i
 =\sum_{r\notin S_i}|\langle r|\phi_i\rangle|^2
 =1-\sum_{r\in S_i}|\langle r|\phi_i\rangle|^2
 \leq4\cdot2^{-k}.
 \label{eq:intro-block-failure}
\end{equation}
Let $T\ket r=\ket{r+\mathbf1}$. If each layer $h\leq j$ used the block cost $F_h$ in place of the objective, the schedule would produce the comparison product
\begin{equation}
 \begin{split}
 \ket{\Xi_j}
 &=e^{iN\sum_{h=1}^j\beta_h}
   \left(\bigotimes_{i=1}^{j-1}T\ket{\phi_i}\right)
   \otimes\ket{\phi_j}\otimes\ket u^{\otimes(p-j)},
 \\
 \ket{\Xi_0}&=\ket u^{\otimes p}.
 \end{split}
 \label{eq:intro-product-state}
\end{equation}
The scalar factor restores the phase removed in the definition of $E_i$. Lemma~\ref{lem:discrete-block-error} proves the one-block bound, and Section~\ref{subsec:discrete-accumulated-error} proves the exact evolution of this product.

As in the analysis with blockwise Hadamard transforms, the cost phase and the block phase $e^{-i\gamma F_j}$ can disagree only if an earlier label misses its target or block $j$ already lies in $S_j$. Under $\ket{\Xi_{j-1}}$, these events have total probability at most
\begin{equation}
 \nu_j=\sum_{i<j}\varepsilon_i+2^{-k}.
 \label{eq:intro-exceptional-mass}
\end{equation}
Layer $j$ therefore adds state distance at most $2\sqrt{\nu_j}$. Summing these distances and combining the final distance with the failure probability of the comparison product gives~\eqref{eq:finite-upper-bound}. Proposition~\ref{prop:discrete-accumulation} gives the calculation. Every actual cost operator uses $C$ and is simulated by one quantum evaluation query as in Section~\ref{subsec:addition-cost-phases}. The block costs occur only in the comparison.

\subsubsection*{Why fewer than $p$ quantum evaluation queries fail}

We now consider an arbitrary quantum algorithm fixed independently of the sampled instance and making $q<p$ queries to the quantum evaluation oracle for $C$ in Definition~\ref{def:addition-oracle}, with unrestricted answer and work registers. Its query register holds $N$-bit candidate strings $s$, and we use their block labels $r=\operatorname{par}(s)$ only to describe the objective. The algorithm's state need not lie in the parity subspace. Section~\ref{subsec:discrete-parity-encoding} verifies the oracle correspondence on arbitrary candidate states.

By the definition of $C$ in~\eqref{eq:intro-register-objective}, $c_i$ and $G_i$ for a later block $i$ can affect $C$ only when the earlier blocks satisfy their equations. We compare the algorithm with a computation that keeps its initialization and all operations between queries, but answers query $j$ using a truncated cost. This cost equals $G_i(r_i)+\wt(r_i)$ when some $i<j$ is the first block outside its target. If blocks $1,\ldots,j-1$ all lie in their targets, it instead takes the value $G_j(r_j)+\wt(r_j)$, including when $r_j\in S_j$. It therefore depends only on $A$, $c_1,\ldots,c_j$, and $G_1,\ldots,G_j$, and agrees with $C$ whenever $r_j\notin S_j$.

Write $\Phi$ for the normalized comparison state immediately before query $j$, including the query, answer, and work registers and coherent measurement records. The preceding comparison queries used only $A$ and $\{c_i,G_i\}_{i<j}$. Conditional on these, $\Phi$ is independent of $c_j$, which has $2^k-j$ remaining nonzero choices. The conditioning on the hidden quantities is a step in the proof, not advice supplied to the algorithm. Each fixed candidate string $s$ satisfies $Ar_j(s)=c_j$ for at most one such choice, so
\begin{equation}
 \E_{c_j}\norm{\mathbf 1_{\{r_j\in S_j\}}\Phi}^2
 \leq\frac{1}{2^k-j}.
 \label{eq:intro-conditional-query}
\end{equation}
The projector acts as the identity on the answer and work registers, so their states are unrestricted. The true and truncated quantum evaluation queries agree when $r_j\notin S_j$ and have operator-norm difference at most $2$, so this probability controls the distance added at query $j$ between the true and comparison computations. After $q$ comparison queries, the output is still independent of the next unused syndrome $c_{q+1}$. Combining its chance of satisfying that equation with the state-distance bound gives, over the ensemble, an average probability of success at most the quantity in~\eqref{eq:finite-quantum-bound}:
 \begin{equation*}
  \min\left\{1,\frac{2+8q^2}{2^k-q-1}\right\},
 \end{equation*}
 when the number of queries $q$ satisfies $q < p$, hence falling exponentially in $k$ (which is related to the problem size) for fixed $p$. Section~\ref{sec:discrete-lower-bounds} gives the full argument, allowing arbitrary processing between queries.

For the QAOA circuit, we compare the true and truncated cost operators directly to obtain a bound on every instance. Before cost phase $j$, the truncated costs have acted only on blocks $1,\ldots,j-1$, while every mixer angle preserves the uniform state of each later block. Block $j$ in the comparison state $\Phi$ is therefore still uniform, giving
\[
 \norm{\mathbf 1_{\{r_j\in S_j\}}\Phi}^2
 =2^{-m}|S_j|=2^{-k}.
\]
This identity holds even when all angles depend on the instance. Summing the resulting state-distance bounds and using {the uniform remaining blocks after $q<p$ cost phases gives~\eqref{eq:qaoa-instance-success-bound}}. Proposition~\ref{prop:qaoa-instance-lower-bound} gives the full proof.

The upper bound for $p$-layer QAOA and the lower bound together separate $p$ layers from fewer than $p$ quantum evaluation queries on the same ensemble. {We encode one allowed objective $C_{p,m}$ for each depth and size in a single oracle $F$ shared by all algorithms. We enumerate finite classical and quantum oracle programs with enforced polynomial resource cutoffs, repeating each pair $(p,\mathcal A)$ infinitely often. Sufficiently large cutoffs preserve every polynomial-time solver on the final oracle and bound accessible address lengths independently of oracle values. Quantum candidates use at most $p-1$ total evaluation queries.}

{At each stage, we choose a sufficiently large unary input $1^m$ whose objective addresses are longer than every previously assigned address. We fix all other oracle values through a finite length bound covering this objective and every accessible address. Lemma~\ref{lem:oracle-search-other-addresses} then gives an allowed $C_{p,m}$ on which the current algorithm succeeds with probability at most $1/6$. We assign its entire table and keep every assignment permanent.}

Each stage fixes finitely many objectives, leaving infinitely many larger sizes at every fixed depth. Fixing every accessible address preserves earlier failures, including for superposition queries. Repeated entries use increasing input lengths, so each algorithm has success probability below $2/3$ on infinitely many inputs under the same final $F$. The increasing bounds eventually cover every finite address. The uniform QAOA algorithm succeeds on every allowed objective, so Theorem~\ref{thm:fixed-oracle-search} gives, for every fixed $p\geq1$,
\[
 \mathsf{QAOA}^F[p]\not\subseteq\mathsf{FBQP}^F[p-1].
\]
The same witness and the class inclusions give both strict hierarchies
\[
 \mathsf{QAOA}^F[p-1]\subsetneq\mathsf{QAOA}^F[p],
 \qquad
 \mathsf{FBQP}^F[p-1]\subsetneq\mathsf{FBQP}^F[p].
\]
For the separation with advice (Theorem \ref{thm:short-advice-hierarchy}), we bound the ensemble-averaged success maximized over all permitted advice strings. With advice-length bound $a(m)=\operatorname{polylog}(N)$ on input $1^m$ and $N=(2^p-1)m$, Lemma~\ref{lem:short-advice-average} gives the bound
\[
 (2^{a(m)+1}-1)
 \min\left\{1,\frac{2+8(p-1)^2}{2^k-p}\right\}
 =2^{-\Omega(m)}
 \qquad(p\text{ fixed}).
\]
The single-oracle argument and uniform $p$-layer QAOA in Section~\ref{subsec:short-advice-hierarchy} give, for one oracle $F$ and every fixed $p\geq1$,
\[
 \mathsf{QAOA}^F[p]\not\subseteq
 \mathsf{FBQP}^F[p-1]/\operatorname{polylog}(N).
\]
Lemma~\ref{lem:advice-angle-rounding} justifies encoding rounded optimal angles within the advice budget.

\subsubsection*{Why classical algorithms need exponentially many evaluation queries}

It turns out that an adaptive classical evaluation-query algorithm is obstructed at even the first block. Together with the QAOA upper bound, the classical lower bound gives, for the same oracle,
\begin{align*}
    \mathsf{QAOA}^F[1]\not\subseteq\mathsf{FBPP}^F,
\end{align*}
which is part of Theorem \ref{thm:fixed-oracle-search}.
To minimize $C$, a classical algorithm must output a candidate string whose first-block label belongs to $S_1$. For a queried string $s$, write $r_i=r_i(s)$. When $r_1\notin S_1$, the response depends only on $r_1$, and the evaluation oracle returns
\[
 C(s)=G_1(r_1)+\wt(r_1),
 \qquad r_1\notin S_1.
\]
The algorithm knows $r_1$ and its Hamming weight, so the response reveals $G_1(r_1)$. Values of $G_1$ on distinct cosets of the row space $\mathcal W=\operatorname{row}(A)$ are independent signs sampled uniformly from $\{-1,1\}$.

We classify each query by its first-block label. A repeated label outside $S_1$ returns the same response even when later blocks change, and a label outside $S_1$ in a previously unqueried coset returns a fresh independent sign. These two cases are uninformative. A label in $S_1$ or a distinct label outside $S_1$ in a previously queried coset is potentially informative. These cases exhaust the queries up to the first potentially informative event.

Once the first-block label lies in $S_1$, the objective value can depend on later blocks. A change in the response when later coordinates are varied while $r_1$ is held fixed establishes the constraint $Ar_1=c_1$, and a response of $-2$ establishes $Ar_i=c_i$ for every block, giving an optimal solution. For two distinct queried labels outside $S_1$ in the same row-space coset, the signed translation rule instead gives
\[
 G_1(r+A^{\mathsf T}t)G_1(r)=(-1)^{c_1\cdot t}.
\]
For such a pair, write $d=A^{\mathsf T}t$ and $G_1(r+d)G_1(r)=(-1)^b$ with $b\in\F_2$. The sign product specifies the parity $c_1\cdot t=b$, and every $y\in S_1$ satisfies
\[
 d\cdot y=t\cdot Ay=t\cdot c_1=b.
\]
If correctly identified same-coset pairs give $k$ linearly independent differences, those differences form a basis of $\mathcal W$, and the resulting equations define exactly $S_1$. Gaussian elimination then finds a target label without recovering the original representation $A,c_1$. The sign product alone does not determine whether the labels share a coset, since independent signs from different cosets can also agree or differ. Two distinct labels share a coset exactly when their difference belongs to $\mathcal W$. Our lower bound counts these potentially informative events without assuming that the algorithm recognizes them.

To handle adaptive queries, we fix the algorithm's random coins and generate a comparison run that assigns an independent uniform sign to each distinct first-block label, reusing it on repetition. Its complete transcript is independent of $A$ and the syndromes. We couple it to the real transcript until a query label lies in $S_1$ or two distinct queried labels share a row-space coset. If neither event occurs, the transcripts and final outputs agree, so success still requires the comparison output's first-block label to lie in $S_1$. Thus real success requires either a target hit among the $q$ comparison query labels and the final output, or a same-coset pair among the comparison query labels. The uninformative cases cause no disagreement between the coupled transcripts and add no separate probability term.

We condition on the complete comparison transcript, not on the absence of these events. This fixes the query labels and final output while leaving $A$ and $c_1,\ldots,c_p$ with their original distribution. Each of the at most $q+1$ target candidates has membership probability at most $2^{m-1-k}/(2^{m-1}-1)$. Each of the at most $\binom q2$ nonzero differences between queried labels has row-space membership probability at most $(2^k-1)/(2^{m-1}-1)$. Repeated labels have 0 difference and contribute no pair event. The final output adds a target candidate but no pair event, since it adds no sign observation. A union bound over the target and pair candidates, followed by averaging over the comparison signs and the algorithm's random coins, gives
\[
 \Pr\{\text{classical success}\}
 \leq
 \frac{(q+1)2^{m-1-k}+\binom q2(2^k-1)}{2^{m-1}-1}.
\]
For $k=\lfloor(m-1)/3\rfloor$, this bound requires $\Omega(2^k)=2^{\Omega(m)}$ evaluation queries for any fixed positive ensemble-averaged success probability, with unrestricted computation between queries. For constant $p$, this leads to $2^{\Omega(N)}$ evaluation queries.  The probabilities that specified vectors belong to $S_1$ or $\mathcal W$, and the adaptive coupling, are proved in Sections~\ref{subsec:classical-counting} and~\ref{subsec:classical-adaptive-coupling}.

\subsection{Related Work}
\label{subsec:related-work}

Farhi, Gamarnik, and Gutmann show that shallow QAOA with local pruning cannot find sufficiently large independent sets on sparse random graphs~\cite{FGG2020Typical}. Their argument depends on graph locality, whereas our objectives are general diagonal oracles and our lower bound counts total quantum evaluation queries with unrestricted processing between them. Our lower bound therefore measures the oracle access needed for optimization, rather than elementary-gate depth or the number of QAOA layers when the linear constraints are given explicitly.

Farhi and Harrow show that efficient classical sampling from depth-1 QAOA with explicitly specified local clause costs would collapse the polynomial hierarchy, provided the sampler approximates each output probability to a small relative error~\cite[Sections~6--7]{FH2016}. Their proof establishes $\mathsf{PostQAOA}=\mathsf{PostBQP}$ using postselection gadgets. The sampling-hardness statement concerns the ordinary QAOA output distribution. They leave sampling with small constant total-variation error to future work. Our separation concerns finding an optimal solution with any output distribution that has constant ensemble-averaged success probability, allows unrestricted classical computation between evaluations, and uses quantum evaluation access to general diagonal objectives rather than explicit local clause descriptions. It gives an unconditional classical evaluation-query lower bound and a matching quantum evaluation-query threshold for every fixed depth.

The search construction of Jiang, Rieffel, and Wang already gives a Grover-type oracle advantage using the standard QAOA mixer~\cite{JRW2017}. For the depth-1 optimization results of Montanaro and Zhou~\cite{MZ2024}, Claim~5.1 gives a classical query complexity of $\Theta(n/\log n)$ for finding the hidden planted string $s$ in $C(x)=c(|x\oplus s|)$ when the distinct-valued profile $c$ is known. Their results on other families include comparisons with general-purpose classical solvers. Some planted near-symmetric examples also admit specialized classical recovery. Fin{\v{z}}gar, Leib, and Wybo recover the planted solution from degree-1 Fourier coefficients in a single pass over the explicit clause list~\cite[Section~IV]{FLW2026}. Access to that list gives structure beyond scalar objective values. Our exponential classical lower bound applies to all randomized adaptive algorithms with exact evaluation access and constant average success probability over the ensemble.

More broadly, Leng et al. constructed discrete and continuous oracle optimization problems with polynomial quantum query complexity and classical lower bounds of the form $\exp(n^{\Omega(1)})$ using adiabatic and Schr\"odinger evolution~\cite[Theorems~1.1--1.2]{LWWZ2025}. Zheng extends their discrete result to the standard linear adiabatic path from $-\sum_{i=1}^n X_i$ to a diagonal objective, replacing the earlier Ising mixer by the standard QAOA mixer~\cite[Theorem~3.14]{Zheng2026}. His algorithm runs in polynomial quantum time, whereas classical algorithms need $\exp(n^{\Omega(1)})$ evaluation queries for constant ensemble-averaged success probability. The polynomial time and norm bounds for Zheng's path allow a product-formula discretization into polynomial-depth QAOA with polynomially many cost-phase calls. We obtain a separation at every prescribed constant depth, starting from the uniform state, with an explicitly specified $p$-layer QAOA circuit. We also prove that arbitrary quantum algorithms using fewer than $p$ quantum evaluation queries have vanishing average success probability over the ensemble. For every fixed $p$, the classical lower bound is exponential in the qubit count of this circuit. %

Fourier-based oracle separations are well established, notably through the Forrelation problem of Aaronson and Ambainis~\cite{AA2018}. The adaptivity hierarchy of Girish, Sinha, Tal, and Wu separates $r$ from $r-1$ query rounds for each constant $r\geq2$~\cite{GSTW2024}. Their 1-query-per-round algorithm has advantage depending on $r$. Success amplification uses additional parallel queries without increasing the number of rounds. Our result concerns an optimization relation, counts total quantum evaluation queries, and attains success tending to 1 with exactly $p$ quantum evaluation queries for every fixed $p$. Its purpose is to realize a hierarchy with the fixed objective, mixer, and readout of QAOA, not to introduce the general phenomenon of a quantum query hierarchy.

\subsection*{AI Methodology}
\addcontentsline{toc}{subsection}{AI Methodology}

The authors began by seeking exponential separations between quantum and classical algorithms for continuous optimization. GPT-6.1 Sol developed the objective functions and proofs, initially using Fourier sampling and classical decoding of a hidden period. At the authors' request, the sampler was expressed as one QAOA layer; direct optimization output then required changing the objective, yielding the $p=1$ separation. Subsequent exchanges produced a two-query separation and a general hierarchy, first with nonlocal mixers and then with the Laplacian. The authors next requested an independently defined discrete problem, culminating in the standard transverse-field construction with explicit physical-resource costs. Further exchanges with GPT-6.1 Sol led to the nonuniform results. Claude Opus 5.5 assisted with writing. The authors remain responsible for verifying all proofs and for the correctness of the final mathematical claims. The writing of the paper required substantial human intervention.

\section{The Separating Ensemble and Query Separations}
\label{sec:finite-model}

We now present the formal versions of the main results from Section~\ref{subsec:main-results}. After defining the objective ensemble and evaluation access, we give the QAOA success guarantee and the quantum and classical query bounds in Theorem~\ref{thm:finite-hierarchy}. {We then define the uniform search classes and state their fixed-oracle hierarchies in Theorem~\ref{thm:fixed-oracle-search}. Proposition~\ref{prop:qaoa-instance-lower-bound} bounds QAOA on every instance for all angles. Finally, we define the advised classes and state the separation against polylog advice in Theorem~\ref{thm:short-advice-hierarchy}.} Sections~\ref{sec:discrete-construction}--\ref{app:oracle-search} contain the proofs.

\subsection{The Input Ensemble}
\label{subsec:finite-instances}

The parameters of the input ensemble are the number $p$ of blocks, which is also the QAOA depth, the number $m$ of parity bits in each block, and the number $k$ of hidden linear equations per block. We require
\begin{equation}
 m\geq4,\qquad 1\leq k<m-1,\qquad
 1\leq p\leq2^k-1.
 \label{eq:finite-parameters}
\end{equation}
The condition $p\leq2^k-1$ ensures that $p$ distinct nonzero syndromes exist. We leave $k$ free in the construction and set $k=\lfloor(m-1)/3\rfloor$ in Theorem~\ref{thm:finite-hierarchy}, as in Section~\ref{sec:introduction}.

Each block $i$ contains $m$ groups of qubits, one for each parity bit. The group sizes and total register size are
\begin{equation}
 w_i=2^{p-i},\qquad
 N=m\sum_{i=1}^pw_i=m(2^p-1).
 \label{eq:finite-physical-width}
\end{equation}
Write a candidate string as $s=(s_{i,\ell,a})\in\{0,1\}^N$, where $1\leq i\leq p$, $1\leq\ell\leq m$, and $1\leq a\leq w_i$. Define $\operatorname{par}(s)=(r_1(s),\ldots,r_p(s))$ by
\begin{equation}
 (r_i(s))_\ell=\bigoplus_{a=1}^{w_i}s_{i,\ell,a}.
 \label{eq:finite-parity-map}
\end{equation}
The partition of the bits into blocks and parity groups is known to the algorithm. We call the $pm$ bits of $\operatorname{par}(s)$ parity labels. The component $r_i(s)$ is the block label of block $i$ from Section~\ref{sec:introduction}. The objective depends only on these labels, but queries and outputs use the full candidate string $s$.

All vectors and matrices in the linear constraints are over $\F_2$, with sums taken modulo 2, whereas Hamming weights and objective values are ordinary integers. We choose a full-row-rank hidden matrix so that every target set $S_i$ defined below has density $2^{-k}$, and require even Hamming-weight rows so that complementing a label preserves its constraints. This complement invariance lets later mixer evolutions complement earlier blocks without violating the constraints already satisfied. To define the matrix distribution, write $\mathbf 1\in\F_2^m$ for the all-ones vector and set
\begin{equation}
 E_{\mathrm{even}}
 =\{h\in\F_2^m:h\cdot\mathbf 1=0\}.
 \label{eq:even-space}
\end{equation}
This space has dimension $m-1$. Sample $A\in\F_2^{k\times m}$ uniformly from full-row-rank matrices whose rows belong to $E_{\mathrm{even}}$. Thus $A\mathbf 1=0$. Independently choose an ordered tuple of distinct nonzero syndromes $c_1,\ldots,c_p\in\F_2^k$ uniformly from all such tuples. Define the target sets and their indicator functions by
\begin{equation}
 S_i=\{r\in\F_2^m:Ar=c_i\},\qquad
 M_i(r)=\mathbf 1_{\{r\in S_i\}}.
 \label{eq:finite-targets}
\end{equation}

\begin{lemma}[Size and complement invariance of the targets]
\label{lem:finite-targets}
For every allowed matrix and tuple of syndromes,
\begin{equation}
 |S_i|=2^{m-k},\qquad
 M_i(r+\mathbf 1)=M_i(r).
 \label{eq:finite-target-properties}
\end{equation}
The sets $S_i$ are pairwise disjoint and contain neither $0$ nor $\mathbf 1$.
\end{lemma}
\begin{proof}
Since $A$ has rank $k$, the map $r\mapsto Ar$ is surjective and $\dim\ker A=m-k$. For any $r_i^*\in S_i$,
\[
 S_i=r_i^*+\ker A,\qquad
 |S_i|=|\ker A|=2^{m-k}.
\]
Also,
\[
 A(r+\mathbf 1)=Ar+A\mathbf 1=Ar,
\]
which proves complement invariance. If $r\in S_i\cap S_j$, then $c_i=Ar=c_j$, so $i=j$. Finally, $A0=A\mathbf 1=0$ and each $c_i$ is nonzero.
\end{proof}

The remaining hidden instance data consists of the Boolean functions $G_i:\F_2^m\to\{-1,1\}$. We construct each function from an independent random sign per coset of the row space $\mathcal W=\operatorname{row}(A)$. For every coset $a+\mathcal W$ choose a representative $a$ by a fixed deterministic rule. Conditional on $A$ and the syndromes, sample independent signs uniformly from $\{-1,1\}$,
\[
 \zeta_{i,a+\mathcal W}\in\{-1,1\},
 \qquad 1\leq i\leq p,
\]
for each block and coset. Full row rank makes $A^{\mathsf T}:\F_2^k\to\F_2^m$ injective. Hence every point of $a+\mathcal W$ has a unique expression $a+A^{\mathsf T}t$, and we can define
\begin{equation}
 G_i(a+A^{\mathsf T}t)
 =(-1)^{c_i\cdot t}\zeta_{i,a+\mathcal W},
 \qquad t\in\F_2^k.
 \label{eq:finite-sign-sampling}
\end{equation}
An instance $\mathcal I$ consists of $A$, the ordered syndromes $c_1,\ldots,c_p$, and these coset signs, whereas the oracle will hide the actual values. There are $2^{m-k}$ cosets, so the functions $G_1,\ldots,G_p$ use $p2^{m-k}$ independent random bits in addition to the matrix and syndromes. This sampling process defines the input ensemble over which the quantum and classical lower bounds are given.

\subsection{The Objective and Oracle Access}
\label{subsec:finite-objective}

The optimization task is to output a candidate string $s\in\{0,1\}^N$ whose group parities satisfy all $p$ hidden systems of linear equations. We write this condition as
\begin{equation}
 \mathcal R(\mathcal I,s)=1
 \quad\Longleftrightarrow\quad
 Ar_i(s)=c_i\text{ for every }1\leq i\leq p.
 \label{eq:finite-relation}
\end{equation}
For a string violating at least one constraint, let $j(s)=\min\{i:Ar_i(s)\ne c_i\}$ be its first violated block. We define the signed integer-valued objective
\begin{equation}
 C(s)
 =\begin{cases}
 -2,&\mathcal R(\mathcal I,s)=1,\\
 G_{j(s)}(r_{j(s)}(s))+\wt(r_{j(s)}(s)),
   &\mathcal R(\mathcal I,s)=0.
 \end{cases}
 \label{eq:finite-integer-objective}
\end{equation}
Thus
\begin{equation}
 C:\{0,1\}^N\longrightarrow\{-2,-1,\ldots,m+1\}.
 \label{eq:finite-physical-objective}
\end{equation}

The objective has a unit gap above its known optimum $-2$. Since $G_i\in\{-1,1\}$ and $0\leq\wt(r_i(s))\leq m$, every string violating at least one constraint satisfies
\begin{equation}
 -1\leq C(s)\leq m+1.
 \label{eq:finite-gap}
\end{equation}
Each group in block $i$ has $2^{w_i-1}$ bit strings of each parity. The parity map is therefore surjective, and every parity tuple has the same number of candidate-string preimages,
\begin{equation}
 |\operatorname{par}^{-1}(r)|
 =\prod_{i=1}^p\prod_{\ell=1}^m2^{w_i-1}
 =2^{N-pm}.
 \label{eq:finite-parity-fibers}
\end{equation}
Every $S_i$ is nonempty, and the parity map is surjective, so the minimum is $-2$. Combining this fact with the gap, for $0<\epsilon<1$ we obtain
\begin{equation}
 \{s:C(s)\leq-2+\epsilon\}
 =\{s:C(s)=-2\}
 =\operatorname{par}^{-1}(S_1\times\cdots\times S_p).
 \label{eq:finite-success-event}
\end{equation}
Uniform candidate strings induce independent uniform parity labels, so the fraction of optimal solutions is $(2^{-k})^p$.

Quantum access to $C$ is the (two's complement) addition operation introduced in~\eqref{eq:intro-addition-oracle}.
\begin{definition}[Quantum evaluation oracle]
\label{def:addition-oracle}
 For the integer-valued objective $C$, put $L_C=1+\lceil\log_2(m+2)\rceil$. For every integer answer width $L\geq1$ specified by the algorithm, one quantum query applies
 \begin{equation}
 {O_C^{(L)}\ket{s,a}=\ket{s,a+C(s)\bmod2^L},
 \qquad a\in\{0,\ldots,2^L-1\}.
 \label{eq:finite-value-oracle}
}\end{equation}
\end{definition}
Each invocation counts once towards the oracle call count, independently of its answer width. Every width $L\geq L_C$ represents every value in $[-2,m+1]$ without ambiguity; smaller widths return residues. We write $O_C$ when the width is clear. Answer registers and their known preparations are non-oracle resources; their sizes are polynomially bounded in computational class statements.
 
Section~\ref{subsec:addition-cost-phases} shows that the application of a single QAOA cost phase with any dyadic angle $\theta$ and sufficiently large $L$ can be implemented using one call to the above oracle. Any choice of angle can be efficiently approximated by choosing larger $L$. Hence a QAOA with $p$ layers can be simulated by a quantum algorithm that uses $p$ calls to the above quantum evaluation oracle. While Definition \ref{def:addition-oracle} is not the standard binary quantum evaluation oracle, which XORs the value of $C(s)$ into the answer register, two binary oracle queries can also implement one QAOA cost phase.

A classical evaluation query instead returns the exact signed integer $C(s)$ for a chosen candidate string $s$, with no rounding. Although the objective range grows linearly with $m$, each signed value requires only $O(\log m)$ bits. Neither access model assumes a bound on $C$ independent of $m$. The parameters $m,k,p$ and the partition of the bits into blocks and parity groups are known to the algorithm, whereas $A$, $c_1,\ldots,c_p$, and $G_1,\ldots,G_p$ are hidden. %

First, we express this same objective as a function of the parity labels in Section~\ref{subsec:discrete-common-objective}. {Section~\ref{subsec:discrete-parity-encoding} simulates one quantum evaluation query to $C$ by computing the parity labels coherently into auxiliary qubits, making one evaluation query on those labels with the original answer register, and uncomputing the labels. The original $N$-qubit candidate register is retained throughout. This reproduces $O_C$ on every basis state of the candidate and answer registers, so linearity gives the same simulation on arbitrary superpositions, including states entangled with work registers. It therefore applies also to states outside the parity subspace used in the QAOA analysis.} Section~\ref{sec:discrete-lower-bounds} proves the quantum lower bound directly for quantum evaluation queries to $C$ on arbitrary $N$-qubit states using again the parities of basis strings.

\subsection{Depth and Query Complexity}
\label{subsec:finite-main-theorem}

Every layer uses the standard QAOA mixer on the $N$-qubit problem register,
\begin{equation}
 B=-\sum_{i=1}^p\sum_{\ell=1}^m\sum_{a=1}^{w_i}
   X_{i,\ell,a}.
 \label{eq:finite-physical-mixer}
\end{equation}
Here $X_{i,\ell,a}$ acts on qubit $a$ in group $\ell$ of block $i$ and as the identity on all other qubits. The circuit starts in the unique ground state $\ket{+}^{\otimes N}$, which has eigenvalue $-N$, and $\norm B=N$. The next theorem gives the hierarchy for every fixed $p\geq1$ as $N\to\infty$, with explicit bounds throughout the stated finite-parameter range.

\begin{theorem}
\label{thm:finite-hierarchy}
Fix an integer $p\geq1$. Let $N$ be divisible by $2^p-1$, assume $N\geq7(2^p-1)$, and put $k=\lfloor\frac{1}{3}(N/(2^p-1)-1)\rfloor$. Assume $p\leq2^k-1$, so that $p$ distinct nonzero syndromes can be chosen. The signed integer-valued objectives $C:\{0,1\}^N\to\{-2,-1,\ldots,1+N/(2^p-1)\}$ defined in~\eqref{eq:finite-integer-objective} have known minimum $-2$. They satisfy the following bounds.
\begin{enumerate}
 \item For every allowed objective, the QAOA circuit with instance-independent angles
 \begin{equation}
  \ket{\Psi_p}
  =e^{-i\beta_pB}e^{-i\gamma C}\cdots
   e^{-i\beta_1B}e^{-i\gamma C}
  \ket{+}^{\otimes N},
  \qquad
  \gamma=\pi/2,\quad
  \beta_j=\frac{\pi}{4}\,2^{j-p},
  \label{eq:finite-circuit}
 \end{equation}
 returns a candidate string with $C(s)>-2$ with probability (i.e., failure probability) at most
 \begin{equation}
  \min\{1,16p^3\cdot2^{-k}\}.
  \label{eq:finite-upper-bound}
 \end{equation}
 {The $p$ cost phases use exactly $p$ evaluation queries~\eqref{eq:finite-value-oracle}.}
 \item Every quantum algorithm fixed independently of the sampled instance and using $q<p$ evaluation queries (Definition \ref{def:addition-oracle}) has success probability at most
 \begin{equation}
  \min\left\{1,\frac{2+8q^2}{2^k-q-1}\right\},
  \label{eq:finite-quantum-bound}
 \end{equation}
 averaged over the objective ensemble. This includes arbitrary input-independent initialization, work registers, adaptive operations, final measurements, and classical output rules.
 \item Every randomized adaptive classical algorithm fixed independently of the sampled instance and using $q$ evaluation queries, with unrestricted computation between queries, has success probability at most
 \begin{equation}
  \min\left\{1,
  \frac{(q+1)2^{N/(2^p-1)-1-k}+\binom q2(2^k-1)}{2^{N/(2^p-1)-1}-1}\right\},
  \label{eq:finite-classical-bound}
 \end{equation}
 averaged over the objective ensemble. Constant ensemble-averaged success probability requires $\Omega(2^k)$ queries, equivalently $\Omega(2^{N/[3(2^p-1)]})$. %
For fixed $p$, every such algorithm making $q=2^{o(N)}$ evaluation queries has average success probability at most $2^{-\Omega(N)}$ over the ensemble.
\end{enumerate}
\end{theorem}
The proof of Theorem~\ref{thm:finite-hierarchy} is completed at the end of Section~\ref{subsec:classical-adaptive-coupling}.
For fixed $p$, the QAOA failure bound and the lower-query quantum success bound vanish as $N\to\infty$. For growing $p$, this conclusion is guaranteed when $p^3 2^{-k}\to0$, as discussed below.

For the lower bounds, success means outputting a candidate string with $C(s)=-2$, equivalently achieving additive error $0<\epsilon<1$. Since the QAOA guarantee holds on every allowed input, the first two assertions show that, for every fixed $p\geq1$ and sufficiently large $N$ divisible by $2^p-1$, the worst-case bounded-error quantum evaluation-query complexity is exactly $p$.

With quantum evaluation  access, the circuit~\eqref{eq:finite-circuit} uses $N$ problem-register qubits, $L_C=O(\log m)$ reusable answer qubits, and $p$ quantum evaluation queries. Its known operations include $O(N)$ Hadamard gates for initialization, $O(L_C)$ Clifford gates for the answer state~\eqref{eq:addition-qaoa-kickback}, and $pN$ one-qubit mixer rotations. With exact rotations counted as elementary gates, the non-oracle gate count is $O(pN+L_C)$. Section~\ref{subsec:oracle-search-encoding} gives polynomial-resource finite-gate compilation, including a choice that retains exponentially small failure at fixed $p$.

The first statement of the theorem holds on every allowed cost, whereas both lower bounds average success over the same cost ensemble. The estimates in Theorem~\ref{thm:finite-hierarchy} hold throughout its finite-parameter range, so they also quantify growing depth. The QAOA failure probability~\eqref{eq:finite-upper-bound} and the quantum success bound~\eqref{eq:finite-quantum-bound} both tend to 0 whenever $p^3 2^{-k}\to0$. This condition implies $p2^{-k}\to0$ and
\[
 \sup_{0\leq q<p}
 \frac{2+8q^2}{2^k-q-1}
 \leq\frac{2+8p^2}{2^k-p}
 \longrightarrow0.
\]
To verify the limit, write
\[
 \frac{2+8p^2}{2^k-p}
 =\frac{2^{1-k}+8p^2 2^{-k}}{1-p2^{-k}}
 \longrightarrow0.
\]
Since $k=N/[3(2^p-1)]+O(1)$, the condition $p^3 2^{-k}\to0$ is equivalent to $N/(2^p-1)-9\log_2p\to\infty$. The classical lower bound remains $2^{\Omega(N/(2^p-1))}$, giving $2^{\Omega(N)}$ at fixed $p$ and $2^{\Omega(N^{1-\alpha})}$ when $p=\alpha\log_2N+O(1)$ for fixed $0<\alpha<1$. The $O(pN)$ mixer-rotation count holds throughout the finite-parameter range. Since $N\geq7(2^p-1)$ implies $p=O(\log N)$, this is $O(N\log N)$ elementary non-oracle gates when exact rotations are counted as elementary gates.

\subsection{Polynomial-Time Oracle Search Hierarchy}
\label{subsec:oracle-search-classes}
\label{subsec:fixed-oracle-results}

We formulate the ensemble results as a hierarchy of uniform search classes relative to one fixed oracle. In this formulation, the algorithm receives a known classical input string $x$, accesses the hidden objective through $F$, and returns a classical candidate string $s$.  We first define the oracle access and classes, then give the witness encoding and hierarchy theorem.

Let $F:\{0,1\}^*\to\mathbb Z$ be a fixed integer-valued function with a known polynomial bound on its value bit length. As in Definition~\ref{def:addition-oracle}, quantum evaluation access uses modular addition. For address length $\ell$ and an $L$-qubit answer register, one query acts as
\begin{equation}
 O_F^{(\ell,L)}\ket{z,a}
 =\ket{z,a+F(z)\bmod2^L},
 \qquad z\in\{0,1\}^{\ell},\quad 0\leq a<2^L.
 \label{eq:global-evaluation-oracle}
\end{equation}
Each invocation, inverse invocation, or supplied quantum-controlled invocation counts once. All calls, including classical evaluations within a quantum algorithm and queries used for parameter selection or additional executions, share the same total budget. Address and answer widths and all other resources are polynomially bounded in the known input length. A sufficiently large answer width represents the signed value without ambiguity; smaller widths return its residue. Classical evaluation access returns $F(z)$ exactly. The only supplied quantum oracle operations are these evaluation calls; the uniform algorithms receive no hidden-instance advice.

An oracle optimization problem specifies, from a known classical input $x$, a polynomially bounded (in $\lvert x\rvert$) candidate-register size $N(x)$, polynomially bounded query-register size $\ell(x)$, and a polynomial-time computable injective address encoding $e_x:\{0,1\}^{N(x)}\to\{0,1\}^{\ell(x)}$.  Its objective is
\[
 C_x(s)={F(e_x(s))},
 \qquad \min_{s\in\{0,1\}^{N(x)}}C_x(s)=-2.
\]
Hence, for each classical input $x$, $e_x$ maps the candidate string $s$ to the oracle query address $e_x(s)$ so that $F(e_x(s)) = C_x(s)$. The known parameters and encoding are independent of hidden oracle values. The required output is an $N(x)$-bit string $s$ with $F(e_x(s))=-2$. Success with bounded error means probability at least $2/3$ for every classical input $x$ in the specified problem. We identify the problem with its relation of valid classical-input and candidate-string pairs $(x, s)$, where the relation records whether the output of the algorithm is valid.

The algorithms in Definition~\ref{def:oracle-search-classes} are uniform and have polynomial resource bounds in $|x|$. Uniform quantum computation uses a fixed finite inverse-closed Clifford+$\mathrm T$ gate set and the specified oracle operations. In particular, the known Clifford gates are exact. For \emph{uniform algorithms}, a single polynomial-time procedure generates the non-oracle computation from the known classical input $x$. The procedure may use $x$ and its length to choose the circuit dimensions and compilation accuracy.  These uniform algorithms receive no advice depending on hidden oracle values. However, the operations may be controlled by records of previously counted queries.

\begin{definition}[Oracle-relative search classes]
\label{def:oracle-search-classes}
For each fixed integer $t\geq0$, define the following classes of oracle search problems using quantum evaluation access~\eqref{eq:global-evaluation-oracle} and exact classical evaluation access.
\begin{enumerate}
 \item $\mathsf{FBPP}^F$ consists of the problems solved with bounded error by randomized polynomial-time classical algorithms with exact value access to $F$.
 \item $\mathsf{FBQP}^F[t]$ consists of the problems solved with bounded error by uniform polynomial-time quantum algorithms making at most $t$ total quantum evaluation queries~\eqref{eq:global-evaluation-oracle}. Ancillas, intermediate measurements, adaptive oracle-independent control rules, and oracle-free classical preprocessing and output processing are allowed. Every access to $F$ is a counted invocation.
 \item $\mathsf{QAOA}^F[t]$ consists of the problems solved with bounded error by one uniform QAOA execution with at most $t$ layers. Its ideal candidate state is~\eqref{eq:qaoa-ansatz}, using $C_x$ in every layer and the standard mixer on its $N(x)$ candidate qubits. A polynomial-time classical procedure computes the layer count, mixer angles, and integers $L_j\geq2$ and $0\leq h_j<2^{L_j}$ from $x$ alone, independently of hidden oracle values. The cost angles satisfy $\gamma_j=2\pi h_j/2^{L_j}$. To implement that cost operator, compute the known address $e_x(s)$, apply one quantum evaluation query with an $L_j$-qubit Fourier answer state having amplitudes $2^{-L_j/2}e^{2\pi i h_j a/2^{L_j}}$, and uncompute the address. The answer state is unchanged in the ideal execution. Thus each layer uses one evaluation query; answer, address, and work registers do not participate in the mixer. Oracle-free classical preprocessing and output processing are allowed, but no other oracle calls are made.
\end{enumerate}
Known mixer rotations and Fourier answer-state preparations are compiled into the fixed finite gate set at a chosen inverse-polynomial total error. Fourier states over $\mathbb Z/2^{L_j}\mathbb Z$ are products of known one-qubit states, so their preparation uses polynomial non-oracle resources. The compiled execution, not just its ideal state, must return a valid candidate output $s$ with probability at least $2/3$ on every input $x$. This is the exact dyadic convention of Lemma~\ref{lem:addition-cost-simulation}; Lemma~\ref{lem:addition-angle-approximation} separately approximates arbitrary specified cost angles with the same query count. Our witnesses use the cost angle $\gamma_j=\pi/2$, with exact Clifford gates to prepare the required Fourier state in the answer register to convert evaluation queries to cost phases via ~\eqref{eq:addition-qaoa-kickback}.
\end{definition}

The parameter $t$ in $\mathsf{QAOA}^F[t]$ bounds the number of layers in a single execution and thereby its quantum evaluation-query count. Amplification or parameter selection does not allow uncounted oracle access. Consequently,
\begin{equation}
 \mathsf{QAOA}^F[t-1]
 \subseteq\mathsf{QAOA}^F[t]
 \subseteq\mathsf{FBQP}^F[t],
 \qquad t\geq1.
 \label{eq:oracle-search-inclusions}
\end{equation}
The inclusion $\mathsf{QAOA}^F[0]\subseteq\mathsf{FBQP}^F[0]$ also holds, since a 0-layer execution and its oracle-free output processing make no queries.

We encode one allowed objective of each size and depth into a single integer-valued oracle. The known classical input specifies the size, while the hidden oracle values determine the objective instance. Fix $p\geq1$ and use unary inputs $x=1^m$, so the classical input length is $n=m$. Fixing $p$ makes the problem register polynomial in the unary input length, since its width $N=m(2^p-1)$ is linear in $m$. Choose the threshold
\begin{equation}
 \kappa_p=\min\{h\geq1:2^h\geq192p^3\},
 \qquad m_0(p)=3\kappa_p+1.
 \label{eq:oracle-search-threshold}
\end{equation}
For $m\geq m_0(p)$ set $k=\lfloor(m-1)/3\rfloor$, and let $\mathcal E_{p,m}$ be the ensemble of integer objectives on candidate strings from Section~\ref{subsec:finite-instances}.

For every $p\geq1$ and $m\geq m_0(p)$, choose an objective $C_{p,m}\in\mathcal E_{p,m}$. Give it the addresses
\begin{equation}
 \operatorname{enc}(p,m,s)=1^p0\,1^m0\,s,
 \qquad |s|=m(2^p-1),
 \qquad \ell_p(m)=p+2+2^p m.
 \label{eq:oracle-search-addresses}
\end{equation}
These encodings are injective, have disjoint address sets for different pairs $(p,m)$, and are computable in polynomial time for fixed $p$. Define a global oracle by
\begin{equation}
 F(z)=
 \begin{cases}
 C_{p,m}(s),&z=\operatorname{enc}(p,m,s)\text{ is valid},\\
 -2,&\text{otherwise}.
 \end{cases}
 \label{eq:oracle-search-global-values}
\end{equation}
Since $|C_{p,m}(s)|\leq m+1$ and $m\geq7$, we have $|F(z)|\leq2(|z|+1)$. 
The nontrivial classical inputs are the unary strings $x=1^m$ with $m\geq m_0(p)$. Such a string specifies only the size parameter $m$; the algorithm then accesses the values of the hidden objective $C_{p,m}$ through the oracle $F$. Its task is to output an optimal candidate string $s$ of length $m(2^p-1)$.

Define the Boolean relation $R_p^F(x,s)$ on pairs of binary strings. For a nontrivial classical input $x=1^m$, set
\begin{equation}
 R_p^F(1^m,s)=1
 \quad\Longleftrightarrow\quad
 |s|=m(2^p-1)\quad\text{and}\quad
 F(\operatorname{enc}(p,m,s))=-2,
 \qquad m\geq m_0(p).
 \label{eq:oracle-search-relation}
\end{equation}
If $x = 1^{m}$ with $m \geq m_0(p)$, but $s$ fails either condition above, then $R^{F}_p(1^{m}, s) = 0$. However, every other binary classical input $x$ (called a trivial input) is assigned a trivial task: $R_p^F(x,s)=1$ exactly when $s$ is the empty string, and $R_p^F(x,s)=0$ otherwise.

Every nontrivial classical input has an optimal candidate, and every trivial classical input has the empty string as its unique valid output. Thus $R_p^F$ is a total relation. It is also polynomially balanced (i.e. valid outputs have polynomially bounded length in $\lvert x\rvert$), since valid outputs have length $(2^p-1)|x|$ on nontrivial classical inputs and length zero on trivial ones. A proposed output can be verified with at most one classical evaluation query.

On a nontrivial classical input $x=1^m$, the QAOA objective is $C_x(s)=F(\operatorname{enc}(p,m,s))$. To express the trivial tasks in the same optimization formulation, set $N(x)=0$. The sole candidate is then the empty string, which we map to the empty oracle address, namely the bit string of length zero. By the default rule defining $F$ \eqref{eq:oracle-search-global-values}, its value at this address is $-2$, so the corresponding objective is constant with value $-2$. The algorithm returns the empty string without making an oracle query.

By Theorem \ref{thm:finite-hierarchy}, there is a uniform QAOA algorithm that succeeds for every allowed choice of the objectives $C_{p,m}$. To obtain a separation from all uniform algorithms at once, we choose these objectives by diagonalization against the ensemble-averaged lower bounds.

\begin{theorem}[A fixed-oracle hierarchy of search problems]
\label{thm:fixed-oracle-search}
There is a single oracle $F$ of the form~\eqref{eq:oracle-search-global-values} such that, for every fixed $p\geq1$,
\begin{equation}
 R_p^F\in\mathsf{QAOA}^F[p],
 \qquad R_p^F\notin\mathsf{FBQP}^F[p-1],
 \qquad R_p^F\notin\mathsf{FBPP}^F.
 \label{eq:oracle-search-separations}
\end{equation}
Every algorithm meeting the computational requirements of $\mathsf{FBQP}^F[p-1]$ or $\mathsf{FBPP}^F$ in Definition~\ref{def:oracle-search-classes} has success probability below $2/3$ on the nontrivial input $x=1^m$ for infinitely many $m$. Consequently, the same oracle gives the strict hierarchies
\begin{equation}
 \mathsf{QAOA}^F[p-1]\subsetneq\mathsf{QAOA}^F[p],
 \qquad
 \mathsf{FBQP}^F[p-1]\subsetneq\mathsf{FBQP}^F[p].
 \label{eq:formal-uniform-hierarchies}
\end{equation}
Together with~\eqref{eq:oracle-search-inclusions}, these witness separations prove Theorem~\ref{thm:informal-oracle-search}.
\end{theorem}

Section~\ref{subsec:oracle-search-encoding} constructs the implemented uniform QAOA solver, and Section~\ref{subsec:oracle-search-diagonalization} chooses the oracle that defeats all lower-query uniform solvers and polynomial-time classical solvers.

\subsection{Lower Bound for QAOA with Arbitrary Angles}
The quantum lower bound in Theorem~\ref{thm:finite-hierarchy} allows arbitrary dependence on the known $N,p$, with the algorithm fixed independently of the sampled objective. However, that lower bound does not apply to QAOA algorithms that may utilize angles that are chosen to maximize the per-instance success probability. The following provides a strengthening of the lower bound for standard QAOA, showing that if we directly output the results from measuring the QAOA state, then no choice of angles can improve the success probability if insufficiently many queries are made. In particular, with insufficiently many queries, for any fixed allowed instance the success probability falls exponentially for any choice of angles.

\begin{proposition}[QAOA lower bound on every instance]
\label{prop:qaoa-instance-lower-bound}
Fix any allowed objective instance and $0\leq q<p$. For arbitrary real angle vectors $\boldsymbol\beta,\boldsymbol\gamma\in\mathbb R^q$, consider the QAOA state
\begin{equation}
 \ket{\Psi_q(\boldsymbol\beta,\boldsymbol\gamma)}
 =e^{-i\beta_qB}e^{-i\gamma_qC}\cdots
   e^{-i\beta_1B}e^{-i\gamma_1C}\ket+^{\otimes N}.
 \label{eq:qaoa-instance-ansatz}
\end{equation}
Its computational-basis measurement satisfies
\begin{align}
 \sup_{\boldsymbol\beta,\boldsymbol\gamma\in\mathbb R^q}
 \Pr\{C(s)=-2\}
 &\leq\min\left\{1,
   \left(2q\,2^{-k/2}+2^{-(p-q)k/2}\right)^2\right\}\notag\\
 &\leq\min\{1,(2q+1)^2\,2^{-k}\}.
 \label{eq:qaoa-instance-success-bound}
\end{align}
The angles may be chosen with full knowledge of $A$, $c_1,\ldots,c_p$, and $G_1,\ldots,G_p$. For $q=0$, the success probability is exactly $2^{-pk}$.
\end{proposition}

For the choice $k=\lfloor\frac{1}{3}(N/(2^p-1)-1)\rfloor$ in Theorem~\ref{thm:finite-hierarchy} and every fixed $p\geq1$, Proposition~\ref{prop:qaoa-instance-lower-bound} gives
\begin{equation}
 \sup_{\mathcal I}\ \sup_{0\leq q<p}\
 \sup_{\boldsymbol\beta,\boldsymbol\gamma\in\mathbb R^q}
 \Pr\{C(s)=-2\}
 \leq(2p-1)^2\,2^{-k}=2^{-\Omega(N)}.
 \label{eq:qaoa-instance-fixed-depth}
\end{equation}
The first supremum is over all allowed instances at the fixed parameters. Thus even angles maximizing the success probability, or minimizing the expected objective value, cannot give constant success probability with fewer than $p$ QAOA layers on any instance. By~\eqref{eq:finite-success-event}, the same statement holds for additive error $0<\epsilon<1$. Section~\ref{subsec:qaoa-instance-lower-bound} proves Proposition~\ref{prop:qaoa-instance-lower-bound} by showing that unused blocks remain uniform in the comparison computation.
\subsection[Separation Against Polylog Advice]{Separation Against Polylog Advice}
\label{subsec:nonuniform-oracle-results}

{For a suitable single oracle $F$ and every fixed $p\geq1$, we separate uniform $p$-layer QAOA from polynomial-time quantum algorithms making fewer than $p$ total evaluation queries with polylogarithmic classical advice. Choosing angles from $N,p$ alone gives one angle vector shared by the objective ensemble at that size; such a vector may maximize ensemble-averaged success. The advice here permits the stronger choice of rounded angles optimized separately for the particular encoded objective $C_{p,m}$, since it may depend on the entire $F$ (Lemma~\ref{lem:advice-angle-rounding}).}

Both this result and the preceding proposition therefore allow objective-specific angle choices. The proposition bounds direct candidate readout on every allowed objective. The advice separation allows polynomial-time oracle-free output processing and concerns the objectives of one suitable fixed oracle. It also covers uniformly implemented polynomial-time quantum ansatz families whose entire nonuniform configuration fits the advice budget. The proof bounds success maximized over the permitted advice strings before averaging over objectives.

We first define the advised classes, retaining the prescribed candidate width and one advice string per classical input length.

\begin{definition}[Polylogarithmic classical advice]
\label{def:short-advice-classes}
For a prescribed oracle optimization problem, let $N(x)$ be its candidate width and write $n=|x|$ for the known classical input length. The width parameter at input length $n$ is
\[
 N(n)=\max_{x\in\{0,1\}^n}N(x).
\]
We write $N$ for $N(n)$ in the advice bounds and class names. For each fixed $t\geq0$, $\mathsf{FBQP}^F[t]/\operatorname{polylog}(N)$ extends $\mathsf{FBQP}^F[t]$ from Definition~\ref{def:oracle-search-classes} by a sequence of classical advice strings $(a_n)_{n\geq0}$ satisfying, for fixed positive integers $c,d$,
\begin{equation}
 |a_n|\leq A_{c,d}(N):=c\lceil\log_2(N+2)\rceil^d.
 \label{eq:short-advice-length}
\end{equation}
\end{definition}
One string $a_n$ is shared by all $x$ of length $n$ and may depend on the entire fixed oracle $F$. The quantum computation is specified by a uniform classical control program that reads $(x,a_n)$, generates the finite-gate operations and adaptive control rules, and processes measurement outcomes. The advice may be used throughout the computation. At most $t$ total quantum evaluation calls are allowed, counting inverse, controlled, adaptive, classical, and parameter-selection calls. The constants $c,d$ and the polynomial resource bound may depend on the control program and fixed $t$, but not on $n$ or $N$. Time and other non-oracle resources remain polynomially bounded in $n$.

The index $n$ specifies how advice is shared, while its contents may depend on $F$. For fixed $p,m$, different possible objectives $C_{p,m}$ may receive different advice strings for the same fixed control program, within the same bit budget. These objective choices correspond to different oracles (each oracle $F$ fixes one objective for every pair $(p,m)$). Once $F$ is fixed, that program receives one string $a_m$ at classical input length $m$, shared by all inputs of that length. Since $1^m$ is the only nontrivial input at that length and $N=(2^p-1)m$, this string may encode angles optimized for its particular objective. Theorem~\ref{thm:short-advice-hierarchy} bounds every permitted string, including choices made with full knowledge of $F$.

Define $\mathsf{QAOA}^F[t]/\operatorname{polylog}(N)$ by adding the same advice to the single-execution QAOA model in Definition~\ref{def:oracle-search-classes}. The classical control program uses $(x,a_n)$ to configure and compile the layer count and angles and to produce the final output $s$ from $x$, the advice $a_n$ and the measurement result. Its classical preprocessing and output processing are oracle-free. The candidate size, objective, address encoding, uniform candidate initialization, and standard mixer are the prescribed data of the problem, independent of advice. Each layer makes one evaluation query with the cost-angle encoding from that definition; there are no other oracle calls or candidate operations. Both classes use the same fixed finite gate set and require success at least $2/3$ for the implemented execution on every $x$ with its prescribed advice.

For each control program, a single explicit polynomial in $|x|$ bounds the total running time, circuit size, workspace, and address- and answer-register lengths for every permitted advice string. This bound includes reading the advice, generating and compiling the quantum operations, and processing measurement outcomes and the final output. The algorithm halts before exceeding any resource bound or query budget, leaving a solver that already meets these bounds unchanged on its prescribed advice. The classes are unions over the finite control programs, their polynomial resource bounds, and the integers $c,d$.

Ignoring advice embeds each uniform class in its polylog-advice extension. The layer and query budgets are upper bounds, so both families are nested, and
\begin{equation}
 \mathsf{QAOA}^F[t]/\operatorname{polylog}(N)
 \subseteq\mathsf{FBQP}^F[t]/\operatorname{polylog}(N),
 \qquad t\geq0.
 \label{eq:short-advice-inclusion}
\end{equation}

The following theorem gives a non-inclusion result between QAOA without advice and polynomial-time quantum algorithms with polylog advice. Its witness is $R_p^F$, with candidate width $N=(2^p-1)m$ on input $1^m$: a uniform $p$-layer QAOA algorithm solves it, but no polynomial-time quantum algorithm with polylog advice and fewer evaluation queries does.

\begin{theorem}[QAOA separation against polylog advice]
\label{thm:short-advice-hierarchy}
There is a single choice of $F$ in Theorem~\ref{thm:fixed-oracle-search} such that all its conclusions hold and, for every fixed $p\geq1$,
\begin{equation}
 \mathsf{QAOA}^F[p]\not\subseteq
 \mathsf{FBQP}^F[p-1]/\operatorname{polylog}(N).
 \label{eq:short-advice-noninclusion}
\end{equation}
The non-inclusion is witnessed by
\begin{equation}
 R_p^F\in\mathsf{QAOA}^F[p],\qquad
 R_p^F\notin\mathsf{FBQP}^F[p-1]/\operatorname{polylog}(N).
 \label{eq:short-advice-separation}
\end{equation}
More precisely, for each fixed uniform quantum algorithm $\mathcal{A}$ with enforced polynomial resource bound, using at most $p-1$ total evaluation queries, and each fixed $c,d$, all sufficiently large $m$ satisfy
\begin{equation}
 \max_{|u|\leq A_{c,d}(N)}
 \Pr\{R_p^F(1^m,\mathcal A^F(1^m,u))=1\}
 \leq 2^{-m/12}.
 \label{eq:short-advice-success-bound}
\end{equation}
The threshold may depend on $F,p,\mathcal A$, its resource bound, and $c,d$.
\end{theorem}

As consequences of the same witness, nesting and~\eqref{eq:short-advice-inclusion} give the advised hierarchies
\begin{equation}
 \begin{aligned}
 \mathsf{QAOA}^F[p-1]/\operatorname{polylog}(N)
 &\subsetneq\mathsf{QAOA}^F[p]/\operatorname{polylog}(N),\\
 \mathsf{FBQP}^F[p-1]/\operatorname{polylog}(N)
 &\subsetneq\mathsf{FBQP}^F[p]/\operatorname{polylog}(N).
 \end{aligned}
 \label{eq:short-advice-hierarchies}
\end{equation}

Section~\ref{subsec:short-advice-hierarchy} proves the non-inclusion by choosing the encoded objectives independently and bounding the maximum success over the permitted advice strings. The same oracle also realizes the preceding uniform separations. Lemma~\ref{lem:advice-angle-rounding} shows that, at fixed depth, logarithmic advice suffices to describe approximations to optimal instance-dependent QAOA angles with vanishing implementation error.

Sections~\ref{sec:discrete-construction}, \ref{sec:discrete-lower-bounds}, and~\ref{sec:discrete-classical-lower-bound} prove, respectively, the QAOA, quantum-query, and classical-query guarantees of Theorem~\ref{thm:finite-hierarchy}; Section~\ref{subsec:qaoa-instance-lower-bound} also proves Proposition~\ref{prop:qaoa-instance-lower-bound}. Section~\ref{app:oracle-search} proves Theorems~\ref{thm:fixed-oracle-search} and~\ref{thm:short-advice-hierarchy}, including their implemented finite-gate success guarantees.

 \section{Why \texorpdfstring{$p$}{p} QAOA Layers Suffice}
\label{sec:discrete-construction}

{{This section proves the QAOA guarantee in the first assertion of Theorem~\ref{thm:finite-hierarchy}.}} We first prove the {{$p$-evaluation-query guarantee}}  for the simpler objective $C_{\mathrm H}$ from Section~\ref{subsec:proof-overview}, then realize the same query threshold with QAOA for the objective $C$. Section~\ref{subsec:discrete-fourier-support} establishes the Fourier support of $G_i$ on $S_i$. In Section~\ref{subsec:discrete-hadamard-algorithm}, we bound the change caused by assigning value $-2$ on each target and analyze the algorithm that applies a Hadamard transform to block $j$ after query $j$. We then add the Hamming-weight term needed by the mixer evolution (Section~\ref{subsec:discrete-one-block}) and prove the failure bound~\eqref{eq:finite-upper-bound} for the circuit~\eqref{eq:finite-circuit} on every allowed cost instance. 

For the QAOA realization, we express the objective on parity labels and identify where its cost phase agrees with the cost phase of block $j$ (Section~\ref{subsec:discrete-common-objective}). The parity representation gives block $i$ mixer weight $w_i$, allowing us to choose a mixer schedule that preserves earlier constraints (Sections~\ref{subsec:discrete-parity-encoding} and~\ref{subsec:discrete-schedule}). The objective couples the blocks, so the actual circuit state need not be a product. In Section~\ref{subsec:discrete-accumulated-error}, we compare it with product states that follow this schedule, sum the distances added in successive layers, and convert the final distance into the failure bound.

{For simplicity, and because the goal of this section is to provide an upper bound, we analyze algorithms directly applying cost phases $e^{-i\theta C}$, where $\theta$ is dyadic. Section \ref{subsec:addition-cost-phases} shows that any such algorithm using $p$ cost phases can be simulated by another quantum algorithm making $p$ queries to the quantum evaluation oracle in Definition \ref{def:addition-oracle}.}

\subsection{Fourier Support on the Target Sets}
\label{subsec:discrete-fourier-support}

The translation rule for $G_i$ is what confines its Fourier support to $S_i$. We first give the following identity together with the independence of the sampled signs, which will also be used in the classical lower bound.

\begin{lemma}[Translation identities and conditional independence]
\label{lem:discrete-signs}
For every fixed allowed $A$ and tuple of syndromes,
\begin{equation}
 G_i(r+A^{\mathsf T}t)=(-1)^{c_i\cdot t}G_i(r)
 \qquad(r\in\F_2^m,\ t\in\F_2^k).
 \label{eq:discrete-translation}
\end{equation}
Each fixed $G_i(r)$ is uniformly distributed on $\{-1,1\}$. Values on distinct cosets of $\mathcal W=\operatorname{row}(A)$ are independent, and the functions $G_i$ for distinct blocks are independent. In particular,
\begin{equation}
 \E[G_i(r)G_i(s)\mid A,c_i]
 =\begin{cases}
 (-1)^{c_i\cdot t},&r+s=A^{\mathsf T}t,\\
 0,&r+s\notin\mathcal W.
 \end{cases}
 \label{eq:discrete-sign-covariance}
\end{equation}
\end{lemma}
\begin{proof}
Write $r=a+A^{\mathsf T}u$ in its unique coset representation. Then
\begin{align*}
 G_i(r+A^{\mathsf T}t)
 &=G_i(a+A^{\mathsf T}(u+t))\\
 &=(-1)^{c_i\cdot(u+t)}\zeta_{i,a+\mathcal W}\\
 &=(-1)^{c_i\cdot t}G_i(r).
\end{align*}
The value at a fixed point is a fixed sign times the uniformly sampled sign assigned to its coset. Distinct cosets and distinct blocks use independent sampled signs. If $s=r+A^{\mathsf T}t$, then
\[
 G_i(r)G_i(s)=(-1)^{c_i\cdot t}G_i(r)^2
 =(-1)^{c_i\cdot t}.
\]
If $r+s\notin\mathcal W$, the two values use different coset signs and have 0 product expectation. These arguments prove~\eqref{eq:discrete-sign-covariance}. Independence follows from the sampling rule.
\end{proof}

The Fourier calculation uses only~\eqref{eq:discrete-translation}. We normalize the Fourier coefficients by an average,
\begin{equation}
 \widehat G_i(y)=2^{-m}\sum_{r\in\F_2^m}
      (-1)^{y\cdot r}G_i(r).
 \label{eq:discrete-walsh-coefficients}
\end{equation}
With this normalization, applying the Hadamard transform to $2^{-m/2}\sum_rG_i(r)\ket r$ produces output amplitudes $\widehat G_i(y)$.

\begin{lemma}[Fourier support on the target set]
\label{lem:discrete-walsh-support}
For every allowed $G_i$,
\begin{equation}
 \widehat G_i(y)=0\quad\text{if }Ay\ne c_i,
 \qquad
 \sum_{y\in S_i}|\widehat G_i(y)|^2=1.
 \label{eq:discrete-walsh-support}
\end{equation}
\end{lemma}
\begin{proof}
Translation is a permutation of $\F_2^m$. For every $t\in\F_2^k$, a change of summation variable and~\eqref{eq:discrete-translation} give
\begin{align*}
 \widehat G_i(y)
 &=2^{-m}\sum_r(-1)^{y\cdot(r+A^{\mathsf T}t)}
         G_i(r+A^{\mathsf T}t)\\
 &=(-1)^{y\cdot A^{\mathsf T}t+c_i\cdot t}
          2^{-m}\sum_r(-1)^{y\cdot r}G_i(r)\\
 &=(-1)^{(Ay+c_i)\cdot t}\widehat G_i(y).
\end{align*}
If $Ay+c_i\ne0$, there is a $t$ with $(Ay+c_i)\cdot t=1$. The last identity then says $\widehat G_i(y)=-\widehat G_i(y)$, proving the support assertion.

For normalization, character orthogonality gives
\[
 \sum_{y\in\F_2^m}(-1)^{y\cdot(r+s)}
 =2^m\mathbf 1_{\{r=s\}}.
\]
Since $G_i$ is real and $G_i(r)^2=1$,
\begin{align*}
 \sum_y|\widehat G_i(y)|^2
 &=2^{-2m}\sum_{r,s}G_i(r)G_i(s)
         \sum_y(-1)^{y\cdot(r+s)}\\
 &=2^{-m}\sum_rG_i(r)^2=1.
\end{align*}
All terms outside $S_i$ vanish, so the mass on $S_i$ is 1.
\end{proof}

In particular, $\widehat G_i(0)=0$ because $c_i\ne0$. The probabilities $|\widehat G_i(y)|^2$ need not be uniform on $S_i$. Every outcome in $S_i$ satisfies block $i$'s constraints, so support on $S_i$ is sufficient.

\subsection{Solving the Constraints with Hadamard Transforms}
\label{subsec:discrete-hadamard-algorithm}

We first use this Fourier structure to construct an algorithm for the simpler objective from the proof overview in Section~\ref{subsec:proof-overview}. The candidate register has $pm$ qubits, with labels $r=(r_1,\ldots,r_p)\in(\F_2^m)^p$. Let $j(r)$ be the first index with $r_i\notin S_i$, when such an index exists. Define
\[
 \begin{aligned}
 F_{i,\mathrm H}(r_i)&=
 \begin{cases}
 -2,&r_i\in S_i,\\
 G_i(r_i),&r_i\notin S_i,
 \end{cases}\\
 C_{\mathrm H}(r)&=
 \begin{cases}
 -2,&r_i\in S_i\text{ for every }i,\\
 G_{j(r)}(r_{j(r)}),&\text{otherwise}.
 \end{cases}
 \end{aligned}
\]
The minimum set of $C_{\mathrm H}$ is $S_1\times\cdots\times S_p$. {{We analyze the cost operators $e^{-i\theta C_{\mathrm H}}$ at classically specified angles $\theta$. At $\theta=\pi/2$, each is implemented by one quantum evaluation query to $C_{\mathrm H}$ with a two-qubit Fourier answer state, by the kickback calculation in Section~\ref{subsec:addition-cost-phases}.}} The block costs $F_{i,\mathrm H}$ are used only in the analysis. Throughout this subsection, set $\gamma=\pi/2$ and $\ket u=\ket+^{\otimes m}$.

\begin{lemma}[A single query algorithm]
\label{lem:discrete-hadamard-block}
For every allowed cost, the state
\[
 \ket{\eta_i}=\mathsf H^{\otimes m}e^{-i\gamma F_{i,\mathrm H}}\ket u
\]
satisfies
\[
 \sum_{y\notin S_i}|\langle y|\eta_i\rangle|^2\leq4\cdot2^{-k}.
\]
\end{lemma}
\begin{proof}
Since $e^{-i\gamma G_i(r)}=-iG_i(r)$ with our choice of $\gamma = \pi/2$, Lemma~\ref{lem:discrete-walsh-support} gives
\[
 \mathsf H^{\otimes m}e^{-i\gamma G_i}\ket u
 =-i\sum_{y\in S_i}\widehat G_i(y)\ket y.
\]
The functions $F_{i,\mathrm H}$ and $G_i$ agree outside $S_i$. Unitarity of the Hadamard transform therefore gives
\[
 \begin{aligned}
 &\norm{\ket{\eta_i}-\mathsf H^{\otimes m}e^{-i\gamma G_i}\ket u}^2\\
 &\quad=\norm{(e^{-i\gamma F_{i,\mathrm H}}-e^{-i\gamma G_i})\ket u}^2\\
 &\quad=2^{-m}\sum_{r\in S_i}|e^{2i\gamma}-e^{-i\gamma G_i(r)}|^2
 \leq4\cdot2^{-k}.
 \end{aligned}
\]
The last step uses $|S_i|/2^m=2^{-k}$ and the bound of two on the difference of two unit-modulus phases. The comparison state has no amplitude outside $S_i$, so projection onto those labels yields
\[
 \sum_{y\notin S_i}|\langle y|\eta_i\rangle|^2
 \leq\norm{\ket{\eta_i}-\mathsf H^{\otimes m}e^{-i\gamma G_i}\ket u}^2
 \leq4\cdot2^{-k}.
\]
\end{proof}

We now use the same objective in every query. Initialize the register in $\ket u^{\otimes p}$. For $j=1,\ldots,p$,{{ apply $e^{-i\gamma C_{\mathrm H}}$ using one quantum evaluation query}}, then apply $\mathsf H^{\otimes m}$ to the $m$ qubits in block $j$ and the identity on the other blocks. Measure the final tuple. Initialization uses $pm$ Hadamard gates, and the $p$ subsequent Hadamard transforms use another $pm$ gates in total. No non-oracle operation depends on the hidden objective instance. %

\begin{proposition}[An algorithm with $p$ {{quantum evaluation queries}} ]
\label{prop:discrete-hadamard-algorithm}
For every allowed objective instance, this algorithm uses exactly $p$ {{quantum evaluation queries}} to $C_{\mathrm H}$ and outputs a tuple outside $S_1\times\cdots\times S_p$ with probability at most $\min\{1,16p^3\cdot2^{-k}\}$.
\end{proposition}
\begin{proof}
Let $\ket{\Upsilon_j}$ be the algorithm's {{candidate-register state}} after query $j$ and the Hadamard transform on block $j$. Compare it with the product state
\[
 \ket{\Upsilon_j^\circ}
 =\left(\bigotimes_{i=1}^{j}\ket{\eta_i}\right)
   \otimes\ket u^{\otimes(p-j)},
 \qquad \ket{\Upsilon_0}=\ket{\Upsilon_0^\circ}=\ket u^{\otimes p}.
\]
This is the state of the comparison evolution in which each query $i$ uses the block cost $F_{i,\mathrm H}(r_i)$ instead of $C_{\mathrm H}(r)$, followed by the Hadamard transform on block $i$.

Under $\ket{\Upsilon_{j-1}^\circ}$, the probability that some earlier label misses its target is at most $4(j-1)2^{-k}$ by Lemma~\ref{lem:discrete-hadamard-block}. Block $j$ is uniform, so it lies in $S_j$ with probability $2^{-k}$. Outside these two events, all earlier constraints hold and block $j$ is the first violation, so $C_{\mathrm H}(r)=F_{j,\mathrm H}(r_j)$. The phases can therefore differ only on probability mass at most $(4j-3)2^{-k}$, giving
\[
 \norm{\bigl(e^{-i\gamma C_{\mathrm H}}-e^{-i\gamma F_{j,\mathrm H}}\bigr)
    \ket{\Upsilon_{j-1}^\circ}}
 \leq2\sqrt{(4j-3)2^{-k}}.
\]
The Hadamard transform on block $j$ is unitary and maps $e^{-i\gamma F_{j,\mathrm H}}\ket{\Upsilon_{j-1}^\circ}$ to $\ket{\Upsilon_j^\circ}$. The triangle inequality gives
\[
 \norm{\ket{\Upsilon_j}-\ket{\Upsilon_j^\circ}}
 \leq\norm{\ket{\Upsilon_{j-1}}-\ket{\Upsilon_{j-1}^\circ}}
  +2\sqrt{(4j-3)2^{-k}}.
\]
Since the initial states coincide, summing over the queries yields
\[
 \norm{\ket{\Upsilon_p}-\ket{\Upsilon_p^\circ}}
 \leq2\sum_{j=1}^p\sqrt{(4j-3)2^{-k}}.
\]
The probability of missing a target under the final product state is at most $4p2^{-k}$. Projecting onto unsuccessful tuples and applying the squared triangle inequality, we obtain
\[
 \begin{aligned}
 \Pr\{\text{the algorithm misses a target}\}
 &\leq8p2^{-k}
   +2\norm{\ket{\Upsilon_p}-\ket{\Upsilon_p^\circ}}^2\\
 &\leq8p2^{-k}
   +8\left(\sum_{j=1}^p\sqrt{(4j-3)2^{-k}}\right)^2\\
 &\leq(16p^3-8p^2+8p)2^{-k}
 \leq16p^3\cdot2^{-k}.
 \end{aligned}
\]
The last line uses Cauchy--Schwarz and $\sum_{j=1}^p(4j-3)=2p^2-p$. Capping the bound by 1 proves the proposition.
\end{proof}

This algorithm transforms only block $j$ after query $j$. To obtain the QAOA circuit, we next modify the objective so that the QAOA mixer can perform the same Fourier transform step, then use a parity encoding and a single mixer schedule to preserve the constraints that are already satisfied.

\subsection{Solving a Single Block with the QAOA Mixer}
\label{subsec:discrete-one-block}

We use the Fourier structure to analyze a cost phase followed by a mixer evolution on block $i$. The calculation takes place on its $m$ parity-label qubits. Section~\ref{subsec:discrete-parity-encoding} relates these to the original QAOA circuit on $N$ qubits. In the single block case, $G_i$ determines the signs and the Hamming weight part of the cost function applies the required input phase needed by the mixer to correct its input (Section \ref{subsec:proof-overview}). Assigning value $-2$ on $S_i$ makes it the minimum set. Write the uniform state and the single block cost before this assignment as
\begin{equation}
 \ket u=\ket{+}^{\otimes m}
    =2^{-m/2}\sum_{r\in\F_2^m}\ket r,
 \qquad
 V_i(r)=G_i(r)+\wt(r),
 \label{eq:discrete-positive-cost}
\end{equation}
and define
\begin{equation}
 F_i(r)=-2M_i(r)+(1-M_i(r))V_i(r).
 \label{eq:discrete-block-cost}
\end{equation}
The inequalities
\begin{equation}
 -1\leq V_i(r)\leq m+1
 \label{eq:discrete-positive-range}
\end{equation}
show that $F_i^{-1}(-2)=S_i$. We use $F_i$ to define single block states for the analysis. {{The actual circuit uses quantum evaluation queries~\eqref{eq:finite-value-oracle} only to $C$ on candidate strings; its cost phases are implemented as in Section~\ref{subsec:addition-cost-phases}.}} 

For the single block calculation, $X_{i,\ell}$ flips parity bit $\ell$ of block $i$. We define the block mixer and, for the analysis, a phase-adjusted evolution by
\begin{equation}
 B_i^{\mathrm{par}}=-\sum_{\ell=1}^m X_{i,\ell},
 \qquad
 E_i(t)=e^{-i\pi mt/4}e^{-i(\pi/4)tB_i^{\mathrm{par}}},
 \label{eq:discrete-logical-mixer}
\end{equation}
where here, for the analysis, we work with parity labels: $r_i$ for block $i$. The scalar prefactor is a global phase used only in the analysis to make the mixer act as the identity on the uniform state.
\begin{lemma}[Corrected Fourier step and exact mixer identities]
\label{lem:discrete-fourier-step}
At $\gamma=\pi/2$, the state $\ket{\psi_i^{\mathrm{raw}}}=E_i(1)e^{-i\gamma V_i}\ket u$ has amplitude $-i e^{-i\pi m/4}i^{\wt(y)}\widehat G_i(y)$ at $y$ and is supported on $S_i$. Moreover, $E_i(2)=T$, $E_i(4)=I$, and $E_i(t)\ket u=\ket u$ for every real $t$, where $T\ket r=\ket{r+\mathbf 1}$.
\end{lemma}

\begin{proof}
On a qubit, $E(t)=e^{-i\pi t/4}e^{i\pi tX/4}$ has the spectral decomposition
\begin{align}
 E(t)&=\ket+\!\langle+|
     +e^{-i\pi t/2}\ket-\!\langle-|\notag\\
 &=\frac{1+e^{-i\pi t/2}}{2}I
   +\frac{1-e^{-i\pi t/2}}{2}X.
 \label{eq:discrete-one-qubit-evolution}
\end{align}
The block terms commute, so $E_i(t)=E(t)^{\otimes m}$. In particular,
\begin{equation}
 \begin{split}
 E_i(1)&=\bigotimes_{\ell=1}^m
   \left(\frac{1-i}{2}I+\frac{1+i}{2}X_{i,\ell}\right),\\
 E_i(2)&=T,\qquad E_i(4)=I,\qquad E_i(t)\ket u=\ket u,
 \end{split}
 \label{eq:discrete-mixer-identities}
\end{equation}
where $T\ket r=\ket{r+\mathbf 1}$ is the complement operation on the block. The identity $E_i(2)=T$ holds exactly, with no phase factor.

Farhi and Harrow also use a $\pi/4$ mixer rotation in their comparison of depth-1 QAOA with instantaneous quantum polynomial-time (IQP) circuits~\cite[Section~6]{FH2016}. Here we express the rotation as a Hadamard transform with diagonal corrections, retaining our sign and scalar-phase conventions. Let
\[
 Q=\begin{pmatrix}1&0\\0&-i\end{pmatrix},
 \qquad
 \mathsf H=\frac{1}{\sqrt2}
      \begin{pmatrix}1&1\\1&-1\end{pmatrix}.
\]
Direct multiplication in~\eqref{eq:discrete-one-qubit-evolution} gives
\begin{equation}
 E(1)Q
 =\frac{e^{-i\pi/4}}{\sqrt2}
   \begin{pmatrix}1&1\\i&-i\end{pmatrix}
 =e^{-i\pi/4}Q^\dagger\mathsf H.
 \label{eq:discrete-corrected-transform}
\end{equation}
Taking tensor products, the diagonal factors act as
\begin{equation}
 Q^{\otimes m}\ket r=(-i)^{\wt(r)}\ket r,
 \qquad
 (Q^\dagger)^{\otimes m}\ket y=i^{\wt(y)}\ket y.
 \label{eq:discrete-diagonal-corrections}
\end{equation}
Thus the input factor $(-i)^{\wt(r)}$ supplied by the cost becomes the known output factor $i^{\wt(y)}$, which does not affect measurement probabilities.

We first use the auxiliary cost $V_i$, before assigning value $-2$ on $S_i$, to calculate the output after the cost phase and mixer evolution. At $\gamma=\pi/2$, the cost phase is
\begin{align}
 e^{-i\gamma V_i(r)}
 &=e^{-i(\pi/2)G_i(r)}(-i)^{\wt(r)}\notag\\
 &=-iG_i(r)(-i)^{\wt(r)}.
 \label{eq:discrete-raw-phase}
\end{align}
Indeed, $G_i(r)\in\{-1,1\}$ gives
\[
 e^{-i(\pi/2)G_i(r)}
 =\cos\frac{\pi G_i(r)}{2}-i\sin\frac{\pi G_i(r)}{2}
 =-iG_i(r).
\]
We can now separate the cost phase from the Hadamard transform,
\begin{align}
 e^{-i\gamma V_i}\ket u
 &=-iQ^{\otimes m}
   \left(2^{-m/2}\sum_rG_i(r)\ket r\right),
 \label{eq:discrete-phased-sign-input}\\
 \mathsf H^{\otimes m}
   \left(2^{-m/2}\sum_rG_i(r)\ket r\right)
 &=\sum_y\left(2^{-m}\sum_r(-1)^{y\cdot r}G_i(r)\right)\ket y\notag\\
 &=\sum_y\widehat G_i(y)\ket y.
 \label{eq:discrete-unitary-walsh-output}
\end{align}
Writing $\ket{\psi_i^{\mathrm{raw}}}=E_i(1)e^{-i\gamma V_i}\ket u$, equation~\eqref{eq:discrete-corrected-transform} now gives
\begin{align}
 \ket{\psi_i^{\mathrm{raw}}}
 &=-i e^{-i\pi m/4}(Q^\dagger)^{\otimes m}
   \mathsf H^{\otimes m}
   \left(2^{-m/2}\sum_rG_i(r)\ket r\right)\notag\\
 &=-i e^{-i\pi m/4}\sum_y
     i^{\wt(y)}\widehat G_i(y)\ket y.
 \label{eq:discrete-raw-output}
\end{align}
Lemma~\ref{lem:discrete-walsh-support} shows that measuring this state always returns a member of $S_i$.
\end{proof}

We next replace $V_i$ by $F_i$, which makes the cost $-2$ on $S_i$ but may change its phase there. Define the target projector, the phase-adjusted one-block state, and its probability of missing $S_i$ by
\begin{equation}
 \Pi_i=\sum_{r\in S_i}\ket r\!\langle r|,
 \qquad
 \ket{\phi_i}=E_i(1)e^{-i\gamma F_i}\ket u,
 \qquad
 \varepsilon_i=\norm{(I-\Pi_i)\ket{\phi_i}}^2.
 \label{eq:discrete-prepared-state}
\end{equation}

\begin{lemma}[Failure probability]
\label{lem:discrete-block-error}
For every allowed objective instance,
\begin{equation}
 \norm{\ket{\phi_i}-\ket{\psi_i^{\mathrm{raw}}}}^2
 \leq4\cdot2^{-k},\qquad \varepsilon_i\leq4\cdot2^{-k}.
 \label{eq:discrete-block-error}
\end{equation}
Complementing $\ket{\phi_i}$ leaves its probability of missing $S_i$ unchanged.
\end{lemma}
\begin{proof}
The costs $F_i$ and $V_i$ coincide outside $S_i$, while $F_i=-2$ on $S_i$. Therefore
\begin{align*}
 \norm{(e^{-i\gamma F_i}-e^{-i\gamma V_i})\ket u}^2
 &=2^{-m}\sum_{r\in S_i}
      |e^{2i\gamma}-e^{-i\gamma V_i(r)}|^2\\
 &\leq4\cdot2^{-m}|S_i|=4\cdot2^{-k}.
\end{align*}
Unitarity of $E_i(1)$ gives the same state-distance bound after the mixer. Since $(I-\Pi_i)\ket{\psi_i^{\mathrm{raw}}}=0$,
\begin{align*}
 \varepsilon_i
 &=\norm{(I-\Pi_i)
     (\ket{\phi_i}-\ket{\psi_i^{\mathrm{raw}}})}^2\\
 &\leq\norm{\ket{\phi_i}-\ket{\psi_i^{\mathrm{raw}}}}^2
 \leq4\cdot2^{-k}.
\end{align*}
Finally, Lemma~\ref{lem:finite-targets} gives $T^\dagger\Pi_iT=\Pi_i$. Hence
\[
 \norm{(I-\Pi_i)T\ket{\phi_i}}^2
 =\langle\phi_i|T^\dagger(I-\Pi_i)T|\phi_i\rangle
 =\varepsilon_i.
\]
\end{proof}

\subsection{The Objective on Parity Labels}
\label{subsec:discrete-common-objective}

To analyze all blocks together, we express the objective as a function of their parity labels. For $r=(r_1,\ldots,r_p)$, let $j(r)=\min\{i:Ar_i\ne c_i\}$ when some constraint fails, and define
\begin{equation}
 C_{\mathrm{par}}(r)=
 \begin{cases}
 -2,&r_i\in S_i\text{ for every }i,\\
 G_{j(r)}(r_{j(r)})+\wt(r_{j(r)}),&\text{otherwise}.
 \end{cases}
 \label{eq:discrete-logical-integer-objective}
\end{equation}
The objective is its composition with the parity map,
\begin{equation}
 C(s)=C_{\mathrm{par}}(\operatorname{par}(s)).
 \label{eq:finite-normalized-objective}
\end{equation}
Thus $C_{\mathrm{par}}$ describes the same integer-valued objective on parity labels.

The first-violation rule has a product expression that identifies where the cost phase agrees with the cost phase of a single block. Set $h_i(r)=\prod_{\ell<i}M_\ell(r_\ell)$, the indicator that all blocks before $i$ satisfy their constraints, with an empty product equal to 1.
\begin{lemma}[Objective and single-block cost phases]
\label{lem:discrete-common-cost}
The objective has the product expression
\begin{equation}
 C_{\mathrm{par}}(r)
 =-2\prod_{i=1}^pM_i(r_i)
   +\sum_{i=1}^p h_i(r)(1-M_i(r_i))F_i(r_i).
 \label{eq:discrete-common-cost}
\end{equation}
Its minimum is $-2$, attained exactly on $S_1\times\cdots\times S_p$, and every other value lies in $[-1,m+1]$. For each layer $j$, the cost phase agrees with the cost phase of block $j$, $F_j$, whenever all earlier blocks satisfy their constraints and block $j$ does not.
\end{lemma}

\begin{proof}
To verify that this is precisely~\eqref{eq:discrete-logical-integer-objective}, suppose $j=j(r)$ is the first violated block. For $i<j$, $1-M_i(r_i)=0$. For $i=j$, $h_j=1$, $M_j=0$, and $F_j=V_j$. For $i>j$, the product $h_i$ contains $M_j=0$. Thus the sum is
\[
 V_j(r_j)=G_j(r_j)+\wt(r_j)=C_{\mathrm{par}}(r).
\]
If no block is violated, every summand is 0 and the product term is $-2$. The binary weights also telescope,
\begin{equation}
 \sum_{i=1}^ph_i(1-M_i)
 =\sum_{i=1}^p(h_i-h_{i+1})
 =1-\prod_{i=1}^pM_i.
 \label{eq:discrete-weight-telescoping}
\end{equation}
On a term with nonzero weight $h_i(1-M_i)$, we have $M_i=0$ and $F_i=V_i\in[-1,m+1]$. The telescoping identity therefore also bounds the excess above the optimum,
\begin{equation}
 1-\prod_{i=1}^pM_i
 \leq C_{\mathrm{par}}+2
 \leq(m+3)\left(1-\prod_{i=1}^pM_i\right).
 \label{eq:discrete-weighted-range}
\end{equation}
This recovers the minimum set and unit objective gap directly from the product formula.

For layer $j$, the comparison in Section~\ref{subsec:discrete-accumulated-error} will replace the cost phase by $e^{-i\gamma F_j(r_j)}$. These phases agree on the set
\begin{equation}
 \mathcal G_j
 =\{r:r_i\in S_i\ (i<j),\ r_j\notin S_j\}.
 \label{eq:discrete-good-region}
\end{equation}
At a point in $\mathcal G_j$, the first violated block is $j$, so $C_{\mathrm{par}}(r)=V_j(r_j)=F_j(r_j)$. Outside $\mathcal G_j$, either an earlier block violates its constraints, or all earlier blocks and block $j$ satisfy theirs. In the latter case the objective is $-2$ or determined by a later block. We will bound the probability of this exceptional region under the comparison state.
\end{proof}

\subsection{The Parity Representation of the Circuit}
\label{subsec:discrete-parity-encoding}

Layer $j$ is designed to increase the probability that block $j$ lies in $S_j$ while preserving the target conditions on earlier blocks. Its single problem-register mixer angle $\beta_j$ must induce, up to scalar phases, $E_j(1)$ on block $j$, $E_{j-1}(2)$ on block $j-1$ when $j>1$, and the identity on blocks $i\leq j-2$. Thus different blocks need different effective rates within the same layer. We obtain these rates from the standard QAOA mixer by encoding each parity bit in a group of qubits, so that the group size multiplies the mixer weight on the parity-label qubit. For a group of $w\geq1$ qubits define
\begin{equation}
 \mathcal V_w:\mathbb C^2\longrightarrow(\mathbb C^2)^{\otimes w},
 \qquad
 \mathcal V_w\ket b
 =2^{-(w-1)/2}
   \sum_{\substack{s\in\{0,1\}^w\\\oplus_as_a=b}}\ket s.
 \label{eq:discrete-parity-isometry}
\end{equation}
Take the tensor product of these maps over the $pm$ groups, using $w_i=2^{p-i}$ in block $i$, and denote the resulting map by $\mathcal V$. Define the parity-label mixer
\begin{equation}
 B_{\mathrm w}=\sum_{i=1}^pw_iB_i^{\mathrm{par}}.
 \label{eq:discrete-weighted-mixer}
\end{equation}

\begin{lemma}[Exact parity representation and {{evaluation-query simulation}}]
\label{lem:discrete-parity-representation}
The map $\mathcal V$ is an isometry. For the problem-register operators $B$ and $C$ in~\eqref{eq:finite-physical-mixer} and~\eqref{eq:finite-physical-objective},
\begin{equation}
 B\mathcal V=\mathcal V B_{\mathrm w},\qquad
 C\mathcal V=\mathcal V C_{\mathrm{par}},\qquad
 \mathcal V\ket u^{\otimes p}=\ket+^{\otimes N}.
 \label{eq:discrete-full-intertwining}
\end{equation}
For all real $\beta,\gamma$,
\begin{equation}
 e^{-i\beta B}\mathcal V=\mathcal V e^{-i\beta B_{\mathrm w}},
 \qquad
 e^{-i\gamma C}\mathcal V
   =\mathcal V e^{-i\gamma C_{\mathrm{par}}}.
 \label{eq:discrete-unitary-intertwining}
\end{equation}
Measuring $\mathcal V\ket\xi$ and taking group parities has the same distribution as measuring the normalized parity-label state $\ket\xi$. {{Moreover, one quantum evaluation query to $C$ on an arbitrary problem-register state can be simulated using one quantum evaluation query to $C_{\mathrm{par}}$ with the same answer register and width, $2N$ known CNOT gates, and $pm$ reusable parity-work qubits.}}
\end{lemma}
\begin{proof}
There are $2^{w-1}$ strings of each parity, and the two parity classes are disjoint. Consequently,
\[
 \norm{\mathcal V_w\ket b}^2=2^{-(w-1)}2^{w-1}=1,
 \qquad
 \langle0|\mathcal V_w^\dagger\mathcal V_w|1\rangle=0,
\]
so $\mathcal V_w^\dagger\mathcal V_w=I$. Moreover,
\begin{equation}
 \mathcal V_w\ket+
 =2^{-w/2}\sum_{s\in\{0,1\}^w}\ket s
 =\ket+^{\otimes w}.
 \label{eq:discrete-parity-plus}
\end{equation}

Within a group of $w$ qubits, $X_a$ acts on qubit $a$ and as the identity on the other $w-1$ qubits. Flipping that bit permutes one parity class onto the other. If $\mathbf e_a$ is the $a$th standard coordinate vector in $\F_2^w$, make the substitution $s'=s+\mathbf e_a$ to obtain
\begin{align*}
 X_a\mathcal V_w\ket b
 &=2^{-(w-1)/2}\sum_{\oplus_cs_c=b}\ket{s+\mathbf e_a}\\
 &=2^{-(w-1)/2}\sum_{\oplus_cs_c'=1-b}\ket{s'}
 =\mathcal V_wX\ket b.
\end{align*}
It follows that
\begin{equation}
 \left(-\sum_{a=1}^wX_a\right)\mathcal V_w
 =\mathcal V_w(-wX).
 \label{eq:discrete-field-intertwining}
\end{equation}
The group size therefore multiplies the mixer weight on the parity-label qubit, even though all problem-register mixer weights are 1.

The tensor product $\mathcal V$ is therefore an isometry. The problem-register operator $X_{i,\ell,a}$ acts on qubit $a$ in group $\ell$ of block $i$ and satisfies $X_{i,\ell,a}\mathcal V=\mathcal V X_{i,\ell}$. Summing~\eqref{eq:discrete-field-intertwining} proves the mixer identity in~\eqref{eq:discrete-full-intertwining}. For the cost identity, every candidate string in the support of $\mathcal V\ket r$ has parity tuple $r$, and hence the same objective value $C_{\mathrm{par}}(r)$. The initialization identity follows by taking tensor products of~\eqref{eq:discrete-parity-plus}. Taking powers and then exponential series proves~\eqref{eq:discrete-unitary-intertwining}.

Each parity tuple has $2^{N-pm}$ problem-register strings, and the amplitude assigned to each string in a parity class is uniform. Thus
\begin{equation}
 \langle s|\mathcal V|\xi\rangle
 =2^{-(N-pm)/2}\langle \operatorname{par}(s)|\xi\rangle,
 \qquad
 \sum_{s:\operatorname{par}(s)=r}|\langle s|\mathcal V|\xi\rangle|^2
 =|\langle r|\xi\rangle|^2.
 \label{eq:discrete-parity-readout}
\end{equation}
This proves the measurement claim. In particular, since $C(s)=C_{\mathrm{par}}(\operatorname{par}(s))$, both measurements have the same probability of finding an optimal solution.

We now verify the evaluation-query relation announced in Section~\ref{subsec:finite-objective} on arbitrary problem-register states, including states outside $\operatorname{im}\mathcal V$. Computing the parity labels, evaluating their cost into the original answer register, and uncomputing gives
\ \begin{align}
 {\ket{s}\ket0\ket a
 }&{\longmapsto\ket{s}\ket{\operatorname{par}(s)}\ket a\notag}\\
 &{\longmapsto\ket{s}\ket{\operatorname{par}(s)}
   \ket{a+C_{\mathrm{par}}(\operatorname{par}(s))\bmod2^L}\notag}\\
 &{\longmapsto\ket{s}\ket0\ket{a+C(s)\bmod2^L}.
 \label{eq:discrete-evaluation-intertwining}
}\end{align} 
This simulation uses $2N$ known CNOT gates and $pm$ reusable parity-work qubits in addition to the original answer register. The equality is pointwise on the full candidate and answer basis, so it {holds on arbitrary entangled states and for inverse and controlled evaluation calls.
}

{{For the cost operators used in the QAOA analysis, the same parity computation gives}}
\begin{align}
 {\ket{s}\ket0
 }&{\longmapsto\ket{s}\ket{\operatorname{par}(s)}\notag}\\
 &{\longmapsto e^{-i\theta C_{\mathrm{par}}(\operatorname{par}(s))}
                 \ket{s}\ket{\operatorname{par}(s)}\notag}\\
 &{\longmapsto e^{-i\theta C(s)}\ket{s}\ket0.
 \label{eq:discrete-oracle-intertwining}
}\end{align}
{{This cost-operator identity is separate from the evaluation-query simulation above. It holds for every real $\theta$ as an operator identity, without asserting an exact one-query implementation at every real angle.}}
 \end{proof}

Lemma~\ref{lem:discrete-parity-representation} lets us analyze each QAOA layer on parity labels, starting from $\ket u^{\otimes p}$, without changing its evolution or readout probabilities.

The represented mixer $B_{\mathrm w}$ acts on $pm$ parity-label qubits with unequal weights on its single-qubit terms, the largest being $w_1=2^{p-1}$, and $\norm{B_{\mathrm w}}=m(2^p-1)=N$. {{For the prescribed cost angle $\pi/2$, quantum evaluation access to $C_{\mathrm{par}}$ implements the same represented circuit on those qubits. A quantum evaluation query to the original objective $C$ still requires an $N$-qubit candidate register}}{, } so the smaller represented mixer does not by itself reduce the query-register width.

\subsection{The QAOA Schedule}
\label{subsec:discrete-schedule}

We choose the angles in~\eqref{eq:finite-circuit} so that layer $j$ applies the one-block evolution to block $j$ while preserving the target conditions on earlier blocks. The next lemma identifies the block actions and accounts for the evolution angles and operator norms.

\begin{lemma}[Mixer schedule and evolution bounds]
\label{lem:discrete-schedule}
With $w_i=2^{p-i}$ and the angles in~\eqref{eq:finite-circuit}, the mixer evolution acts on parity labels as
\begin{equation}
 \begin{split}
 e^{-i\beta_jB_{\mathrm w}}
 &=e^{i\beta_jN}\bigotimes_{i=1}^pE_i(2^{j-i}),\\
 \frac{4\beta_jw_i}{\pi}&=2^{j-i}.
 \end{split}
 \label{eq:discrete-schedule-identity}
\end{equation}
The phase-adjusted block evolutions have the following actions.
\begin{equation}
 \begin{array}{c|c|c}
 \text{block}&\text{effective time}&\text{action}\\ \hline
 i=j&1&E_j(1)\\
 i=j-1&2&T\\
 i<j-1&2^{j-i}\in4\mathbb Z&I\\
 i>j&2^{j-i}<1&\text{fixes }\ket u.
 \end{array}
 \label{eq:discrete-schedule-actions}
\end{equation}
\end{lemma}
The last row applies to the uniform later factors of the comparison state, not to arbitrary block states. The schedule is therefore not an exact simulation of the block-selective Hadamard algorithm on arbitrary initial states.
After block $i$ receives its time-1 evolution in layer $i$, every later mixer evolution preserves its probability of lying in $S_i$. The total mixer duration is below $\pi/2$, its integrated norm $\sum_{j=1}^{p}\beta_j\lVert B\rVert$ is below $\pi N/2$, and the integrated objective norm $\sum_{j=1}^{p}\gamma_j\lVert C\rVert$ is at most $\pi p(m+1)/2$.

\begin{proof}[Proof of Lemma \ref{lem:discrete-schedule}]
Substituting the weights and angles gives the effective arguments $4\beta_jw_i/\pi=2^{j-i}$. The definition of $E_i$ in~\eqref{eq:discrete-logical-mixer} then gives
\[
 e^{-i\beta_jw_iB_i^{\mathrm{par}}}
 =e^{i\beta_jmw_i}E_i(2^{j-i}),\qquad
 \prod_{i=1}^p e^{i\beta_jmw_i}=e^{i\beta_jN}.
\]
The block operators act on distinct tensor factors, so their product proves~\eqref{eq:discrete-schedule-identity}. Lemma~\ref{lem:discrete-fourier-step} gives~\eqref{eq:discrete-schedule-actions}, with effective arguments 1 on block $j$, 2 on block $j-1$, multiples of 4 on earlier blocks, and fractional arguments fixing the uniform state on later blocks.

Every block $i<p$ is complemented once, in layer $i+1$. The final block $p$ is not complemented. After a block is complemented, every subsequent mixer evolution acts as the identity on it. Since its target is complement invariant, both operations preserve its target probability.

For the mixer in~\eqref{eq:finite-physical-mixer}, the total mixer duration is the geometric sum
\begin{align}
 \sum_{j=1}^p\beta_j
 &=\frac{\pi}{4}\sum_{j=1}^p2^{j-p}
 =\frac{\pi}{4}\,2^{1-p}(2^p-1)\notag\\
 &=\frac{\pi}{2}(1-2^{-p})<\frac{\pi}{2}.
 \label{eq:resources-total-mixer-time}
\end{align}
Since $\norm B=N$, its integrated norm is
\begin{equation}
 \sum_{j=1}^p\beta_j\norm B
 =\frac{\pi N}{2}(1-2^{-p})
 <\frac{\pi N}{2}.
 \label{eq:resources-integrated-mixer-norm}
\end{equation}
This quantity grows linearly with the register width even though the total duration stays bounded.

The total cost angle is $p\gamma=\pi p/2$. The signed objective range in~\eqref{eq:finite-physical-objective} gives $\norm C\leq m+1$, so the integrated objective norm satisfies
\[
 \sum_{j=1}^p\gamma\norm C
 \leq\frac{\pi p}{2}(m+1).
\]
Thus the objective norm and the integrated objective norm grow only polynomially with $m$ at fixed $p$, while each cost phase still uses {{one quantum evaluation query}}.
\end{proof}

\subsection{Comparison States and the Failure Probability}
\label{subsec:discrete-accumulated-error}

Because the objective couples the blocks, the true state need not remain a product. We compare it with product states whose evolution uses the same mixer evolutions but the cost phase of block $j$ in layer $j$. Put $\ket{\Xi_0}=\ket u^{\otimes p}$ and, for $1\leq j\leq p$, define
\begin{equation}
 \ket{\Xi_j}
 =e^{iN\sum_{h=1}^j\beta_h}
  \left(\bigotimes_{i=1}^{j-1}T\ket{\phi_i}\right)
    \otimes\ket{\phi_j}\otimes\ket u^{\otimes(p-j)}.
 \label{eq:discrete-reference-products}
\end{equation}
The scalar factor restores the global phase removed in~\eqref{eq:discrete-logical-mixer}, and each complement $T$ acts on its own block. In layer $j$, the comparison evolution uses the phase
\begin{equation}
 U_j=e^{-i\gamma F_j(r_j)}.
 \label{eq:discrete-comparison-phase}
\end{equation}
The next lemma identifies the comparison-state recurrence and bounds the effect of replacing the cost phase by the single-block phase.

\begin{lemma}[Comparison evolution and one-layer phase bound]
\label{lem:discrete-comparison-step}
For the product states~\eqref{eq:discrete-reference-products} and phases~\eqref{eq:discrete-comparison-phase},
\begin{equation}
 e^{-i\beta_jB_{\mathrm w}}U_j\ket{\Xi_{j-1}}
 =\ket{\Xi_j}.
 \label{eq:discrete-reference-step}
\end{equation}
The squared norm difference produced by replacing the cost phase by $U_j$ on $\ket{\Xi_{j-1}}$ is at most $4(2^{-k}+\sum_{i<j}\varepsilon_i)$.
\end{lemma}

\begin{proof}
Lemma~\ref{lem:discrete-schedule} and the single block state~\eqref{eq:discrete-prepared-state} determine each tensor factor after the comparison layer.
The factor $e^{i\beta_jN}$ in~\eqref{eq:discrete-schedule-identity} updates the scalar factor in $\ket{\Xi_{j-1}}$ to that in $\ket{\Xi_j}$. For $j>1$, the previous uncomplemented factor $\ket{\phi_{j-1}}$ becomes $T\ket{\phi_{j-1}}$, the phase-adjusted mixer acts as the identity on the factors of blocks $i\leq j-2$, and block $j$ becomes $E_j(1)e^{-i\gamma F_j}\ket u=\ket{\phi_j}$. For $j=1$, there are no earlier factors. The later factors in $\ket{\Xi_{j-1}}$ are all $\ket u$ and remain unchanged under their fractional effective times.

Because these states are products, we can compute the probability under $\ket{\Xi_{j-1}}$ of the region where the cost phase and $U_j$ may differ. By complement invariance and Lemma~\ref{lem:discrete-block-error}, each earlier factor misses its target with probability $\varepsilon_i$, while block $j$ is uniform and lies in $S_j$ with probability $2^{-k}$. Therefore, for the region $\mathcal G_j$ in~\eqref{eq:discrete-good-region},
\begin{align}
 \norm{\mathbf 1_{\mathcal G_j^c}\ket{\Xi_{j-1}}}^2
 &=1-(1-2^{-k})\prod_{i<j}(1-\varepsilon_i)\notag\\
 &\leq 2^{-k}+\sum_{i<j}\varepsilon_i
 =:\nu_j.
 \label{eq:discrete-reference-exception}
\end{align}
Here $\mathbf 1_{\mathcal G_j^c}$ is the diagonal projection onto the complement of that set. By Lemma~\ref{lem:discrete-common-cost}, the true cost on $\mathcal G_j$ is $F_j(r_j)$. Elsewhere the difference of two unit-modulus phases has magnitude at most 2. If $\Xi_{j-1}(r)=\langle r|\Xi_{j-1}\rangle$, it follows that
\begin{align}
 &\norm{(e^{-i\gamma C_{\mathrm{par}}}-U_j)
           \ket{\Xi_{j-1}}}^2\notag\\
 &\quad=\sum_{r\in\mathcal G_j^c}
   |e^{-i\gamma C_{\mathrm{par}}(r)}
    -e^{-i\gamma F_j(r_j)}|^2
          |\Xi_{j-1}(r)|^2\notag\\
 &\quad\leq4\norm{\mathbf 1_{\mathcal G_j^c}
          \ket{\Xi_{j-1}}}^2
 \leq4\nu_j.
 \label{eq:discrete-phase-comparison}
\end{align}
\end{proof}

We now compare the actual circuit with these product states layer by layer. Let $\ket{\xi_0}=\ket u^{\otimes p}$ and
\begin{equation}
 \ket{\xi_j}
 =e^{-i\beta_jB_{\mathrm w}}e^{-i\gamma C_{\mathrm{par}}}
      \ket{\xi_{j-1}}.
 \label{eq:discrete-actual-logical-state}
\end{equation}
The problem-register state after the same layers is $\ket{\Psi_j}=\mathcal V\ket{\xi_j}$ by~\eqref{eq:discrete-unitary-intertwining}. The next proposition combines the per-layer bounds~\eqref{eq:discrete-phase-comparison}, then converts the resulting state distance into a bound on the probability of failing to find an optimal solution. We retain the individual block failure probabilities $\varepsilon_i$ until the last step.

\begin{proposition}[Distance and failure probability after $p$ layers]
\label{prop:discrete-accumulation}
For every fixed objective instance,
\begin{equation}
 \norm{\ket{\Psi_p}-\mathcal V\ket{\Xi_p}}^2
 \leq4p\left[
   \sum_{i=1}^{p-1}(p-i)\varepsilon_i+p\cdot2^{-k}\right].
 \label{eq:discrete-final-distance}
\end{equation}
The probability that the measured candidate string fails to minimize $C$ is at most
\begin{equation}
 2\sum_{i=1}^p\varepsilon_i
 +8p\sum_{i=1}^{p-1}(p-i)\varepsilon_i+8p^2\cdot2^{-k}.
 \label{eq:discrete-final-failure}
\end{equation}
\end{proposition}
\begin{proof}
Subtract~\eqref{eq:discrete-reference-step} from~\eqref{eq:discrete-actual-logical-state}, adding and subtracting the true cost phase applied to $\ket{\Xi_{j-1}}$. We obtain
\begin{align*}
 \ket{\xi_j}-\ket{\Xi_j}
 &=e^{-i\beta_jB_{\mathrm w}}e^{-i\gamma C_{\mathrm{par}}}
      (\ket{\xi_{j-1}}-\ket{\Xi_{j-1}})\\
 &\quad+e^{-i\beta_jB_{\mathrm w}}
   (e^{-i\gamma C_{\mathrm{par}}}-U_j)
             \ket{\Xi_{j-1}}.
\end{align*}
Unitarity and Lemma~\ref{lem:discrete-comparison-step} give
\[
 \norm{\ket{\xi_j}-\ket{\Xi_j}}
 \leq\norm{\ket{\xi_{j-1}}-\ket{\Xi_{j-1}}}
    +2\sqrt{\nu_j}.
\]
The initial states coincide. Iterating and applying Cauchy--Schwarz,
\begin{align*}
 \norm{\ket{\xi_p}-\ket{\Xi_p}}^2
 &\leq4\left(\sum_{j=1}^p\sqrt{\nu_j}\right)^2
 \leq4p\sum_{j=1}^p\nu_j\\
 &=4p\left[
   p\cdot2^{-k}+\sum_{j=1}^p\sum_{i<j}\varepsilon_i\right]\\
 &=4p\left[
   p\cdot2^{-k}+\sum_{i=1}^{p-1}(p-i)\varepsilon_i\right].
\end{align*}
Applying the isometry $\mathcal V$ proves~\eqref{eq:discrete-final-distance}.

Let $\Pi=\Pi_1\otimes\cdots\otimes\Pi_p$ be the parity-label success projector. Since~\eqref{eq:discrete-reference-products} is a product and complementing preserves each target probability,
\begin{equation}
 \norm{(I-\Pi)\ket{\Xi_p}}^2
 =1-\prod_{i=1}^p(1-\varepsilon_i)
 \leq\sum_{i=1}^p\varepsilon_i.
 \label{eq:discrete-reference-failure}
\end{equation}
The problem-register success projector and its action on the encoded subspace are
\[
 \Pi_{\mathrm{reg}}
 =\sum_{s:C(s)=-2}\ket s\!\langle s|,
 \qquad \Pi_{\mathrm{reg}}\mathcal V=\mathcal V\Pi.
\]
The second identity holds because a candidate string is successful exactly when its parity tuple belongs to $S_1\times\cdots\times S_p$. To compare failures, decompose
\[
 (I-\Pi)\ket{\xi_p}
 =(I-\Pi)\ket{\Xi_p}
  +(I-\Pi)(\ket{\xi_p}-\ket{\Xi_p}).
\]
Using $\norm{a+b}^2\leq2\norm a^2+2\norm b^2$ and $\norm{I-\Pi}\leq1$, the failure probability in the problem register is bounded by
\begin{align*}
 \Pr\{C(\text{measured string})>-2\}
 &=\norm{(I-\Pi)\ket{\xi_p}}^2\\
 &\leq2\norm{(I-\Pi)\ket{\Xi_p}}^2
   +2\norm{\ket{\xi_p}-\ket{\Xi_p}}^2\\
 &\leq2\sum_{i=1}^p\varepsilon_i
   +8p\sum_{i=1}^{p-1}(p-i)\varepsilon_i+8p^2\cdot2^{-k}.
\end{align*}
This proves~\eqref{eq:discrete-final-failure}.
\end{proof}

\begin{proof}[Proof of Theorem~\ref{thm:finite-hierarchy}, part~1]
We insert the 1-block bound from Lemma~\ref{lem:discrete-block-error} into Proposition~\ref{prop:discrete-accumulation} and use the finite sum
\[
 \varepsilon_i\leq4\cdot2^{-k},\qquad
 \sum_{i=1}^{p-1}(p-i)=\sum_{h=1}^{p-1}h=\frac{p(p-1)}{2}.
\]
Substitution into~\eqref{eq:discrete-final-failure} gives
\begin{align}
 \Pr\{C(\text{measured string})>-2\}
 &\leq8p\cdot2^{-k}+32p\cdot2^{-k}\sum_{i=1}^{p-1}(p-i)+8p^2\cdot2^{-k}\notag\\
 &=\bigl(8p+16p^2(p-1)+8p^2\bigr)\cdot2^{-k}\notag\\
 &=\bigl(16p^3-8p^2+8p\bigr)\cdot2^{-k}
 \leq16p^3\cdot2^{-k}.
 \label{eq:discrete-upper-conclusion}
\end{align}
Capping the probability by 1 proves~\eqref{eq:finite-upper-bound}. The cost phase in each layer is
\begin{equation}
 e^{-i\gamma C(s)}=e^{-i(\pi/2)C(s)}=i^{-C(s)},
 \qquad \gamma=\pi/2.
 \label{eq:discrete-one-query-phase}
\end{equation}
Each mixer evolution is a product of $N$ 1-qubit rotations. Together with the product-state initialization and computational-basis readout, this proves the QAOA assertion of Theorem~\ref{thm:finite-hierarchy}. The argument uses no average over the ensemble, so the bound holds on every allowed cost.

For $p=1$, $N=m$, $\mathcal V=I$, and $C=F_1$. Thus $\ket{\Psi_1}=e^{i\pi m/4}\ket{\phi_1}$, with failure probability at most $4\cdot2^{-k}$ by Lemma~\ref{lem:discrete-block-error}.

{{The following subsection gives exact one-query simulation of dyadic cost angles (Lemma~\ref{lem:addition-cost-simulation}) and an explicit answer width for approximating arbitrary specified cost angles (Lemma~\ref{lem:addition-angle-approximation}). Our cost angle $\gamma=\pi/2$ is implemented exactly at every width $L\geq2$ by~\eqref{eq:addition-qaoa-kickback}; the mixer evolutions use no oracle calls. Hence the $p$-layer algorithm above uses exactly $p$ quantum evaluation queries to $C$.}}
\end{proof}

\subsection[Cost Phases from Quantum Evaluation Queries]{Cost Phases from Quantum Evaluation Queries}
\label{subsec:addition-cost-phases}

The implementation of a cost evolution does not depend on the operations between cost evolutions. We first give an exact simulation for dyadic angles, then bound the approximation error for arbitrary specified angles. Here an evaluation query means the coherent signed-value addition operation $O_C$ from Definition~\ref{def:addition-oracle}, not a classical value measurement.

Let $\ket{\psi_{\mathrm{in}}}$ be a normalized state of the query register and arbitrary work registers, and let $W_0,\ldots,W_p$ be oracle-independent unitaries on these original registers. For a classically specified angle vector $\boldsymbol\gamma=(\gamma_1,\ldots,\gamma_p)$, write
\begin{equation}
 \ket{\psi(\boldsymbol\gamma)}
 =W_p e^{-i\gamma_pC}\cdots W_1e^{-i\gamma_1C}
   W_0\ket{\psi_{\mathrm{in}}}.
 \label{eq:addition-cost-circuit}
\end{equation}
Each cost evolution acts on the query register and as the identity on all work registers. The original registers may be entangled.

\begin{lemma}[Exact simulation of dyadic cost evolutions]
\label{lem:addition-cost-simulation}
For an allowed answer width $L\geq2$ and classically specified integers $0\leq h_j<2^L$, set $\gamma_j=2\pi h_j/2^L$. The state~\eqref{eq:addition-cost-circuit} can be produced with exactly $p$ evaluation queries and one auxiliary $L$-qubit answer register returned to $\ket{0^L}$. The original unitaries act on their original registers only; the simulation does not restrict those unitaries or the initial state further.
\end{lemma}

\begin{proof}
Prepare the auxiliary answer register using a known unitary $R_{L,h}$ satisfying
\begin{equation}
 \begin{aligned}
 R_{L,h}\ket{0^L}=\ket{\omega_{L,h}}
   &=2^{-L/2}\sum_{a=0}^{2^L-1}e^{2\pi iha/2^L}\ket a,\\
 O_C\ket s\ket{\omega_{L,h}}
   &=e^{-2\pi ihC(s)/2^L}\ket s\ket{\omega_{L,h}}.
 \end{aligned}
 \label{eq:intro-fourier-kickback}
\end{equation}
To verify~\eqref{eq:intro-fourier-kickback}, reindex the defining sum by $b=a+C(s)$ modulo $2^L$. Since $h$ is an integer, wraparound contributes a phase equal to one, and
\[
 \begin{aligned}
 O_C\ket s\ket{\omega_{L,h}}
 &=2^{-L/2}\sum_{b=0}^{2^L-1}
   e^{2\pi ih(b-C(s))/2^L}\ket{s,b}\\
 &=e^{-2\pi ihC(s)/2^L}\ket s\ket{\omega_{L,h}}.
 \end{aligned}
\]
By linearity, this identity holds with arbitrary original work registers, including when they are entangled with the query register. In the following circuit, the auxiliary answer register is appended to the original registers, and $O_C$ acts on the original query register and this auxiliary answer register while leaving the original work registers unchanged. With $I$ denoting the identity on all original registers, define
\[
 \widetilde D_j
 =(I\otimes R_{L,h_j}^{\dagger})O_C
   (I\otimes R_{L,h_j}).
\]
For every original-register state $\ket\xi$, this gives
\[
 \widetilde D_j(\ket\xi\otimes\ket{0^L})
 =(e^{-i\gamma_jC}\ket\xi)\otimes\ket{0^L}.
\]
Let $\widetilde W_j=W_j\otimes I_{\mathrm{ans}}$, where $I_{\mathrm{ans}}$ is the identity on the auxiliary answer register. Replacing each cost evolution in~\eqref{eq:addition-cost-circuit} yields
\begin{equation}
 \begin{aligned}
 &\widetilde W_p\widetilde D_p\cdots
   \widetilde W_1\widetilde D_1\widetilde W_0
   (\ket{\psi_{\mathrm{in}}}\otimes\ket{0^L})\\
 &\qquad=\ket{\psi(\boldsymbol\gamma)}\otimes\ket{0^L}.
 \end{aligned}
 \label{eq:intro-addition-qaoa-circuit}
\end{equation}
Each $\widetilde D_j$ uses one evaluation query and resets the answer register. The unitaries $\widetilde W_j$ do not act on it, so the same register is reused throughout.
\end{proof}

Increasing the answer width makes the dyadic angle grid finer without increasing the number of queries. The next lemma bounds the resulting distance from the computation with the original angles.

\begin{lemma}[Approximation of specified cost angles]
\label{lem:addition-angle-approximation}
Let $p\geq1$, let $\gamma_1,\ldots,\gamma_p$ be arbitrary real specified angles, and let $\varepsilon>0$. Choose an integer answer width satisfying
\begin{equation}
 L\geq\max\left\{
  1+\left\lceil\log_2(m+2)\right\rceil,
  \left\lceil\log_2\frac{\pi p(m+1)}{\varepsilon}\right\rceil
  \right\}.
 \label{eq:addition-angle-width}
\end{equation}
For each $j$, choose $\widehat\gamma_j=2\pi h_j/2^L$, with $0\leq h_j<2^L$, to be a nearest dyadic angle modulo $2\pi$, and put $\widehat{\boldsymbol\gamma}=(\widehat\gamma_1,\ldots,\widehat\gamma_p)$. For the same initial state and original unitaries in~\eqref{eq:addition-cost-circuit},
\begin{equation}
 \bigl\|\ket{\psi(\boldsymbol\gamma)}
       -\ket{\psi(\widehat{\boldsymbol\gamma})}\bigr\|
 \leq\frac{\pi p\norm C}{2^L}
 \leq\frac{\pi p(m+1)}{2^L}
 \leq\varepsilon.
 \label{eq:addition-angle-approximation}
\end{equation}
By Lemma~\ref{lem:addition-cost-simulation}, the approximating state is produced with exactly $p$ addition queries. The error bound is uniform over the normalized initial state and the intervening unitaries, before finite-gate compilation.
\end{lemma}

\begin{proof}
Nearest-angle rounding gives
\[
 \min_{n\in\mathbb Z}|\gamma_j-\widehat\gamma_j-2\pi n|
 \leq\frac{\pi}{2^L}.
\]
The objective is integer-valued, so its cost evolution is $2\pi$-periodic. The spectral theorem therefore gives the one-layer estimate
\[
 \begin{aligned}
 \bigl\|e^{-i\gamma_jC}-e^{-i\widehat\gamma_jC}\bigr\|
 &=\max_{s\in\{0,1\}^N}
   \bigl|e^{-i(\gamma_j-\widehat\gamma_j)C(s)}-1\bigr|\\
 &\leq\frac{\pi\norm C}{2^L}.
 \end{aligned}
\]
Keeping every $W_j$ unchanged, telescoping the two circuit products and using unitarity gives
\[
 \begin{aligned}
 \bigl\|\ket{\psi(\boldsymbol\gamma)}
       -\ket{\psi(\widehat{\boldsymbol\gamma})}\bigr\|
 &\leq\sum_{j=1}^p
   \bigl\|e^{-i\gamma_jC}-e^{-i\widehat\gamma_jC}\bigr\|\\
 &\leq\frac{\pi p\norm C}{2^L}.
 \end{aligned}
\]
The range~\eqref{eq:finite-physical-objective} gives $\norm C\leq m+1$, and~\eqref{eq:addition-angle-width} ensures $2^L\geq\pi p(m+1)/\varepsilon$. These inequalities prove~\eqref{eq:addition-angle-approximation}.
\end{proof}

Writing $a=\sum_{\ell=0}^{L-1}2^\ell a_\ell$ shows that every Fourier answer state is a product of known one-qubit states. Preparing and unpreparing it uses $O(L)$ known one-qubit gates per cost evolution when arbitrary rotations are elementary. Definition~\ref{def:oracle-search-classes} accounts for finite-gate approximation. In uniform algorithms, the required dyadic angles must be computed from the permitted finite angle descriptions. Their computation and the known answer-state preparations are non-oracle resources; any oracle calls used for parameter selection or other access to the hidden objective remain counted in addition to the $p$ simulated cost operations.

For QAOA, take $\ket{\psi_{\mathrm{in}}}=\ket+^{\otimes N}$, $W_0=I$, and $W_j=e^{-i\beta_jB}$ in~\eqref{eq:addition-cost-circuit}. For our prescribed cost angle $\pi/2$, choose $h_j=2^{L-2}$. The answer state
\begin{equation}
 \ket{\omega_L}=2^{-L/2}\sum_{a=0}^{2^L-1}e^{i\pi a/2}\ket a
 \quad\text{satisfies}\quad
 O_C\ket s\ket{\omega_L}
 =e^{-i(\pi/2)C(s)}\ket s\ket{\omega_L}.
 \label{eq:addition-qaoa-kickback}
\end{equation}
It has an exact Clifford preparation and can be left unchanged between all cost queries. The QAOA construction therefore uses exactly $p$ evaluation queries and $L$ reusable answer qubits, with no angle-rounding error.

\section{Why Fewer than $p$ Quantum Evaluation Queries Fail}
\label{sec:discrete-lower-bounds}

We start by proving that every quantum algorithm fixed independently of the sampled instance and using $q<p$ queries to the quantum evaluation oracle in Definition~\ref{def:addition-oracle} has average success probability at most~\eqref{eq:finite-quantum-bound}, as asserted in Theorem~\ref{thm:finite-hierarchy}. We compare it with a computation whose $j$th query evaluates a truncated objective depending only on $A$, $c_1,\ldots,c_j$, and $G_1,\ldots,G_j$. We bound both the distance between the computations and the success probability of the comparison output. The query, answer, and work registers may be entangled, and all processing between queries is unrestricted and oracle independent. {{Section~\ref{subsec:qaoa-instance-lower-bound} then proves Proposition~\ref{prop:qaoa-instance-lower-bound}, which holds for any instance, arbitrary instance-dependent angles fixed during an execution and direct readout.}}

\subsection{Proving the Lower Bound with a Truncated Objective}
\label{subsec:quantum-truncated-objectives}
In our model, a fixed-width unitary computation, for example, has the form
\[
 W_q(O_C\otimes I_{\mathrm{work}})\cdots
 W_1(O_C\otimes I_{\mathrm{work}})W_0\ket{\psi_{\mathrm{in}}},
\]
where $\ket{\psi_{\mathrm{in}}}$ is any normalized instance-independent initial state and $W_j$ acts jointly on the query, answer, and work registers. The lower-bound proof also allows intermediate measurements and adaptive processing. It remains valid if inverse and quantum-controlled evaluation calls are supplied, with every invocation counted once in the same total budget. We start by constructing the truncated objectives used for comparison in the lower bound proof of Section \ref{subsec:quantum-query-comparison}, show where they agree with the original objective, and derive the conditional probability of success for truncated objectives. The next subsection proves the lower bound using the true oracle.

The comparison queries with the truncated objective must agree with the true oracle except on a region whose probability can be bounded. Recall $h_i(r)=\prod_{\ell<i}M_\ell(r_\ell)$. For $1\leq j\leq p$, define
\begin{equation}
 C_{\mathrm{par}}^{[j]}(r)
 =\sum_{i<j}h_i(r)(1-M_i(r_i))F_i(r_i)
   +h_j(r)V_j(r_j).
 \label{eq:quantum-truncated-cost}
\end{equation}
This function depends only on $A$, $c_1,\ldots,c_j$, and $G_1,\ldots,G_j$. It stops at block $j$ without testing whether that block satisfies its equation. The corresponding truncated objective on candidate strings is
\begin{equation}
 C^{[j]}(s)=C_{\mathrm{par}}^{[j]}(\operatorname{par}(s)).
 \label{eq:quantum-truncated-code}
\end{equation}
If an earlier block fails, $C^{[j]}(s)$ is the ordinary first-failure value. Otherwise it is $V_j(r_j)$. Thus $C^{[j]}$ takes integer values in $[-1,m+1]$, within the signed-value range used to encode $C$.

These two objectives can differ only where block $j$ satisfies its constraints. In problem-register coordinates, this region and its projector, which acts as the identity on the answer and work registers, are
\begin{equation}
 \mathcal R_j=\{s:r_j(s)\in S_j\},\qquad
 \mathsf P_j
 =\sum_{s\in\mathcal R_j}\ket s\!\langle s|\otimes I_{\mathrm{ans,work}}.
 \label{eq:quantum-disagreement-region}
\end{equation}

\begin{lemma}[Agreement with a truncated objective]
\label{lem:quantum-truncated-agreement}
The true and truncated objectives satisfy
\begin{equation}
 C^{[j]}(s)=C(s)\qquad(s\notin\mathcal R_j).
 \label{eq:quantum-truncated-agreement}
\end{equation}
Their quantum evaluation queries agree outside $\mathcal R_j$ and have operator-norm difference at most two, for arbitrary answer states and every finite answer width. The same statements hold for inverse and controlled evaluation calls.
More generally, for any family $(U_v)_{v\in\mathbb Z}$ of unitaries on auxiliary registers fixed independently of the sampled instance, the two value-controlled operations
\[
 {\sum_s\ket s\!\langle s|\otimes U_{C(s)}
 \quad\text{and}\quad
 \sum_s\ket s\!\langle s|\otimes U_{C^{[j]}(s)}
}\]
agree outside $\mathcal R_j$ and have operator-norm difference at most two. The generalized statement also holds for inverse and controlled versions of these operations.
\end{lemma}

\begin{proof}
If an index $i<j$ is the first violated block, both expressions return $V_i(r_i)$. If no earlier block fails and $s\notin\mathcal R_j$, the first violated block is $j$ and both return $V_j(r_j)$. Agreement may also hold at other points. We only need the containing region in~\eqref{eq:quantum-disagreement-region}.

For every answer label $a$ and $s\notin\mathcal R_j$,
\[
 O_C\ket{s,a}
 =\ket{s,a+C(s)\bmod2^L}
 =\ket{s,a+C^{[j]}(s)\bmod2^L}
 =O_{C^{[j]}}\ket{s,a}.
\]
By linearity, agreement holds on arbitrary entangled query, answer, and work states supported outside $\mathcal R_j$. Both evaluation operators are unitary, so their difference has norm at most two. Subtraction replaces addition for inverse calls, a controlled call adds an identity block, and direct sums over finitely many answer widths preserve these properties. Tensoring with arbitrary work registers also preserves them.

For the QAOA state comparison, equality of the objectives gives, at every real angle,
\[
 e^{-i\theta C(s)}=e^{-i\theta C^{[j]}(s)}
 \quad(s\notin\mathcal R_j),\qquad
 |e^{-i\theta C(s)}-e^{-i\theta C^{[j]}(s)}|\leq2.
\]
These are identities for cost operators used in the QAOA analysis; they do not introduce another supplied oracle operation.
For the generalized assertion, equality of the values gives $U_{C(s)}\ket\alpha=U_{C^{[j]}(s)}\ket\alpha$ for every auxiliary state $\ket\alpha$ when $s\notin\mathcal R_j$. Both value-controlled operators are direct sums of unitaries, so their difference has norm at most two. Taking inverses, adding control registers, and taking direct sums over retained measurement records preserve these properties. 
\end{proof}

The next estimate applies to a state that depends on the input only through $A$ and $\{c_i,G_i\}_{i<j}$. The actual state before query $j$ need not have this property, because true oracle answers can depend on later blocks when the preceding blocks satisfy their equations. We therefore apply the estimate to the comparison computation, not to the actual query state.

\begin{lemma}[Conditional probability of the next target]
\label{lem:quantum-next-syndrome}
Fix $A$ and $\{c_i,G_i\}_{i<j}$. Let $\ket\Phi$ be any normalized query state determined by those data and input-independent operations, with arbitrary answer and work registers. Then
\begin{equation}
 \E\!\left[\norm{\mathsf P_j\ket\Phi}^2
       \,\middle|\,A,\{c_i,G_i\}_{i<j}\right]
 \leq\frac{1}{2^k-j}.
 \label{eq:quantum-conditional-mass}
\end{equation}
The expectation is over the remaining choices of $c_j$. The state $\ket\Phi$ need not be a QAOA state or lie in the encoded subspace, but it must have the stated dependence only on earlier data.
\end{lemma}
\begin{proof}
Conditional on the fixed data, $c_j$ is uniform over the $2^k-j$ nonzero vectors in $\F_2^k$ other than $c_1,\ldots,c_{j-1}$. The earlier functions $G_i$ do not change this law, since each is sampled using its own coset signs and depends only on $A$ and $c_i$.

Expand the query state in the full problem-register basis,
\[
 \ket\Phi=\sum_s\ket s\ket{\alpha_s},\qquad
 \sum_s\norm{\ket{\alpha_s}}^2=1,
\]
where $\ket{\alpha_s}$ includes every answer and work register. For each fixed $s$, the vector $Ar_j(s)$ can equal at most one remaining choice of $c_j$. Therefore
\begin{align*}
 &\E\!\left[\norm{\mathsf P_j\ket\Phi}^2
       \,\middle|\,A,\{c_i,G_i\}_{i<j}\right]\\
 &\quad=\sum_s\norm{\ket{\alpha_s}}^2
   \Pr\!\left\{c_j=Ar_j(s)
      \,\middle|\,A,\{c_i,G_i\}_{i<j}\right\}\\
 &\quad\leq\frac{1}{2^k-j}\sum_s\norm{\ket{\alpha_s}}^2
 =\frac{1}{2^k-j}.
\end{align*}
\end{proof}

\subsection{The Quantum Query Comparison}
\label{subsec:quantum-query-comparison}

We compare the actual algorithm with a computation whose $j$th query is answered by the oracle for $C^{[j]}$. The truncated objectives appear only in this analysis. The algorithm queries only $C$. Before its $j$th query, the comparison computation has used only $A$ and $\{c_i,G_i\}_{i<j}$, so Lemma~\ref{lem:quantum-next-syndrome} bounds its expected probability in $\mathcal R_j$. That probability controls the distance between the two computations. The same count of remaining syndromes bounds the chance that the comparison output satisfies the constraints of block $q+1$. These give the two terms in the following success bound.

{The proof uses quantum evaluation queries from Definition~\ref{def:addition-oracle}. It does not restrict the answer register to the Fourier state used to simulate QAOA cost operators. The algorithm may store the exact objective value, process it reversibly, and uncompute it, with every oracle invocation counted.}

\begin{proposition}[Lower bound with arbitrary quantum processing]
\label{prop:discrete-quantum-lower-bound}
For $0\leq q<p$, any quantum algorithm fixed independently of the sampled instance and using at most $q$ quantum evaluation queries has average success probability over the ensemble at most
\begin{equation}
 \min\left\{1,
 \frac{2}{2^k-q-1}
   +8q\sum_{j=1}^q\frac{1}{2^k-j}\right\}
 \leq\min\left\{1,\frac{2+8q^2}{2^k-q-1}\right\}.
 \label{eq:quantum-full-hybrid-bound}
\end{equation}
The sum is 0 for $q=0$. Success can mean exact minimization or additive error $0<\epsilon<1$.
\end{proposition}
\begin{proof}
For $q=0$, the output is independent of the hidden input. Conditional on $A$, each candidate string $s$ satisfies $Ar_1(s)=c_1$ for at most one of the $2^k-1$ possible nonzero syndromes $c_1$. Averaging over the output therefore bounds success by $1/(2^k-1)$, which implies~\eqref{eq:quantum-full-hybrid-bound}. This includes $p=1$, since $q<p$ then forces $q=0$. For the remaining argument, assume $q\geq1$.

{We may purify the algorithm, retaining all intermediate measurement records in work registers. For a measurement with operators $\{K_a\}_a$, retain the outcome through the isometry}
\begin{equation}
 \ket\psi\longmapsto\sum_a\ket a_{\mathrm{record}}K_a\ket\psi,
 \qquad \sum_aK_a^\dagger K_a=I.
 \label{eq:quantum-measurement-record}
\end{equation}
The second identity makes this map norm preserving. Tracing out the record recovers the original postmeasurement mixture,
\[
 \operatorname{Tr}_{\mathrm{record}}
 \left(\sum_{a,b}\ket a\!\langle b|\otimes
   K_a\ket\psi\!\langle\psi|K_b^\dagger\right)
 =\sum_aK_a\ket\psi\!\langle\psi|K_a^\dagger.
\]
{Later operations are controlled by the retained outcome. This includes choices of answer width and of inverse or controlled evaluation calls; direct sums over the finitely many record subspaces preserve Lemma~\ref{lem:quantum-truncated-agreement}. Mixed initial states can be purified, and discarded registers can be retained. These changes preserve the output distribution and query budget.}

The operations between queries can therefore be taken to be input-independent unitaries $W_j$, controlled by the records when needed. An algorithm making at most $q$ calls on every branch has $q$ query positions after padding halted branches with inactive controlled calls. The controlled-call argument below applies to these positions and counts at most $q$ calls in total. The initialization is also input independent, although it may depend on all parameters known to the algorithm.

{Let $\mathsf O_j$ be the quantum evaluation operation in query position $j$, and let $\mathsf O_j^{[j]}$ be the same operation with $C$ replaced by $C^{[j]}$. Both computations use the same answer registers, inverse or control conventions, and measurement-record controls. Write their states after the following interquery unitary as}
\begin{equation}
 \ket{\psi_j}=W_j\mathsf O_j\ket{\psi_{j-1}},\qquad
 \ket{\varphi_j}=W_j\mathsf O_j^{[j]}\ket{\varphi_{j-1}},\qquad
 \ket{\psi_0}=\ket{\varphi_0}.
 \label{eq:quantum-two-computations}
\end{equation}
The comparison state $\ket{\varphi_{j-1}}$ depends only on $A$ and $\{c_i,G_i\}_{i<j}$, and in particular not on $c_j$. This follows by induction from~\eqref{eq:quantum-truncated-cost}, since comparison query $i$ uses only $A$ and $\{c_h,G_h\}_{h\leq i}$, and every $W_i$ is input independent.

Lemma~\ref{lem:quantum-truncated-agreement} implies
\begin{equation}
 (\mathsf O_j-\mathsf O_j^{[j]})(I-\mathsf P_j)=0,
 \qquad \norm{\mathsf O_j-\mathsf O_j^{[j]}}\leq2.
 \label{eq:quantum-query-support}
\end{equation}
These identities hold for arbitrary answer and work registers, including the retained measurement records. Subtracting the two recurrences in~\eqref{eq:quantum-two-computations} gives
\begin{align*}
 \ket{\psi_j}-\ket{\varphi_j}
 &=W_j\mathsf O_j
    (\ket{\psi_{j-1}}-\ket{\varphi_{j-1}})\\
 &\quad+W_j(\mathsf O_j-\mathsf O_j^{[j]})
               \ket{\varphi_{j-1}}.
\end{align*}
Taking norms and using~\eqref{eq:quantum-query-support},
\[
 \norm{\ket{\psi_j}-\ket{\varphi_j}}
 \leq\norm{\ket{\psi_{j-1}}-\ket{\varphi_{j-1}}}
   +2\norm{\mathsf P_j\ket{\varphi_{j-1}}}.
\]
The initial difference is 0. Summing and applying Cauchy--Schwarz,
\begin{align}
 \E\norm{\ket{\psi_q}-\ket{\varphi_q}}^2
 &\leq4\E\left(\sum_{j=1}^q
       \norm{\mathsf P_j\ket{\varphi_{j-1}}}\right)^2\notag\\
 &\leq4q\sum_{j=1}^q
      \E\norm{\mathsf P_j\ket{\varphi_{j-1}}}^2\notag\\
 &\leq4q\sum_{j=1}^q\frac{1}{2^k-j}.
 \label{eq:quantum-hybrid-distance}
\end{align}
For the last inequality, condition on $A$ and $\{c_i,G_i\}_{i<j}$ in summand $j$, apply Lemma~\ref{lem:quantum-next-syndrome}, and then average. We note that no independence between the errors at different queries is required.

We next bound success of the comparison computation under an arbitrary final measurement and classical output rule. Combine these operations into a POVM $\{M_y\}_y$ whose labels are the proposed output strings. Any failure outcome can be included as an additional label. The operators $M_y$ are fixed independently of the sampled input. Conditional on $A$ and $\{c_i,G_i\}_{i\leq q}$, $\ket{\varphi_q}$ is independent of the next syndrome $c_{q+1}$, which has $2^k-q-1$ remaining choices. For each fixed output $y$, its parity label $r_{q+1}(y)$ can satisfy at most 1 such choice. Thus
\begin{align}
 &\E\Pr_{\varphi_q}\{r_{q+1}(y)\in S_{q+1}\}\notag\\
 &\quad=\E\sum_y
   \mathbf 1_{\{Ar_{q+1}(y)=c_{q+1}\}}
           \langle\varphi_q|M_y|\varphi_q\rangle\notag\\
 &\quad\leq\frac{1}{2^k-q-1}
      \E\sum_y\langle\varphi_q|M_y|\varphi_q\rangle
 \leq\frac{1}{2^k-q-1}.
 \label{eq:quantum-reference-output}
\end{align}
The expectation can be taken first over $c_{q+1}$ with the conditioning fixed. Invalid or failure outputs contribute 0 to the event.

For each fixed instance, let $M_{\mathcal I}$ be the POVM effect obtained by summing $M_y$ over its successful outputs. It satisfies $0\leq M_{\mathcal I}\leq I$. By~\eqref{eq:finite-success-event}, every successful output lies in the next-block event used in~\eqref{eq:quantum-reference-output}. Decompose the successful component as
\[
 M_{\mathcal I}^{1/2}\ket{\psi_q}
 =M_{\mathcal I}^{1/2}\ket{\varphi_q}
   +M_{\mathcal I}^{1/2}(\ket{\psi_q}-\ket{\varphi_q}).
\]
The squared triangle inequality and $\norm{M_{\mathcal I}^{1/2}}\leq1$ give
\begin{align*}
 \Pr_{\psi_q}\{\text{success}\}
 &=\norm{M_{\mathcal I}^{1/2}\ket{\psi_q}}^2\\
 &\leq2\norm{M_{\mathcal I}^{1/2}\ket{\varphi_q}}^2
   +2\norm{\ket{\psi_q}-\ket{\varphi_q}}^2.
\end{align*}
Although the success effect depends on the instance, its norm is at most 1 for every instance, so this inequality holds pointwise. Averaging, then using~\eqref{eq:quantum-reference-output} and~\eqref{eq:quantum-hybrid-distance}, yields
\[
 \E\Pr_{\psi_q}\{\text{success}\}
 \leq\frac{2}{2^k-q-1}
   +8q\sum_{j=1}^q\frac{1}{2^k-j}.
\]
Since $q<p\leq2^k-1$, the final denominator is positive and
\[
 \sum_{j=1}^q\frac{1}{2^k-j}
 \leq\frac{q}{2^k-q-1}.
\]
Capping the probability by 1 proves~\eqref{eq:quantum-full-hybrid-bound}, and hence~\eqref{eq:finite-quantum-bound}.
\end{proof}

\begin{lemma}[{Total evaluation-query accounting}]
\label{lem:quantum-mixed-access}
{The bound~\eqref{eq:quantum-full-hybrid-bound} counts every invocation of the quantum evaluation oracle, including inverse, controlled, adaptive, and classical evaluation calls. Queries used for parameter selection, intermediate evaluation, or additional circuit executions all share the same total budget $q<p$.}
\end{lemma}

\begin{proof}
{Inverse, controlled, and record-dependent evaluation operations obey the same agreement and norm-two bounds by Lemma~\ref{lem:quantum-truncated-agreement}, so they are already included in Proposition~\ref{prop:discrete-quantum-lower-bound}. A classical evaluation within a quantum algorithm is one evaluation query into an all-zero answer register followed by measurement. It therefore consumes one call in the same budget. Retaining the records of these calls and of separate executions gives a single computation covered by the proposition, with every invocation counted.}
\end{proof}

\subsection{\texorpdfstring{{QAOA with Arbitrary Angles on Every Instance}}{QAOA with Arbitrary Angles on Every Instance}}
\label{subsec:qaoa-instance-lower-bound}
Proposition~\ref{prop:discrete-quantum-lower-bound} allows arbitrary quantum processing and bounds success on average over the ensemble. While using a uniform circuit is a natural way to express the power of the algorithm over an ensemble, QAOA can use optimal angles for each different instance. For this reason, a general query complexity bound is also not useful as a more general algorithm can ignore its oracle and only try to recover the optimum from some angles that encode the answer. However, we can still obtain a lower bound for QAOA by using the explicit product structure of the QAOA circuit uniformly over all cost and mixer angles. Unlike the ensemble-based lower bound proof, the comparison computation leaves each block not yet used by a truncated cost phase in its uniform state, so the probability of its target set can be calculated without averaging over syndromes.

For the main proof of this section, we need agreement of the cost operators generated by the true and truncated cost functions of the earlier sections at arbitrary real angles.
\begin{lemma}[Agreement of true and truncated cost operators]
\label{lem:qaoa-truncated-cost-agreement}
Fix an allowed objective instance and $1\leq j\leq p$. For every real $\theta$, the cost operators $e^{-i\theta C}$ and $e^{-i\theta C^{[j]}}$ agree on states supported outside $\mathcal R_j$ and have operator-norm difference at most two.
\end{lemma}

\begin{proof}
Equation~\eqref{eq:quantum-truncated-agreement} gives, at every real angle,
\[
 e^{-i\theta C(s)}=e^{-i\theta C^{[j]}(s)}
 \quad(s\notin\mathcal R_j),\qquad
 |e^{-i\theta C(s)}-e^{-i\theta C^{[j]}(s)}|\leq2.
\]
Both cost operators are diagonal, so these pointwise identities give agreement outside $\mathcal R_j$ and the operator-norm bound. These are identities for cost operators used in the QAOA analysis; they do not introduce another supplied oracle operation.
\end{proof}

\begin{proof}[{Proof of Proposition~\ref{prop:qaoa-instance-lower-bound}}]
Fix the instance and the angles throughout the proof. Lemma~\ref{lem:discrete-parity-representation} identifies~\eqref{eq:qaoa-instance-ansatz} with an evolution on parity labels starting in $\ket u^{\otimes p}$, where $\ket u=\ket+^{\otimes m}$. Its mixer has the explicit factorization
\begin{equation}
 e^{-i\beta B_{\mathrm w}}
 =\bigotimes_{i=1}^pe^{i\beta w_i\sum_{\ell=1}^mX_{i,\ell}},
 \qquad
 e^{i\beta w_i\sum_{\ell=1}^mX_{i,\ell}}\ket u
 =e^{i\beta w_im}\ket u.
 \label{eq:qaoa-instance-mixer}
\end{equation}
Thus every mixer angle preserves the uniform state of a block up to its displayed scalar phase.

Use the truncated costs $C_{\mathrm{par}}^{[j]}$ from~\eqref{eq:quantum-truncated-cost} only in the comparison computation. Define the true and comparison parity-label states by
\begin{align}
 \ket{\psi_j^{\mathrm{par}}}
 &=e^{-i\beta_jB_{\mathrm w}}e^{-i\gamma_jC_{\mathrm{par}}}
    \ket{\psi_{j-1}^{\mathrm{par}}},\notag\\
 \ket{\varphi_j^{\mathrm{par}}}
 &=e^{-i\beta_jB_{\mathrm w}}e^{-i\gamma_jC_{\mathrm{par}}^{[j]}}
    \ket{\varphi_{j-1}^{\mathrm{par}}},\notag\\
 \ket{\psi_0^{\mathrm{par}}}
 &=\ket{\varphi_0^{\mathrm{par}}}=\ket u^{\otimes p}.
 \label{eq:qaoa-instance-comparison}
\end{align}
Since $C_{\mathrm{par}}^{[j]}$ depends only on blocks $1,\ldots,j$, induction using~\eqref{eq:qaoa-instance-mixer} gives
\begin{equation}
 \ket{\varphi_j^{\mathrm{par}}}
 =\ket{\xi_j^{[j]}}\otimes\ket u^{\otimes(p-j)},
 \qquad \norm{\ket{\xi_j^{[j]}}}=1.
 \label{eq:qaoa-instance-uniform-blocks}
\end{equation}
Here $\ket{\xi_j^{[j]}}$ is the state of the first $j$ blocks, including the scalar phases from the uniform later blocks. Before comparison query $j$, block $j$ is therefore uniform and unentangled with the earlier blocks. Full row rank gives $|S_j|=2^{m-k}$, so the projector from~\eqref{eq:quantum-disagreement-region} satisfies the pointwise identity
\begin{equation}
 \norm{\mathsf P_j\mathcal V\ket{\varphi_{j-1}^{\mathrm{par}}}}^2
 =2^{-m}|S_j|=2^{-k}.
 \label{eq:qaoa-instance-target-mass}
\end{equation}
This identity holds even if the fixed angles depend on the entire instance.

Lemma~\ref{lem:qaoa-truncated-cost-agreement} bounds the difference of the true and truncated cost operators by $2$ on this region and by $0$ outside it. Subtracting~\eqref{eq:qaoa-instance-comparison} and using unitarity of the mixer gives
\begin{align*}
 \norm{\ket{\psi_j^{\mathrm{par}}}-\ket{\varphi_j^{\mathrm{par}}}}
 &\leq\norm{\ket{\psi_{j-1}^{\mathrm{par}}}-\ket{\varphi_{j-1}^{\mathrm{par}}}}\\
 &\quad+2\norm{\mathsf P_j\mathcal V\ket{\varphi_{j-1}^{\mathrm{par}}}}.
\end{align*}
The initial states agree, and~\eqref{eq:qaoa-instance-target-mass} therefore yields
\begin{equation}
 \norm{\ket{\psi_q^{\mathrm{par}}}-\ket{\varphi_q^{\mathrm{par}}}}
 \leq2q\,2^{-k/2}.
 \label{eq:qaoa-instance-state-distance}
\end{equation}

Let $\Pi_{\mathrm{opt}}^{\mathrm{par}}=\sum_{r\in S_1\times\cdots\times S_p}\ket r\!\langle r|$ be the projector onto optimal parity labels. The last $p-q$ blocks in~\eqref{eq:qaoa-instance-uniform-blocks} are independent uniform states, each with target probability $2^{-k}$. Consequently,
\begin{equation}
 \norm{\Pi_{\mathrm{opt}}^{\mathrm{par}}\ket{\varphi_q^{\mathrm{par}}}}^2
 \leq\prod_{i=q+1}^p2^{-m}|S_i|=2^{-(p-q)k}.
 \label{eq:qaoa-instance-comparison-success}
\end{equation}
By the measurement identity in Lemma~\ref{lem:discrete-parity-representation} and the triangle inequality,
\begin{align*}
 \Pr\{C(s)=-2\}
 &=\norm{\Pi_{\mathrm{opt}}^{\mathrm{par}}\ket{\psi_q^{\mathrm{par}}}}^2\\
 &\leq\left(
   \norm{\Pi_{\mathrm{opt}}^{\mathrm{par}}\ket{\varphi_q^{\mathrm{par}}}}
   +\norm{\ket{\psi_q^{\mathrm{par}}}-\ket{\varphi_q^{\mathrm{par}}}}
   \right)^2\\
 &\leq\left(2^{-(p-q)k/2}+2q\,2^{-k/2}\right)^2.
\end{align*}
Since $p-q\geq1$, this proves~\eqref{eq:qaoa-instance-success-bound} for every set of angles. For $q=0$, direct measurement of $\ket u^{\otimes p}$ has success probability $(2^{-k})^p$.
\end{proof}

Consecutive mixer evolutions without an intervening cost phase combine by adding their angles, and a mixer before the first cost phase acts on $\ket+^{\otimes N}$ only by a scalar. {{The bound therefore also covers standard QAOA circuits with fewer than $p$ cost phases and additional mixer evolutions, for the measured candidate itself without classical output processing.}}

\begin{proof}[{Proof of Theorem~\ref{thm:finite-hierarchy}, part~2}]
{Proposition~\ref{prop:discrete-quantum-lower-bound} proves~\eqref{eq:finite-quantum-bound} on average over the objective ensemble, including the zero-query case. Lemma~\ref{lem:quantum-mixed-access} accounts for every evaluation query. This proves part~2. Section~\ref{sec:discrete-classical-lower-bound} proves the remaining classical bound and completes the theorem.}
\end{proof}

\section{Classical Lower Bound}
\label{sec:discrete-classical-lower-bound}

{{This section proves the classical evaluation-query bound in the third assertion of Theorem~\ref{thm:finite-hierarchy}.}} Recall that $\mathcal W=\operatorname{row}(A)\subseteq\F_2^m$ is the $k$-dimensional space spanned by the rows of the hidden matrix $A$. The target set $S_1=\{r\in\F_2^m:Ar=c_1\}$ consists of the acceptable parity labels of the first block. A candidate string $s$ satisfies that block's constraint exactly when $r_1(s)\in S_1$. We first compute the probabilities that a fixed label lies in $S_1$ and that a nonzero difference belongs to $\mathcal W$. We then couple an adaptive transcript to responses independent of $A$ and the syndromes $c_1,\ldots,c_p$, and count these events.

\subsection{Probabilities of Informative Classical Queries}
\label{subsec:classical-counting}

The classical lower bound uses the random signs as well as the unknown syndromes. When $r_1(s)\notin S_1$, the evaluation oracle returns
\begin{equation}
 C(s)=G_1(r_1(s))+\wt(r_1(s))
 \qquad(r_1(s)\notin S_1).
 \label{eq:classical-first-block-response}
\end{equation}
The first-block label $r_1(s)$ and its Hamming weight are known to the algorithm, so this response reveals the sign $G_1(r_1(s))$ at that label. Values of $G_1$ on distinct row-space cosets are independent uniformly sampled signs. A query can give additional information about the hidden matrix $A$ and syndrome $c_1$ by landing in $S_1$ or by supplying a second distinct label from a previously queried coset. Two distinct labels share a coset exactly when their difference is a nonzero element of $\mathcal W$. The probability of the first event depends on the laws of $\ker A$ and $c_1$, and that of the second on the law of $\mathcal W$. We give these rules and then compute both probabilities at fixed labels.

Set $d=m-1$ and let $\langle\mathbf 1\rangle=\{0,\mathbf 1\}$. Since $A\mathbf 1=0$, the map $r\mapsto Ar$ factors through the quotient
\begin{equation}
 \mathcal Q=\F_2^m/\langle\mathbf 1\rangle,
 \qquad \dim\mathcal Q=d.
 \label{eq:classical-quotient}
\end{equation}
Recall that $E_{\mathrm{even}}=\{h\in\F_2^m:h\cdot\mathbf 1=0\}$ is the subspace of $m$-bit vectors with even Hamming weight, of dimension $d=m-1$. We compute the two membership probabilities using the sampling laws of the quotient kernel and the row space.

\begin{lemma}[Probabilities of target and row-space membership]
\label{lem:classical-event-probabilities}
For $r\notin\langle\mathbf 1\rangle$,
\begin{equation}
 \Pr_{A,c_1}\{r\in S_1\}=\frac{2^{d-k}}{2^d-1}.
 \label{eq:classical-mark-probability}
\end{equation}
For $r=0$ or $r=\mathbf 1$ this probability is 0. For every nonzero $h\in\F_2^m$,
\begin{equation}
 \Pr_A\{h\in\mathcal W\}
 =\begin{cases}
 (2^k-1)/(2^d-1),&h\in E_{\mathrm{even}},\\
 0,&h\notin E_{\mathrm{even}}.
 \end{cases}
 \label{eq:classical-row-space-probability}
\end{equation}
\end{lemma}
\begin{proof}
The matrix $A$ is sampled uniformly from all $k\times m$ binary matrices with $\operatorname{rank}A=k$ and $A\mathbf 1=0$. The induced map $\overline A:\mathcal Q\to\F_2^k$ is therefore uniformly distributed over the surjective linear maps. Its kernel is a uniformly distributed $(d-k)$-dimensional subspace of $\mathcal Q$. To see the last statement, fix a candidate kernel $K$. The surjections with that kernel are exactly the isomorphisms $\mathcal Q/K\to\F_2^k$, whose number $|\operatorname{GL}(k,2)|$ does not depend on $K$.

The row space $\mathcal W$ is uniformly distributed among the $k$-dimensional subspaces of $E_{\mathrm{even}}$. Indeed, each such subspace has the same number of ordered bases,
\begin{equation}
 \prod_{a=0}^{k-1}(2^k-2^a).
 \label{eq:classical-basis-count}
\end{equation}
These are two different uniform subspace statements, the first about a quotient kernel and the second about a row space. Their dimensions determine the two probability factors.

Let $\overline r$ be the nonzero class of $r$ in $\mathcal Q$. Symmetry among the $2^d-1$ nonzero vectors and the fixed number $2^{d-k}-1$ of nonzero kernel vectors give
\[
 \Pr_A\{Ar=0\}
 =\Pr_A\{\overline r\in\ker\overline A\}
 =\frac{2^{d-k}-1}{2^d-1}.
\]
For a fixed $A$ with $Ar\ne0$, the uniformly sampled nonzero syndrome satisfies $\Pr_{c_1}\{c_1=Ar\mid A\}=1/(2^k-1)$. Consequently,
\begin{align*}
 \Pr_{A,c_1}\{Ar=c_1\}
 &=\left(1-\frac{2^{d-k}-1}{2^d-1}\right)
              \frac{1}{2^k-1}\\
 &=\frac{2^d-2^{d-k}}{(2^d-1)(2^k-1)}
 =\frac{2^{d-k}}{2^d-1}.
\end{align*}
For $r\in\{0,\mathbf 1\}$, $Ar=0\ne c_1$.

For the second assertion, $\mathcal W$ is sampled uniformly from the $k$-dimensional subspaces of $E_{\mathrm{even}}$, so $\Pr_A\{h\in\mathcal W\}$ is the same for every $0\ne h\in E_{\mathrm{even}}$. For each possible row space, the sum over all nonzero even-parity vectors satisfies
\[
 \sum_{h'\in E_{\mathrm{even}}\setminus\{0\}}
   \mathbf 1_{\{h'\in\mathcal W\}}
 =|\mathcal W\setminus\{0\}|=2^k-1.
\]
Taking $\E_A$ of this finite sum replaces each indicator by $\Pr_A\{h'\in\mathcal W\}$. There are $2^d-1$ terms, all with the same membership probability, so
\[
 (2^d-1)\Pr_A\{h\in\mathcal W\}=2^k-1
 \qquad(0\ne h\in E_{\mathrm{even}}).
\]
If $h\notin E_{\mathrm{even}}$, it cannot belong to $\mathcal W\subseteq E_{\mathrm{even}}$. This proves~\eqref{eq:classical-row-space-probability}.
\end{proof}

\subsection{Coupling an Adaptive Classical Transcript}
\label{subsec:classical-adaptive-coupling}

We cannot apply the preceding membership probabilities directly to the real adaptive first-block parity labels $r$ or their nonzero differences $h$, because these vectors can depend on observed objective values, which are determined by $A$, $c_1,\ldots,c_p$, and $G_1,\ldots,G_p$. Instead, we first generate an entire comparison transcript independently of $A$ and $c_1,\ldots,c_p$. We then couple it to the real transcript until one of the informative events occurs. Fix the algorithm's random coins, so its next query and final output are deterministic functions of the observed responses.

For each distinct label $r\in\F_2^m$, sample $Z_r$ independently and uniformly from $\{-1,1\}$. Repeated queries to the same label use the same $Z_r$. Run the algorithm using the comparison response
\begin{equation}
 C_0(s)=Z_{r_1(s)}+\wt(r_1(s)).
 \label{eq:classical-comparison-response}
\end{equation}
This integer response is used for every $s$, including when $r_1(s)\in S_1$, because generating the comparison response does not test that membership or switch to a later block. The membership events below are used only in the coupling analysis. The comparison need not encode a valid problem instance. It is only a law for the responses. Since $A$ and $c_1,\ldots,c_p$ are sampled independently of all $Z_r$, the complete sequence of comparison queries and its proposed output are independent of the matrix and syndromes.

Write $R_1,\ldots,R_q$ for the first-block parity labels of these comparison queries, and $R_{\mathrm{out}}$ for that of the final proposed output. Define
\begin{align}
 \mathcal B_{\mathrm{mark}}
 &=\left\{R_t\in S_1\text{ for some }1\leq t\leq q\right\}
      \cup\{R_{\mathrm{out}}\in S_1\},
 \label{eq:classical-mark-event}\\
 \mathcal B_{\mathrm{pair}}
 &=\left\{R_t\ne R_u,\ R_t+R_u\in\mathcal W
     \text{ for some }1\leq u<t\leq q\right\}.
 \label{eq:classical-pair-event}
\end{align}
The distinctness condition is essential because a repeated query has difference 0, always in the row space, but reveals no fresh sign relation.

\begin{proposition}[Adaptive classical evaluation-query bound]
\label{prop:discrete-classical-lower-bound}
Every randomized adaptive classical algorithm using $q$ exact evaluation queries has average success probability over the ensemble at most
\[
 \min\left\{1,
 \frac{(q+1)2^{m-1-k}+\binom q2(2^k-1)}{2^{m-1}-1}\right\}.
\]
For $k=\lfloor(m-1)/3\rfloor$, average success probability at least $\sigma>0$ requires $q\geq(\sqrt{1+\sigma}-1)2^k-1$. Computation between queries is unrestricted.
\end{proposition}

\begin{proof}
To construct the coupling, use the sampled matrix $A$ and syndromes $c_1,\ldots,c_p$ in the real run. Suppose the two runs have received identical responses so far, and the queries made so far satisfy neither of the query conditions defining $\mathcal B_{\mathrm{mark}}$ and $\mathcal B_{\mathrm{pair}}$ in~\eqref{eq:classical-mark-event}--\eqref{eq:classical-pair-event}. The same responses and fixed coins give the same next query string $s$. If its first-block parity label $r=r_1(s)$ is a previously queried label, use the already assigned sign. Otherwise, provided the pair event has not occurred, $r$ lies in a row-space coset not yet queried. Write its fixed coset representation as $r=a+A^{\mathsf T}t$ and assign
\begin{equation}
 \zeta_{1,a+\mathcal W}=(-1)^{c_1\cdot t}Z_r.
 \label{eq:classical-sign-assignment}
\end{equation}
The next query string $s$ and its first-block parity label $r=r_1(s)$ are determined before revealing the comparison sign $Z_r$ for the previously unqueried label $r$. Given $A$ and $c_1$, whether $r\in S_1$ or $r$ shares a row-space coset with a distinct previously queried label is also determined before $Z_r$ is revealed. Conditional on $A$, the syndromes, and the preceding comparison responses, $Z_r$ is still uniformly distributed on $\{-1,1\}$. Multiplication by the fixed factor $(-1)^{c_1\cdot t}$ therefore gives a fresh uniformly distributed coset sign. The actual table then satisfies
\[
 G_1(r)=(-1)^{c_1\cdot t}\zeta_{1,a+\mathcal W}
       =(-1)^{2c_1\cdot t}Z_r=Z_r.
\]
If $r\notin S_1$, equations~\eqref{eq:classical-first-block-response} and~\eqref{eq:classical-comparison-response} give identical responses.

By induction, the transcripts agree until a query enters $S_1$ or two distinct queried labels occupy the same row-space coset. Unassigned coset signs of $G_1$ and the functions $G_2,\ldots,G_p$ are completed using their independent sampling rules, so the real input has the law of the ensemble. After the first informative query, the real run continues with its actual oracle and need not match the comparison. No independence is inferred from covariance alone. The coupling uses the independent coset signs in~\eqref{eq:finite-sign-sampling}.

If neither event in~\eqref{eq:classical-mark-event}--\eqref{eq:classical-pair-event} occurs, every query response agrees and the output is the same in both runs. Its first block is outside $S_1$, so it has objective value at least $-1$, strictly above the optimum $-2$, and is unsuccessful. Hence
\begin{equation}
 \Pr\{\text{success}\}
 \leq\Pr(\mathcal B_{\mathrm{mark}}\cup\mathcal B_{\mathrm{pair}}).
 \label{eq:classical-success-in-bad-event}
\end{equation}
Let $\mathcal T_0$ denote the complete comparison transcript. We condition on $\mathcal T_0$, not on the absence of the informative events. This leaves $A$ and the syndromes with their original law. The comparison labels and output are now fixed, so a conditional union bound gives
\begin{align}
 &\Pr(\mathcal B_{\mathrm{mark}}\cup\mathcal B_{\mathrm{pair}}
     \mid\mathcal T_0)\notag\\
 &\quad\leq
   \sum_{r\in\{R_1,\ldots,R_q,R_{\mathrm{out}}\}}
     \Pr_{A,c_1}\{r\in S_1\}
   +\sum_{\substack{h\in\{R_t+R_u:1\leq u<t\leq q\}\\h\ne0}}
     \Pr_A\{h\in\mathcal W\}.
 \label{eq:classical-conditional-union-bound}
\end{align}
There are at most $q+1$ fixed candidate target labels, including the output, and at most $\binom q2$ nonzero candidate pair differences. Repeated labels contribute no nonzero difference. The output adds a candidate membership event but no additional pair event, because its sign is not observed unless it is itself queried. Applying Lemma~\ref{lem:classical-event-probabilities} and then averaging over $\mathcal T_0$ gives
\begin{align}
 \Pr\{\text{success}\}
 &\leq(q+1)\frac{2^{d-k}}{2^d-1}
        +\binom q2\frac{2^k-1}{2^d-1}\notag\\
 &=\frac{(q+1)2^{m-1-k}+\binom q2(2^k-1)}{2^{m-1}-1}.
 \label{eq:classical-transcript-bound}
\end{align}
Finally, average over the algorithm's fixed random coins and cap the result by 1 to obtain~\eqref{eq:finite-classical-bound}.

For completeness, the exponential query requirement follows directly from this formula. With $k=\lfloor d/3\rfloor$, we have $d\geq3k$ and $2^d-1\geq2^{d-1}$. Thus
\begin{align}
 \Pr\{\text{success}\}
 &\leq2(q+1)2^{-k}+q(q-1)2^{k-d}\notag\\
 &\leq2(q+1)2^{-k}+q^2 2^{-2k}.
 \label{eq:classical-simplified-bound}
\end{align}
If success is at least $\sigma>0$, set $z=(q+1)2^{-k}\geq0$. Then
\[
 \sigma\leq2z+z^2=(z+1)^2-1,
 \qquad
 z\geq\sqrt{1+\sigma}-1,
\]
and therefore
\begin{equation}
 q\geq\bigl(\sqrt{1+\sigma}-1\bigr)2^k-1.
 \label{eq:classical-explicit-query-requirement}
\end{equation}
This proves $\Omega(2^k)=2^{\Omega(m)}$ classical queries for constant ensemble-averaged success probability. At fixed $p$, the bound is $2^{\Omega(N)}$. Computation between queries is unrestricted. A finite difference on the bit-string domain requires its individual evaluation queries. There is no separate derivative oracle in this discrete problem.
\end{proof}

\begin{proof}[{Proof of Theorem~\ref{thm:finite-hierarchy}, part~3}]
{Proposition~\ref{prop:discrete-classical-lower-bound} gives~\eqref{eq:finite-classical-bound} and the stated exponential query requirement, proving the third assertion. The first two assertions were proved in Sections~\ref{sec:discrete-construction} and~\ref{sec:discrete-lower-bounds}, respectively. This completes the proof of Theorem~\ref{thm:finite-hierarchy}.}
\end{proof}

 \section{Proofs of the Oracle Separations}
\label{app:oracle-search}

We prove Theorems~\ref{thm:fixed-oracle-search} and~\ref{thm:short-advice-hierarchy}, stated in Sections~\ref{subsec:fixed-oracle-results} and~\ref{subsec:nonuniform-oracle-results}, respectively. Recall from Section \ref{subsec:fixed-oracle-results} that for each fixed $p$, the nontrivial classical input is $1^m$, and success means returning a candidate string $s$ with $R_p^F(1^m,s)=1$. The hidden objective $C_{p,m}$ is accessed through $F$. We first give a uniform finite-gate-set (i.e. Clifford+T) QAOA algorithm for the encoded relation $R_p^F$ and a diagonalization proving the uniform separations. We then count the permitted advice strings and choose one oracle that realizes both the uniform hierarchies and polylog-advice separations. Section~\ref{subsec:oracle-search-classes} defines the uniform classes and witness encoding; Section~\ref{subsec:nonuniform-oracle-results} defines the polylog-advice classes.

\subsection{Uniform Finite-Gate QAOA Algorithms}
\label{subsec:oracle-search-encoding}
The fixed-oracle separations require a QAOA solver in $\mathsf{QAOA}^F[p]$, whose bounded-error guarantee applies to the implemented circuit over the fixed finite gate set (Definition~\ref{def:oracle-search-classes}). Section~\ref{sec:discrete-construction} proves the success bound using exact mixer rotations. We therefore approximate these rotations by finite gate sequences and control the resulting change in success probability, while keeping the cost phases exact with one evaluation query per layer. The following proposition shows that one polynomial-time procedure generates a sufficiently accurate circuit from $1^m$, preserving bounded-error success on every allowed objective without increasing the $p$-query budget.

  {{Fix $p\geq1$ and $m\geq m_0(p)$, with $N=m(2^p-1)$, $k=\lfloor(m-1)/3\rfloor$, and the ensemble $\mathcal E_{p,m}$ from Section~\ref{subsec:fixed-oracle-results}. The threshold~\eqref{eq:oracle-search-threshold} was chosen so that the following compilation gives bounded-error success on every allowed objective.}}  Put
 \[
 {{\eta_m^{\mathrm{unif}}}=\min\{1/24,m^{-2}\}.
}\]
The threshold ensures $2^k\geq192p^3$, and {${\eta_m^{\mathrm{unif}}}$ } is the error budget for compiling the mixer rotations in the next proposition.

\begin{proposition}[Uniform finite-gate QAOA at fixed depth]
\label{prop:oracle-search-qaoa}
For every fixed $p\geq1$ and $m\geq m_0(p)$, a uniform $p$-layer QAOA algorithm uses $N=m(2^p-1)$ candidate qubits, $L=O(\log m)$ reusable answer qubits, $p$ quantum evaluation queries, and polynomial non-oracle resources in $m$ on every objective in $\mathcal E_{p,m}$. Its ideal failure probability is at most $16p^3 2^{-k}$, and
\begin{equation}
 16p^3 2^{-k}\leq\frac{1}{12}.
 \label{eq:oracle-search-ideal-failure}
\end{equation}
The finite-gate execution has failure probability at most {$16p^3 2^{-k}+2{\eta_m^{\mathrm{unif}}}\leq1/6$}, tending to 0 as $m\to\infty$. The known circuit and angle computations are independent of the hidden objective values. %
\end{proposition}

\begin{proof}
The threshold gives $2^k\geq192p^3$, so all parameters are admissible and the QAOA upper bound in Theorem~\ref{thm:finite-hierarchy} implies~\eqref{eq:oracle-search-ideal-failure}.

The circuit angles are~\eqref{eq:intro-angles}. {Prepare the reusable answer state in~\eqref{eq:addition-qaoa-kickback} with $O(L)$ exact Clifford gates. Each cost operator then uses one quantum evaluation query.} Each mixer evolution is a product of $N$ known special-unitary 1-qubit factors $e^{i\beta_jX_a}$, giving $pN$ rotations. To obtain a uniform finite-gate implementation, approximate each rotation to operator-norm error at most {${\eta_m^{\mathrm{unif}}/(pN)}$}.

The constructive Solovay--Kitaev algorithm gives deterministic compilation time and sequence length polynomial in the logarithm of the inverse rotation error~\cite{DawsonNielsen2006}. Since $p$ is fixed and $N=\Theta(m)$, both the accuracy description and the resulting circuit have polynomial size in $m$. All cost phases and known Clifford gates remain exact.

Write $U_{\mathrm{circ}}$ and $\widetilde U_{\mathrm{circ}}$ for the ideal and compiled circuit operators, and $\widetilde R_{j,a}$ for the compiled approximation to $e^{i\beta_jX_a}$. Telescoping the product bounds its operator-norm error by the sum of the $pN$ rotation errors, because every surrounding factor is unitary,
\begin{equation}
 {\norm{\widetilde U_{\mathrm{circ}}-U_{\mathrm{circ}}}
 \leq\sum_{j=1}^p\sum_{a=1}^N
   \norm{\widetilde R_{j,a}-e^{i\beta_jX_a}}
 \leq pN{\frac{\eta_m^{\mathrm{unif}}}{pN}=\eta_m^{\mathrm{unif}}}.
 \label{eq:oracle-search-rotation-error}
}\end{equation}
The operator comparison is made after aligning any overall compilation phase, as is the resulting final state-distance bound. The same argument applies to any polynomial collection of known rotations with a prescribed inverse-polynomial total error budget, without adding oracle calls. For normalized states $\Psi,\widetilde\Psi$ and any effect $0\leq P\leq I$,
\[
 \left|\langle\widetilde\Psi|P|\widetilde\Psi\rangle
     -\langle\Psi|P|\Psi\rangle\right|
 \leq2\norm{\widetilde\Psi-\Psi}.
\]
Thus the implemented circuit has failure at most {$16p^3 2^{-k}+2{\eta_m^{\mathrm{unif}}}\leq1/6$ } on every chosen objective, and failure tending to 0 for fixed $p$. Its address computations and all other known gates have polynomial cost.
\

{To retain the exponential failure rate after finite-gate compilation, choose the smaller total error
}\[
 {\eta_m^{\mathrm{exp}}=\min\{\eta_m^{\mathrm{unif}},2^{-k-4}\}
}\]
{and approximate each mixer rotation to error at most $\eta_m^{\mathrm{exp}}/(pN)$. The same telescoping and probability comparisons give
}\begin{equation}
 {\begin{aligned}
 \Pr\{\text{implemented failure}\}
 &\leq16p^3 2^{-k}+2\eta_m^{\mathrm{exp}}\\
 &\leq(16p^3+1/8)2^{-k}=2^{-\Omega(N)}
 \qquad\text{for fixed }p.
 \end{aligned}
 \label{eq:oracle-search-exponential-compilation}
}\end{equation}
{Since $\log(pN/\eta_m^{\mathrm{exp}})=O(m)$ for fixed $p$, constructive Solovay--Kitaev compilation still has polynomial time and gate count. The prescribed rotation matrices can be computed to $O(m)$ bits of precision from their known angles, so this accuracy choice is uniform. The Fourier answer-state preparation and all $p$ quantum evaluation calls remain exact.
}
\end{proof}

{For the relation $R_p^F$ in~\eqref{eq:oracle-search-relation}, we implement the preceding QAOA circuit using the global oracle $F$. On a nontrivial classical input $1^m$, we prepare auxiliary qubits in the known state $\ket{1^p0\,1^m0}$. Together with the candidate-output register, these form the query address $\operatorname{enc}(p,m,s)=1^p0\,1^m0\,s$. Since $F(\operatorname{enc}(p,m,s))=C_{p,m}(s)$, one quantum evaluation query~\eqref{eq:global-evaluation-oracle} with the Fourier answer state~\eqref{eq:addition-qaoa-kickback} applies the cost phase at $\gamma=\pi/2$ and leaves the auxiliary qubits and the answer register unchanged. We then return these auxiliary qubits to zero by undoing their preparation, without another oracle call. The mixer acts only on the candidate register. For each fixed $p$, a single polynomial-time classical procedure generates this finite-gate circuit from $1^m$, independently of the hidden objective values. On trivial classical inputs, we return the empty string without querying $F$. Proposition~\ref{prop:oracle-search-qaoa} therefore gives $R_p^F\in\mathsf{QAOA}^F[p]$ for every allowed choice of all $C_{p,m}$.}

\subsection{One Oracle to Separate All Levels}
\label{subsec:oracle-search-diagonalization}

We prove Theorem~\ref{thm:fixed-oracle-search} by choosing the encoded objectives in stages against an enumeration of quantum and classical algorithms. At each stage, we fix the other accessible oracle values before choosing one unassigned objective on which the algorithm fails. An algorithm using the global oracle $F$ \eqref{eq:oracle-search-global-values} may query addresses for other objectives or addresses that encode no objective. The following lemma allows these queries while retaining the ensemble-averaged lower bounds of Sections~\ref{sec:discrete-lower-bounds} and~\ref{sec:discrete-classical-lower-bound}.

\begin{lemma}[Lower bounds with other oracle values fixed]
\label{lem:oracle-search-other-addresses}
Fix $p,m$ and an algorithm with a prescribed finite resource bound on the nontrivial classical input $1^m$. Before sampling $C_{p,m}\sim\mathcal E_{p,m}$, fix the algorithm and all accessible values of $F$ outside the addresses $\operatorname{enc}(p,m,s)$ with $|s|=m(2^p-1)$. Success means returning a candidate $s$ with $R_p^F(1^m,s)=1$, and the following probabilities are averaged over $C_{p,m}$ with the other values fixed. If the algorithm is quantum and makes at most $q<p$ total quantum evaluation queries~\eqref{eq:global-evaluation-oracle}, its average success probability is at most
\[
 b_{\mathrm q}(m,q)=\min\left\{1,
        \frac{2+8q^2}{2^k-q-1}\right\}.
\]
If the algorithm is randomized classical and makes at most $q$ evaluation queries to $F$, its average success probability is at most
\[
 b_{\mathrm c}(m,q)=\min\{1,2(q+1)2^{-k}+q^2 2^{-2k}\}.
\]
\end{lemma}
\begin{proof}
Consider a quantum query with address length $\ell$ and answer width $L$. Into an auxiliary qubit initialized to zero, compute whether $z=1^p0\,1^m0\,s$ for some $s$ with $|s|=m(2^p-1)$, leaving the address register unchanged. When the test succeeds, copy $s$ into auxiliary candidate qubits and apply one controlled evaluation query to $C_{p,m}$, using the original answer register. When the test fails, add the fixed value $F(z)$ to the answer register modulo $2^L$, without querying $C_{p,m}$. Undo the candidate computation and the address test. On computational-basis states, the result is
\[
 \ket z\ket a\ket{0}_{\mathrm{aux}}
 \longmapsto
 \begin{cases}
 \ket z\ket{a+C_{p,m}(s)\bmod2^L}\ket{0}_{\mathrm{aux}},
   &z=\operatorname{enc}(p,m,s),\\
 \ket z\ket{a+F(z)\bmod2^L}\ket{0}_{\mathrm{aux}},
   &\text{otherwise}.
 \end{cases}
\]
Since $F(\operatorname{enc}(p,m,s))=C_{p,m}(s)$, both cases agree with~\eqref{eq:global-evaluation-oracle}, and all auxiliary qubits return to zero. Linearity gives the same simulation for arbitrary superpositions of addresses, including states entangled with the answer and work registers. For inverse calls, replace additions by subtractions. An additional control gives a controlled call, and retained measurement records select the operations at adaptive query positions. Each query to $F$ uses at most one query to $C_{p,m}$, so the simulated algorithm makes at most $q$ such queries in total.

The finite resource bound limits the accessible address lengths and answer widths. Hence the additions of fixed outside values are finite-dimensional unitaries independent of the sampled $C_{p,m}$. Their implementation need not be efficient: Proposition~\ref{prop:discrete-quantum-lower-bound} permits unrestricted oracle-independent processing between quantum evaluation queries. The simulation also leaves the final output unchanged, so applying that proposition, including its zero-query case, proves the quantum bound.

For a classical algorithm, answer queries outside the addresses of $C_{p,m}$ using the fixed values as part of the non-oracle computation. Query $C_{p,m}$ only when the address encodes a candidate for that objective. This uses at most $q$ evaluations of $C_{p,m}$ and preserves the output. The unrestricted-computation bound~\eqref{eq:classical-simplified-bound} therefore proves the classical assertion.
\end{proof}

\begin{proof}[Proof of Theorem~\ref{thm:fixed-oracle-search}]
{We construct a single oracle $F$ for all candidate algorithms. For each encoded pair $(p,m)$, $F$ contains one objective $C_{p,m}$ at the addresses $\operatorname{enc}(p,m,s)$. We use algorithm descriptions to choose these objectives, but an algorithm's description is not part of a query to $F$. Once assigned, every oracle value is kept unchanged and is the same for all algorithms. The stages below are steps in defining $F$, not changes to the oracle during an algorithm's execution.}

{We enumerate the pairs $(p,\mathcal A)$, with every pair appearing infinitely often, and associate one construction stage with each entry. Here $p\geq1$, and $\mathcal A$ is a randomized classical oracle algorithm or a uniform quantum oracle algorithm, paired with an explicit polynomial resource bound $T_{\mathcal A}$ having positive integer coefficients. This bound is enforced as a \emph{cutoff}: on classical input $1^m$, the program is halted before its time, circuit size, workspace, or address- or answer-register length exceeds $T_{\mathcal A}(m)$. A quantum algorithm is also halted before exceeding $p-1$ total quantum evaluation queries. We include every finite program paired with every such polynomial bound.}

{Any algorithm that could witness $R_p^F\in\mathsf{FBQP}^F[p-1]$ or $R_p^F\in\mathsf{FBPP}^F$ has a polynomial resource bound for its computations with $F$, and hence appears in the enumeration with a sufficiently large cutoff. Enforcing this cutoff preserves its output distribution on $F$, even if it interrupts computations with other oracles. The address bound holds for every oracle: during an execution on classical input $1^m$, every global query address $z$ satisfies $|z|\leq T_{\mathcal A}(m)$. The algorithm may query other encoded objectives or addresses encoding no objective.}

{At a stage for $(p,\mathcal A)$, the construction below chooses a unary input $1^m$ whose objective $C_{p,m}$ is still unassigned. After fixing all other accessible oracle values, we choose $C_{p,m}$ so that $\mathcal A$ has success probability at most $1/6$ on this input. All values at addresses of length at most $T_{\mathcal A}(m)$ are then fixed permanently, so later stages cannot change this success probability. Thus each stage adds a failure for its current algorithm while preserving every failure established at earlier stages. We choose strictly increasing input lengths for successive entries of the same pair. Since every pair occurs infinitely often, each enumerated algorithm fails to attain success probability $2/3$ on infinitely many inputs for the same final oracle $F$.}

Set $B_0=0$ and assign $F$ the value $-2$ at the empty address. At stage $j$, every address of length at most $B_{j-1}$ has already been assigned a value, with each encoded objective at those lengths assigned in full to one allowed objective. For the $j$th pair $(p,\mathcal A)$ in the enumeration, choose $m_j\geq m_0(p)$ so large that
\begin{equation}
 \ell_p(m_j)>B_{j-1},\qquad
 \begin{cases}
 b_{\mathrm q}(m_j,p-1)\leq1/6,&\mathcal A\text{ is quantum},\\
 b_{\mathrm c}(m_j,T_{\mathcal A}(m_j))\leq1/6,
   &\mathcal A\text{ is classical},
 \end{cases}
 \label{eq:oracle-search-stage-size}
\end{equation}
where $b_{\mathrm c}$ and $b_{\mathrm q}$ are the ensemble-averaged success upper bounds in Lemma~\ref{lem:oracle-search-other-addresses}. Such a choice exists: $\ell_p(m)\to\infty$ and, for fixed $p$ and polynomial $T_{\mathcal A}$,
\[
 \begin{aligned}
 b_{\mathrm q}(m,p-1)&\leq2^{-m/3+O(1)}\longrightarrow0,\\
 b_{\mathrm c}(m,T_{\mathcal A}(m))
   &\leq2^{-m/3+O(\log m)}\longrightarrow0.
 \end{aligned}
\]
Set
\begin{equation}
 B_j=\max\{B_{j-1}+1,\ell_p(m_j),T_{\mathcal A}(m_j)\}.
 \label{eq:oracle-search-freezing-length}
\end{equation}
Assign every unassigned address of length at most $B_j$ outside the addresses of $C_{p,m_j}$, leaving all earlier assignments unchanged. For each other encoded pair at those lengths, choose an allowed objective if none has yet been assigned, and assign all of its values. Set every invalid address to $-2$. These are finitely many choices, made before $C_{p,m_j}$ is sampled.

Since $\ell_p(m_j)>B_{j-1}$, the objective $C_{p,m_j}$ is entirely unassigned. Every address accessible to $\mathcal A$ on $1^{m_j}$ has length at most $T_{\mathcal A}(m_j)\leq B_j$, so all accessible values outside this objective are now fixed. Lemma~\ref{lem:oracle-search-other-addresses} and~\eqref{eq:oracle-search-stage-size} give
\begin{equation}
 \E_{C_{p,m_j}\sim\mathcal E_{p,m_j}}
 \Pr\{R_p^F(1^{m_j},\mathcal A^F(1^{m_j}))=1\}
 \leq\frac{1}{6}.
 \label{eq:oracle-search-stage-average}
\end{equation}
Some allowed objective therefore gives success probability at most $1/6$. Assign this objective and all of its values, completing the assignment through length $B_j$.

Later stages do not change these values, and the resource bound prevents $\mathcal A$ from querying longer addresses on $1^{m_j}$. Its success probability for the final oracle $F$ remains at most $1/6<2/3$. Assigning every address of length at most $B_j$, rather than only particular queried addresses, also covers queries in superposition. Since $B_j\geq B_{j-1}+1$, the stages define $F$ on every finite address. If stages $j'<j$ treat the same pair $(p,\mathcal A)$, then
\[
 \ell_p(m_j)>B_{j-1}\geq B_{j'}\geq\ell_p(m_{j'}),
\]
so $m_j>m_{j'}$. Every pair occurs infinitely often, and hence each enumerated algorithm fails on $1^m$ for infinitely many $m$. This proves both nonmembership assertions.

For membership, Proposition~\ref{prop:oracle-search-qaoa} and the encoding in Section~\ref{subsec:fixed-oracle-results} give a uniform QAOA algorithm that succeeds on every allowed objective and returns the empty string on trivial classical inputs. Its encoding and angles do not depend on the diagonalization choices. For each fixed $p$, it solves $R_p^F$ with at most $p$ quantum evaluation queries~\eqref{eq:global-evaluation-oracle} and polynomial non-oracle resources. Thus $R_p^F\in\mathsf{QAOA}^F[p]$.

Thus $R_p^F$ witnesses $\mathsf{QAOA}^F[p]\not\subseteq\mathsf{FBQP}^F[p-1]$. Since $\mathsf{QAOA}^F[t]\subseteq\mathsf{FBQP}^F[t]$ for every $t\geq0$, the same witness satisfies
\[
 R_p^F\notin\mathsf{QAOA}^F[p-1],
 \qquad
 R_p^F\in\mathsf{FBQP}^F[p].
\]
Both class families are nested because their layer and query budgets are upper bounds. The witness therefore makes both inclusions in~\eqref{eq:formal-uniform-hierarchies} strict. Its classical nonmembership also gives the stated separation from $\mathsf{FBPP}^F$.
\end{proof}

\subsection[Separation Against Polylog Advice]{Separation Against Polylog Advice}
\label{subsec:short-advice-hierarchy}

We prove Theorem~\ref{thm:short-advice-hierarchy} by estimating the ensemble average of the success probability maximized over all permitted advice strings. We then sample the encoded objectives independently and apply Markov's inequality and the first Borel--Cantelli lemma. This gives one oracle for which each fixed algorithm with polylog advice and fewer than $p$ evaluation queries has exponentially small success probability on $1^m$ for all sufficiently large $m$. The same oracle satisfies Theorem~\ref{thm:fixed-oracle-search}. Finally, we show that rounded instance-optimal QAOA angles at fixed depth fit within the advice budget.

For uniform algorithms with classical advice, a single procedure generates the non-oracle computation from the known classical input $x$ and the supplied advice string 
$u$. Hence the advised algorithm is uniform in the tuple $(x, u)$. For fixed $p,m$, we choose, before sampling $C_{p,m}$, one finite cutoff on running time, circuit size, workspace, and address- and answer-register lengths, enforced for every permitted advice string and every allowed objective. The algorithm halts before exceeding this cutoff or its total query budget, so it can access only finitely many oracle addresses.
\begin{lemma}[Ensemble-averaged success with bounded-length advice]
\label{lem:short-advice-average}
Fix $p,m$, a nonnegative integer $a$, and a fixed uniform algorithm with classical advice that, on input $1^m$, obeys the finite cutoff above and makes at most $q<p$ total evaluation queries for every advice string of length at most $a$ and every allowed $C_{p,m}$. Before sampling $C_{p,m}\sim\mathcal E_{p,m}$, fix every value of $F$ outside the addresses of $C_{p,m}$ that the algorithm can access with any such advice string. For classical input $1^m$ and advice $u$, let $S_m(F,u)$ be the probability that the implemented algorithm returns a candidate $s$ with $R_p^F(1^m,s)=1$. Then
\begin{equation}
 \E_{C_{p,m}}\max_{|u|\leq a}S_m(F,u)
 \leq(2^{a+1}-1)b_{\mathrm q}(m,q).
 \label{eq:short-advice-average}
\end{equation}
Here $b_{\mathrm q}$ is the bound in Lemma~\ref{lem:oracle-search-other-addresses}.
\end{lemma}
In \eqref{eq:short-advice-average}, the maximum is taken inside the expectation, so the maximizing advice string may vary with the sampled $C_{p,m}$. This bounds objective-dependent advice, including rounded angles optimized for that objective, while retaining the prescribed advice-length and resource bounds.
\begin{proof}[Proof of Lemma \ref{lem:short-advice-average}]
To bound the expectation of the maximum,  we use
\begin{align}
\label{eqn:exp_max_inequal}
    \E_{C_{p,m}}\max_{|u|\leq a}S_m(F,u) \leq \E_{C_{p,m}}\sum_{\lvert u\rvert \leq a}S_m(F,u) = \sum_{\lvert u\rvert \leq a}\E_{C_{p,m}}S_m(F,u),
\end{align}
which holds due to the nonnegativity of each term. We then bound each term in the rightmost sum.

Fix a possible advice string $u$ with $|u|\leq a$, and hold it constant as $C_{p,m}$ varies. The control program and compilation prescription, with this fixed string supplied, specify an algorithm independently of the sampled objective. All accessible oracle values outside that objective are fixed, so Lemma~\ref{lem:oracle-search-other-addresses} applies to the implemented finite-gate algorithm and gives $\E_{C_{p,m}}S_m(F,u)\leq b_{\mathrm q}(m,q)$. The number of allowed advice strings is
\[
 \bigl|\{u\in\{0,1\}^*:|u|\leq a\}\bigr|
 =\sum_{i=0}^a2^i=2^{a+1}-1.
\]
Then combining with \eqref{eqn:exp_max_inequal}:
\[
 \E_{C_{p,m}}\max_{|u|\leq a}S_m(F,u)
 \leq\sum_{|u|\leq a}\E_{C_{p,m}}S_m(F,u)
 \leq(2^{a+1}-1)b_{\mathrm q}(m,q).
\]
\end{proof}

\begin{proof}[Proof of Theorem~\ref{thm:short-advice-hierarchy}]
Independently sample $C_{p',m'}\sim\mathcal E_{p',m'}$ for all $p'\geq1$ and $m'\geq m_0(p')$, and define $F$ by~\eqref{eq:oracle-search-global-values}. This is a countable product of finite probability spaces. Fix $p$, a uniform quantum algorithm $\mathcal A$ with an enforced polynomial resource bound and a budget of $p-1$ total evaluation queries, and positive integers $c,d$ as in Definition~\ref{def:short-advice-classes}. For $m\geq m_0(p)$, put $N=(2^p-1)m$ and $a(m)=A_{c,d}(N)$.

Condition on all sampled objectives except $C_{p,m}$. Independence and the disjoint address sets leave $C_{p,m}$ with law $\mathcal E_{p,m}$ and fix every value of $F$ outside its addresses. The common resource bound applies to every permitted advice string. Lemma~\ref{lem:short-advice-average} therefore applies, and averaging over the other objectives gives
\begin{equation}
 \E_F\max_{|u|\leq a(m)}S_m(F,u)
 \leq(2^{a(m)+1}-1)b_{\mathrm q}(m,p-1)
 \leq 2^{-m/3+o(m)}.
 \label{eq:short-advice-product-average}
\end{equation}
For the last inequality, $2^k\geq192p^3\geq2p$ and $k\geq m/3-1$, so
\[
 \begin{aligned}
 (2^{a(m)+1}-1)b_{\mathrm q}(m,p-1)
 &\leq (2+8(p-1)^2)\,2^{a(m)+2-k}\\
 &\leq (2+8(p-1)^2)\,2^{a(m)+3-m/3}.
 \end{aligned}
\]
For fixed $p,c,d$,
\[
 a(m)=c\left\lceil\log_2\bigl((2^p-1)m+2\bigr)\right\rceil^d
 =O((\log m)^d)=o(m).
\]
Markov's inequality now yields
\begin{equation}
 \Pr_F\!\left\{\max_{|u|\leq a(m)}S_m(F,u)>2^{-m/12}\right\}
 \leq 2^{m/12}(2^{a(m)+1}-1)b_{\mathrm q}(m,p-1)
 \leq 2^{-m/4+o(m)}.
 \label{eq:short-advice-summable}
\end{equation}
For all sufficiently large $m$, the last bound is at most $2^{-m/8}$, and
\[
 \sum_{m=1}^{\infty}2^{-m/8}<\infty.
\]
By the first Borel--Cantelli lemma, with probability one the event in~\eqref{eq:short-advice-summable} occurs for only finitely many $m$. Thus~\eqref{eq:short-advice-success-bound} holds for all sufficiently large $m$. Independence between the events at different classical input lengths is not required.

For each fixed depth $p$, quantum control program, polynomial resource bound, and pair $c,d$, the preceding argument gives an event of probability one on which~\eqref{eq:short-advice-success-bound} holds for all sufficiently large $m$. These choices form a countable family, since the programs and explicit resource bounds have finite descriptions and $p,c,d$ are integers. The intersection of their events also has probability one: its complement is a countable union of events of probability zero. Because the bound maximizes over all permitted strings at each length, this intersection covers every advice sequence, including one chosen with knowledge of the entire oracle $F$.

If a solver meets its resource bounds only on its prescribed advice and oracle $F$, choose a sufficiently large polynomial bound and enforce it, together with the query budget, on every permitted advice string. This leaves its computation on the prescribed advice and $F$ unchanged.

The same random oracle satisfies the uniform classical exclusion in Theorem~\ref{thm:fixed-oracle-search}. Fix a randomized classical oracle algorithm with an enforced polynomial resource bound $T(m)$. Conditioning on the other objectives and applying Lemma~\ref{lem:oracle-search-other-addresses} bounds its expected success by
\[
 b_{\mathrm c}(m,T(m))
 =\min\{1,2(T(m)+1)2^{-k}+T(m)^2 2^{-2k}\}
 \leq2^{-m/3+o(m)}.
\]
For each fixed classical algorithm, resource bound, and depth, the same Markov and Borel--Cantelli argument gives a probability-one event on which success is at most $2^{-m/12}$ on $1^m$ for all sufficiently large $m$. We intersect these countably many classical events with all the quantum events above. This common intersection still has probability one, so we can choose a single oracle $F$ in it. All the bounds then hold for that same $F$, with each input-length threshold allowed to depend on $F$ and the fixed algorithm and resource parameters.

Taking empty advice in~\eqref{eq:short-advice-success-bound} gives the uniform quantum exclusion. Hence each uniform quantum algorithm with at most $p-1$ queries and each polynomial-time randomized classical algorithm has success probability below $2/3$ on $1^m$ for all sufficiently large $m$, which proves the nonmembership assertions of Theorem~\ref{thm:fixed-oracle-search}.

Every sampled objective is allowed, so Proposition~\ref{prop:oracle-search-qaoa} gives a uniform implemented $p$-layer QAOA algorithm that solves $R_p^F$ without advice. For each fixed quantum algorithm with a budget of $p-1$ queries and each fixed $c,d$, the bound~\eqref{eq:short-advice-success-bound} is below $2/3$ for all sufficiently large $m$, uniformly over the permitted advice strings. Thus $R_p^F\notin\mathsf{FBQP}^F[p-1]/\operatorname{polylog}(N)$. This proves~\eqref{eq:short-advice-separation} and~\eqref{eq:short-advice-noninclusion}, including $p=1$. Ignoring advice gives membership at the depth-$p$ and query-$p$ polylog-advice levels. Equation~\eqref{eq:short-advice-inclusion} and nesting then give the strict hierarchies~\eqref{eq:short-advice-hierarchies}.
\end{proof}

We next bound the advice bits needed to specify rounded instance-optimal QAOA angles at fixed depth. We use the cost-angle estimate of Lemma~\ref{lem:addition-angle-approximation} and the finite-gate compilation argument in the proof of Proposition~\ref{prop:oracle-search-qaoa}.

\begin{lemma}[Advice length for QAOA angles]
\label{lem:advice-angle-rounding}
Fix $p,t\geq1$, an allowed witness objective $C_{p,m}$ on $N=(2^p-1)m$ candidate qubits, and a rational $0<\varepsilon<1$. Put
\begin{equation}
 b=\max\left\{2,1+\left\lceil\log_2(m+2)\right\rceil,
 \left\lceil\log_2\frac{8t(N+m+1)}{\varepsilon}\right\rceil\right\}.
 \label{eq:advice-angle-precision}
\end{equation}
For any standard QAOA circuit for $C_{p,m}$ with $q\leq t$ layers and arbitrary real cost and mixer angles, its layer count and rounded angles can be encoded in at most
\begin{equation}
 \left\lceil\log_2(t+1)\right\rceil+2tb
 \label{eq:advice-angle-bits}
\end{equation}
classical bits. These bits specify a finite-gate implementation making exactly $q$ quantum evaluation queries. Its final state is within norm $\varepsilon$ of the ideal state tensored with clean auxiliary registers, after aligning an overall phase. Under any common final measurement and classical output rule, the success probabilities differ by at most $2\varepsilon$. For fixed $p,t$ and $\varepsilon=N^{-r}$ with a fixed positive integer $r$, the advice length is $O(\log N)$ bits and all non-oracle resources are polynomial in $m$.
\end{lemma}
\begin{proof}
For $q=0$, exact Hadamard initialization uses no angles or oracle queries. Suppose $q\geq1$. Since $C_{p,m}$ and $B=-\sum_aX_a$ have integer spectra, their evolutions are $2\pi$-periodic in the angle. Reduce each angle modulo $2\pi$ and round it to a nearest point of $2\pi\{0,\ldots,2^b-1\}/2^b$. Each rounding error is at most $\pi2^{-b}$ modulo $2\pi$.

For cost and mixer angles $\gamma,\beta$ and their rounded values $\widehat\gamma,\widehat\beta$, the spectral theorem gives
\[
 \begin{aligned}
 \|e^{-i\gamma C_{p,m}}-e^{-i\widehat\gamma C_{p,m}}\|
 &\leq\pi(m+1)2^{-b},\\
 \|e^{-i\beta B}-e^{-i\widehat\beta B}\|
 &\leq N\min_{h\in\mathbb Z}|\beta-\widehat\beta-2\pi h|
 \leq\pi N2^{-b}.
 \end{aligned}
\]
The first estimate is the one-layer bound from Lemma~\ref{lem:addition-angle-approximation}, using $\|C_{p,m}\|\leq m+1$. The second uses $\|B\|=N$. Let $\Psi_q$ and $\widehat\Psi_q$ be the ideal states before and after rounding. Telescoping the $2q$ cost and mixer factors gives
\begin{equation}
 \|\Psi_q-\widehat\Psi_q\|
 \leq\pi q(N+m+1)2^{-b}
 \leq\frac{\pi\varepsilon}{8}
 \leq\frac{\varepsilon}{2}.
 \label{eq:advice-angle-rounding-error}
\end{equation}
Here $q\leq t$ and~\eqref{eq:advice-angle-precision} gives $2^b\geq8t(N+m+1)/\varepsilon$. The layer count needs $\lceil\log_2(t+1)\rceil$ bits, and each of the at most $2t$ grid indices needs $b$ bits, giving~\eqref{eq:advice-angle-bits}. A uniform classical control program decodes these indices to specify the rounded circuit.

By Lemma~\ref{lem:addition-cost-simulation}, each rounded cost evolution uses one evaluation query with a $b$-qubit Fourier answer register prepared before the query and unprepared afterward. The choice of $b$ gives an admissible answer width. Apart from exact Clifford gates and the known address computations, the circuit uses at most $qN$ mixer rotations and $2qb$ one-qubit phase rotations for the answer-state preparations. Compile each rotation, up to a scalar phase, to operator-norm error at most $\varepsilon/[2t(N+2b)]$. The summed-error argument of Proposition~\ref{prop:oracle-search-qaoa} gives total compilation error at most
\[
 (qN+2qb)\,\frac{\varepsilon}{2t(N+2b)}
 =\frac qt\,\frac{\varepsilon}{2}
 \leq\frac{\varepsilon}{2}.
\]
The $q$ evaluation queries are unchanged. Comparing all states with the same initially clean auxiliary registers and combining this bound with~\eqref{eq:advice-angle-rounding-error} gives state-norm error at most $\varepsilon$. The probability comparison in Proposition~\ref{prop:oracle-search-qaoa}, applied to the effect defined by any common measurement and output rule, gives success-probability error at most $2\varepsilon$.

For fixed $p,t,r$ and $\varepsilon=N^{-r}$, we have $b=O(\log N)$. Constructive Solovay--Kitaev compilation and the known address computations therefore use polynomial time and gates in $m$. The rounded angles and Fourier preparations are generated uniformly from the known classical input $1^m$, the fixed precision prescription, and the encoded grid indices.
\end{proof}

For the oracle of Theorem~\ref{thm:short-advice-hierarchy}, fix $p\geq1$ and a positive integer $r$, and apply Lemma~\ref{lem:advice-angle-rounding} with $t=p$ and $\varepsilon=N^{-r}$. Every choice of $q<p$ and real angles then has a rounded description using $O(\log N)$ advice bits. One classical control program decodes these descriptions, rejects invalid encodings or layer counts $q\geq p$, and runs the compiled circuit with direct readout and at most $p-1$ evaluation queries. For a suitable fixed $c$ and $d=1$, all these descriptions fit the budget $A_{c,d}(N)$. Hence~\eqref{eq:short-advice-success-bound} gives, for all sufficiently large $m$,
\[
 \sup_{0\leq q<p}\ 
 \sup_{\boldsymbol\beta,\boldsymbol\gamma\in\mathbb R^q}
 \Pr\{C_{p,m}(s)=-2\}
 \leq2^{-m/12}+2N^{-r}=o(1),
\]
where the probability is over the final computational-basis measurement of the ideal QAOA state, with $F$, $C_{p,m}$, and the angles fixed. The suprema allow the angles to be optimized separately for each encoded objective of this chosen oracle. %

\section*{Acknowledgment}

We thank Rob Otter for executive support on this project. We also acknowledge our colleagues at the Global Technology Applied Research (GTAR) Center of JPMorganChase. We also thank Eddie Farhi and Benjamin Villalonga for valuable feedback on an earlier version of this manuscript.

\section*{Disclaimer}

This paper was prepared for informational purposes by the Global Technology Applied Research center of JPMorgan Chase \& Co. This paper is not a product of the Research Department of JPMorgan Chase \& Co. or its affiliates. Neither JPMorgan Chase \& Co. nor any of its affiliates makes any explicit or implied representation or warranty and none of them accept any liability in connection with this paper, including, without limitation, with respect to the completeness, accuracy, or reliability of the information contained herein and the potential legal, compliance, tax, or accounting effects thereof. This document is not intended as investment research or investment advice, or as a recommendation, offer, or solicitation for the purchase or sale of any security, financial instrument, financial product or service, or to be used in any way for evaluating the merits of participating in any transaction.

\bibliographystyle{alpha}
\bibliography{./references}
\vfill
\begin{center}
  \normalsize \copyright\ 2026 JPMorgan Chase \& Co. All rights reserved.
\end{center}
\end{document}